\documentclass[aps,prx,10pt,amsmath,amssymb,floatfix,superscriptaddress,notitlepage,twocolumn]{revtex4-2}

\usepackage{lmodern}
\usepackage[T1]{fontenc}
\usepackage[english]{babel}
\usepackage{graphicx}
\usepackage{hyperref}
\hypersetup{colorlinks=true,linkcolor=blue}
\usepackage{physics}

\newcommand{\ESO}{E_\mathrm{SO}}
\newcommand{\GB}{\mathbf{E}_\phi}
\newcommand{\GO}{E_\phi^0}
\newcommand{\EZ}{\mathbf{E}_Z}
\newcommand{\EZpar}{E_Z^\parallel}
\newcommand{\EZperp}{E_Z^\perp}
\newcommand{\gB}{\gmat_\mathrm{\phi}}
\newcommand{\eperp}{\mathbf{e}_\perp}
\newcommand{\eN}{\mathbf{e}_N}
\newcommand{\GBpar}{E_\mathrm{\phi}^\parallel}
\newcommand{\GBperp}{E_\mathrm{\phi}^\perp}
\newcommand{\GBN}{E_\mathrm{\phi}^N}
\renewcommand{\min}{\mathrm{min}}
\renewcommand{\max}{\mathrm{max}}
\newcommand{\gmat}{\hat{g}}
\newcommand{\gtot}{\gmat_\mathrm{eff}(\phi)}

\newcommand{\ez}{{\mathbf{e}_Z}}
\newcommand{\w}{{\boldsymbol{\omega}}}
\newcommand{\Om}{{\boldsymbol{\Omega}}}
\newcommand{\Omq}{{\Omega_q}}
\newcommand{\OmR}{{\Omega_\mathrm{res}}}

\newcommand{\OmRi}{{\Omega_{\mathrm{res},i}}}

\DeclareMathOperator{\Var}{Var}

\begin{document}

\title{Andreev Hole Spin Qubit}
 \author{D. Michel Pino}
 \affiliation{Quantum Advanced Research Center (QuARC) - Consejo Superior de Investigaciones Cient{\'i}ficas (CSIC)}
 \affiliation{Instituto de Ciencia de Materiales de Madrid (ICMM) - Consejo Superior de Investigaciones Científicas (CSIC), Sor Juana Inés de la Cruz 3, 28049 Madrid, Spain}
  \author{Rub\'en Seoane Souto}
  \affiliation{Quantum Advanced Research Center (QuARC) - Consejo Superior de Investigaciones Cient{\'i}ficas (CSIC)}
 \affiliation{Instituto de Ciencia de Materiales de Madrid (ICMM) - Consejo Superior de Investigaciones Científicas (CSIC), Sor Juana Inés de la Cruz 3, 28049 Madrid, Spain}    
  \author{Maria Jos\'e Calder\'on}
  \affiliation{Quantum Advanced Research Center (QuARC) - Consejo Superior de Investigaciones Cient{\'i}ficas (CSIC)}
 \affiliation{Instituto de Ciencia de Materiales de Madrid (ICMM) - Consejo Superior de Investigaciones Científicas (CSIC), Sor Juana Inés de la Cruz 3, 28049 Madrid, Spain}
  \author{Jos\'e Carlos Abadillo-Uriel}
\email{jc.abadillo.uriel@csic.es}
\affiliation{Quantum Advanced Research Center (QuARC) - Consejo Superior de Investigaciones Cient{\'i}ficas (CSIC)}
 \affiliation{Instituto de Ciencia de Materiales de Madrid (ICMM) - Consejo Superior de Investigaciones Científicas (CSIC), Sor Juana Inés de la Cruz 3, 28049 Madrid, Spain}
   \author{Ram\'on Aguado}
  \email{ramon.aguado@csic.es}
  \affiliation{Quantum Advanced Research Center (QuARC) - Consejo Superior de Investigaciones Cient{\'i}ficas (CSIC)}
 \affiliation{Instituto de Ciencia de Materiales de Madrid (ICMM) - Consejo Superior de Investigaciones Científicas (CSIC), Sor Juana Inés de la Cruz 3, 28049 Madrid, Spain}
 \begin{abstract}
 Hole spins in planar germanium (Ge) combine all-electrical control, sweet spots, and weak hyperfine coupling. Embedding a Ge quantum dot in a Josephson junction would add the superconducting phase as a control knob, as proposed for Andreev spin qubits, a promising route whose practical appeal has so far relied on a zero-field spin-orbit splitting that may be small for planar Ge junctions. Here we show that such a splitting is not a prerequisite for defining an Andreev hole spin qubit in planar Ge, which makes this architecture viable in a wider range of junctions and materials. We consider a quantum dot in a planar Ge hole gas, coupled through two gate-tunable barriers to two proximitized regions, described by a Hamiltonian derived from a Luttinger-Kohn model. In a magnetic field, two mechanisms, the magnetotunneling and the Knight shift, produce a spin-dependent Josephson term that is not parallel to the Zeeman field. Importantly, this results in a spin quantization axis and Larmor vector which are phase dependent, thus making the superconducting phase a spin knob with clear spectroscopic fingerprints. Every knob can be chosen to protect operation at sweet spots with fast resonant and baseband manipulation within a single dot. 
 These results bring Andreev hole spin qubits within reach of platforms where the zero-field splitting is small: a spin-orbit splitting, where present, enhances the tunability, but is not a requirement.
 \end{abstract}

\maketitle

\section{Introduction}
Hybrid superconductor--semiconductor qubits~\cite{APL-Aguado,Seoane-Aguado2024,PITAVIDAL20271} combine the gate control of semiconductor quantum dots with the microwave toolbox of superconducting circuits~\cite{burkard2020superconductor}. The Andreev spin qubit (ASQ) encodes information in the spin of a quasiparticle trapped in a Josephson weak link~\cite{chtchelkatchev2003andreev,padurariu2010theoretical,park2017andreev}: spin-orbit (SO) coupling makes the Josephson energy spin dependent, and the spin carries a supercurrent through which it is read out, driven and coupled by circuit quantum electrodynamics (cQED)~\cite{blais2021circuit}. ASQs have been coherently driven in nanowire~\cite{hays2020continuous,Hays_Science2021} and quantum-dot junctions~\cite{bargerbos2022singlet,PhysRevLett.131.097001} and strongly coupled to a transmon and to each other~\cite{Pita-Vidal_NatPhys2023,pitavidal2024strong}, and theory has provided microscopic models, couplers, encodings and architectures~\cite{pavesic2023impurity,pavesic2024strong,spethmann2022coupled,pitavidal2025blueprint}, protected variants~\cite{kurilovich2026andreev,tjernshaugen2026coherentcontrolspinmons,manesco2026looplessmultiterminalquantumcircuits,delolmo2026inductively}, readout applications~\cite{jakob2025fast} and decoherence analyses~\cite{hoffman2024decoherence}.

In InAs, however, hyperfine noise limits the ASQ coherence to tens of nanoseconds~\cite{Hays_Science2021,Pita-Vidal_NatPhys2023,hoffman2024decoherence,hoffman2025resolving}. Hole spins in Si and Ge~\cite{Scappucci2021} offer a way out: group-IV hosts can be purified of nuclear spins~\cite{moutanabbir2024nuclear}, and the $p$-like valence band weakens the hyperfine coupling~\cite{fischer2008spin,bosco2021fully} and makes the spin electrically addressable~\cite{maurand2016cmos,watzinger2018germanium,hendrickx2020fast}. Planar Ge already provides the ingredients of a hole ASQ: gate-tunable Josephson junctions with hard induced gaps, tunable harmonics and diode effects~\cite{hendrickx2018gate,vigneau2019germanium,aggarwal2021enhancement,Tosato2023,kiyooka2026andreev,Valentini2024,leblanc2024nonreciprocal}, gatemons~\cite{Sagi2024,kiyooka2025gatemon}, Andreev spectroscopy~\cite{PRXQuantum.5.030357,tenkate2025finite} and proximitized dots~\cite{lakic2025quantum,Katsaros-granularAl}, together with a theory of the hole proximity effect as a band-mixing process sensitive to the heavy- and light-hole (HH-LH) structure~\cite{futterer2011band,adelsberger2023microscopic,babkin2024superconducting,Pino-holes,babkin2026fingerprints,luethi2023planar,johannsen2026atypical, plautz2026spin}.
\begin{figure}[t]
    \centering
    \includegraphics[width=\linewidth]{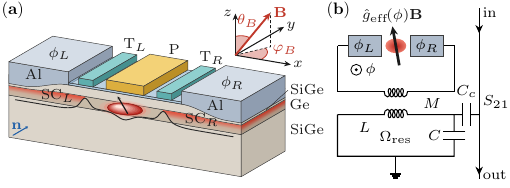}
    \caption{\textbf{Andreev hole spin qubit (AHSQ).} \textbf{(a)} Device sketch of an AHSQ. A Ge/SiGe heterostructure hosts a two-dimensional hole gas (2DHG), proximitized under two Al/grAl contacts at superconducting phases $\phi_{L,R}$ (proximitized regions $\mathrm{SC}_L$ and $\mathrm{SC}_R$). The gate P defines a quantum dot (QD) in the bare hole gas between them, and the barrier gates $\mathrm{T}_L$ and $\mathrm{T}_R$ tune its hybridization with the two proximitized regions (Appendix~\ref{appendix:microscopic-model}). The SO axis $\mathbf{n}$ lies along $y$, perpendicular to the junction direction $x$; the magnetic field $\mathbf{B}$ has polar angle $\theta_B$ from the growth axis $z$ and azimuth $\varphi_B$ from $x$.  \textbf{(b)} Circuit. The junction $\mathrm{SC}_L$-QD-$\mathrm{SC}_R$ fixes the superconducting phase through an external flux $\Phi$ as $\phi=\phi_L-\phi_R=2\pi\Phi/\Phi_0$, with $\Phi_0=h/2e$ being the superconducting flux quantum. The quantization axis of the spin is given by the SO and the phase-dependent $g$-matrix along $\gtot\mathbf{B}$. The loop is coupled through a mutual inductance $M$ to an $LC$ resonator of frequency $\OmR$, which a capacitor $C_c$ connects to a feedline probed in transmission ($S_{21}$).}
    \label{fig:fig1}
\end{figure}

One difficulty so far, which the proposal below overcomes, has been the weak SO coupling. In compressively strained Ge the ground state is mainly of HH nature, separated by tens of meV from the light holes~\cite{Scappucci2021,terrazos2021theory}, which suppresses the LH admixture behind the HH SO coupling: in an ideal well the leading Rashba term is cubic in momentum~\cite{Winkler:684956,terrazos2021theory}, and linear terms require HH-LH mixing by strain gradients, interface asymmetry or lateral confinement~\cite{rodriguez2023linear,AbadilloPRL2023,martinez2022hole,bosco2021hole}, consistent with the anisotropic $g$-matrices of planar Ge dots~\cite{hendrickx2024sweet}. The same weak admixture suppresses the SO tunneling that makes the Josephson energy spin dependent, and microwave spectroscopy of planar Ge junctions has indeed resolved no zero-field splitting so far~\cite{PRXQuantum.5.030357,tenkate2025finite}, which theory attributes to the junction geometry~\cite{hoffman2025resolving} or to the strain-dominated LH separation~\cite{coppini2026strain} and the weak cubic SO coupling~\cite{vivrekar2026gate}. A small zero-field splitting would therefore be the central obstacle for hole ASQs.

Here we show that this obstacle is not fundamental: a hole ASQ is fully tunable without zero-field splitting, and a finite splitting, where present, enhances the tunability. The Andreev hole spin qubit (AHSQ) of Fig.~\ref{fig:fig1} is a quantum dot in a planar Ge hole gas, coupled through two gate-tunable barriers to two superconducting proximitized regions of the same gas. Here, we derive an effective Hamiltonian from a four-band Luttinger-Kohn model (Sec.~\ref{sec:model} and Appendix~\ref{appendix:microscopic-model}). In a magnetic field, two hole-specific mechanisms generate a field-linear, spin-dependent $\cos\phi$ term: magnetotunneling, the spin dependence of hole tunneling in a field~\cite{JC_magneto}, observed in a proximitized Ge dot~\cite{Katsaros-granularAl}, and the phase-dependent Knight shift~\cite{pavesic2023impurity}, whose magnetic response is set by the different, strongly anisotropic $g$-matrices of the dot and the proximitized hole gas~\cite{crippa2018electrical,liles2021electrical,michal2021longitudinal,AbadilloPRL2023}. This term is generally not parallel to the Zeeman field, which makes the superconducting phase a spin-control knob even without zero-field splitting; a SO splitting, as recently demonstrated in ultra-shallow Ge~\cite{Shah2027}, enriches this phase dependence. We characterize the spectrum (Sec.~\ref{sec:spectrum}), the manipulation mechanisms (Sec.~\ref{sec:manipulation}), the sweet spots and coherence budget (Sec.~\ref{sec:sweetspots}), with protected working points that allow fast control, and the coupling to microwave resonators (Sec.~\ref{sec:cqed}).

\section{AHSQ model}\label{sec:model}
Figure~\ref{fig:fig1}(a) illustrates the proposed device: a quantum dot defined by the plunger gate P in a planar Ge hole gas, coupled through the barrier gates $T_L$ and $T_R$ to two regions of the same hole gas proximitized by Al contacts, $\mathrm{SC}_L$ and $\mathrm{SC}_R$, at superconducting phases $\phi_L$ and $\phi_R$, defining a Josephson junction geometry with phase difference  $\phi=\phi_L-\phi_R$. An external magnetic field $\mathbf{B}=B(\sin\theta_B\cos\varphi_B,\sin\theta_B\sin\varphi_B,\cos\theta_B)$, of magnitude $B$, is applied to the junction, with polar angle $\theta_B$ from $z$ (the growth axis) and azimuth $\varphi_B$ from $x$ (along the junction direction). The SO axis is $\mathbf{n}=\mathbf{e}_y$, with $y$ in the plane, see the schematics in Fig.~\ref{fig:fig1}(a).
Starting from a full microscopic description of the proximity effect in the device of Fig.~\ref{fig:fig1}(a), we reduce the four-band Ge hole gas to its heavy-hole sector, project the gated central region onto a single dot orbital, and integrate out the two proximitized regions (Appendix~\ref{appendix:microscopic-model}), arriving at an effective qubit model,  which we present in what follows.

\subsection{Effective spin model}
We consider the odd-occupancy doublet, at fixed parity, at the midpoint of a Coulomb valley, with a charging energy $U$ much larger than the superconducting gap $\Delta$ (Appendix~\ref{appendix:knight}). The AHSQ Hamiltonian of the spin doublet is, to leading order in the cotunneling between the two regions and linear order in $\mathbf{B}$,
\begin{equation}
\begin{aligned}\label{eq:H_AHSQ}
    H_\mathrm{AHSQ}(\phi) &= E_0\cos\phi - \ESO\mathbf{n}\cdot\boldsymbol{\sigma}\sin\phi
    \\
    &{}+ \frac{1}{2}\left[\EZ - 2\GB\cos\phi\right]\cdot\boldsymbol{\sigma} - \GO\sin\phi,
\end{aligned}
\end{equation}%
with Pauli matrices $\boldsymbol{\sigma}$ describing the spin doublet of a HH level of the dot which is dressed by the two proximitized regions.
The scalar term $E_0\cos\phi$, which is the Josephson coupling of a $\pi$-junction, and the SO coupling $\ESO\mathbf{n}\cdot\boldsymbol{\sigma} \sin\phi$ are conventional ASQ terms. Here, $E_\mathrm{SO}$ is the zero-field SO amplitude, which arises from spin-flip tunneling at the interfaces and gives zero-field spin splitting~\cite{PhysRevLett.131.097001}. The second line in Eq.~\eqref{eq:H_AHSQ} is linear in $\mathbf{B}$ and carries the hole extra contributions to the standard Andreev spin qubit.
The first term represents the hole Zeeman energy, $\EZ=\mu_B\gmat\mathbf{B}$. Due to tunnel-induced hybridization across the quantum dot and proximitized regions, the effective $\gmat$ is a weighted average of the isolated HH dot ($\gmat_\mathrm{QD}$) and the proximitized hole gas ($\gmat_\mathrm{SC}$). Most importantly, hole spins respond to a magnetic field through anisotropic $g$-matrices, and in the junction this response acquires a phase dependence. This results in a second field, $\GB\cos\phi=\frac{1}{2}\mu_B\gB\mathbf{B}\cos\phi$, which competes with the Zeeman energy $\EZ$. 
This new term originates from two distinct mechanisms that make the Josephson coupling spin-dependent at finite magnetic field $\mathbf{B}$. First, the field makes the hole tunneling amplitude itself spin-dependent. Second, the doublet's spin is shared between the dot and the proximitized regions, which respond differently to $\mathbf{B}$.
Together, these effects yield a $g$-matrix 
\begin{equation}
    \gB=\gmat_\mathrm{MT}+\gmat_\mathrm{K},\qquad
    \gmat_\mathrm{K}=k_1(\gmat_\mathrm{SC}-\gmat_\mathrm{QD}) ,
    \label{eq:gB-sum}
\end{equation}
that captures the anisotropic mechanisms shaped by hole physics.
The first contribution to $\gB$ is a so-called magnetotunneling term, $\gmat_\mathrm{MT}$, which is a magnetic correction to virtual tunneling: in a field, the magnetic response of the LH states and the HH-LH mixing at the interfaces make the tunnel amplitudes spin dependent~\cite{JC_magneto,Katsaros-granularAl}. The second correction, $\gmat_\mathrm{K}$, is a Knight term~\cite{pavesic2023impurity} which arises because the spin weight of the doublet on the dot depends on the phase, $w(\phi)=w+k_1\cos\phi+\cdots$ with $k_1>0$: as $\phi$ changes, the spin moves between the dot and the proximitized regions, and its Zeeman response oscillates with an amplitude set by the contrast $\gmat_\mathrm{SC}-\gmat_\mathrm{QD}$. The relative weight $w$ between QD and SCs is tunable through the barrier gates of Fig.~\ref{fig:fig1}(a). Obtained in Ref.~\cite{pavesic2023impurity} for scalar $g$ factors, the Knight shift becomes here an anisotropic matrix. In general, $\GB$ and $\mathbf{E}_Z$ are not parallel. Finally, the magnetotunneling also induces a field-linear scalar term  $-\GO\sin\phi$, which shifts both pseudospin states equally. In what follows, we set $\GO=0$ for simplicity.
\subsection{Qubit frequency}
The AHSQ Hamiltonian, Eq.~(\ref{eq:H_AHSQ}), is written exactly as
\begin{equation}
H_\mathrm{AHSQ}=E_0\cos\phi-\GO\sin\phi+\frac{\hbar}{2}\Om(\phi)\cdot\boldsymbol{\sigma},
\end{equation} with a Larmor vector
\begin{equation}
\begin{aligned}
    \hbar\Om(\phi) &= \EZ - 2\GB\cos\phi - 2\ESO\mathbf{n}\sin\phi
    \\
    &{}= \mu_B\left[\gmat-\gB\cos\phi\right]\mathbf{B} - 2\ESO\mathbf{n}\sin\phi ,
    \label{eq:larmor}
\end{aligned}
\end{equation}
where $\gmat-\gB\cos\phi$ is the phase-dependent effective $g$-matrix, and spin qubit frequency $f_q=\Omq/2\pi$, with $\Omq=|\Om|$. With $\GB$ not parallel to $\mathbf{E}_Z$, the phase rotates the Larmor vector, and with it the qubit axis, even with $\ESO=0$.

Using the previous equations, the two AHSQ levels are given by $E_\pm(\phi)=E_0\cos\phi-\GO\sin\phi\pm\frac{1}{2}hf_q(\phi)$, with
\begin{equation}\label{eq:fq}
\begin{aligned}
    hf_q(\phi) &= \hbar|\Om(\phi)|
    \\
    &= \sqrt{\sum_{i=x,y,z}(E_Z^i - 2E_\phi^i\cos\phi - 2\ESO n^i\sin\phi)^2}\,.
\end{aligned}
\end{equation}
The spin-independent terms shift levels alike but contribute to the curvature of the levels probed in single-tone spectroscopy, Sec. \ref{sec:spectroscopy}. 

For $\GB=0$, Eq. (\ref{eq:fq}) reduces to the reference ASQ model~\cite{PhysRevLett.131.097001}, denoted ASQ in the comparisons below, while for $\bf{B} \neq 0$ and $\ESO=0$  
\begin{equation}\label{eq:fq-noSO}
\begin{aligned}
    hf_q(\phi) =& \left[\left( |\EZ|-2\ez\cdot\GB\cos\phi \right)^2\right. 
    \\
    &+ \left.4|\ez\times\GB|^2\cos^2\phi\right]^{1/2},
\end{aligned}
\end{equation}
with $\ez=\EZ/|\EZ|$. Setting $\ESO=0$ removes the zero-field SO splitting while retaining the anisotropic magnetic response. In this limit, the phase dispersion arises entirely from $\GB$.

For arbitrary $\ESO$ and $\bf{B} \neq 0$, $f_q$ exhibits a rich phase structure with different harmonic contributions
\begin{align}
    hf_q(\phi) ={}& \Bigl[\,|\EZ|^2 + 2\ESO^2(1-\cos2\phi) - 4\ESO\EZpar\sin\phi \nonumber
    \\
    &+ 2|\GB|^2(1+\cos2\phi) + 4\ESO\GBpar\sin2\phi \label{eq:fq2}
    \\
    &- 4\EZ\cdot\GB\cos\phi\Bigr]^{1/2}, \nonumber
\end{align}

with $\EZpar=\mathbf{n}\cdot\EZ$ and $\GBpar=\mathbf{n}\cdot\GB$ the components along the SO axis. The ASQ model keeps only the first line, whose harmonics, $\sin\phi$ and $\cos2\phi$, are invariant under $\phi\to\pi-\phi$; the ASQ spectrum is therefore symmetric about $\phi=\pi/2$ and $3\pi/2$. The cosine field breaks this symmetry. Being itself first harmonic in $\phi$, it interferes with the Zeeman field at the first harmonic, $\EZ\cdot\GB\cos\phi$, and with the SO field at the second, $\ESO\GBpar\sin2\phi$, both odd under $\phi\to\pi-\phi$, whereas $|\GB|^2$ only adds an even $\cos2\phi$ harmonic.

In the next section, we fully characterize the spectrum of the AHSQ  and discuss $f_q(\phi)$ for arbitrary orientations of the Zeeman field $\EZ$, the SO axis $\mathbf{n}$ and the field-linear cosine vector $\GB$ (which we refer to as the cosine field), with different limits summarized in the panels of Fig. \ref{fig:figSP}.

\section{Spectral properties}\label{sec:spectrum}
\begin{figure}[t]
    \centering
    \includegraphics[width=\linewidth]{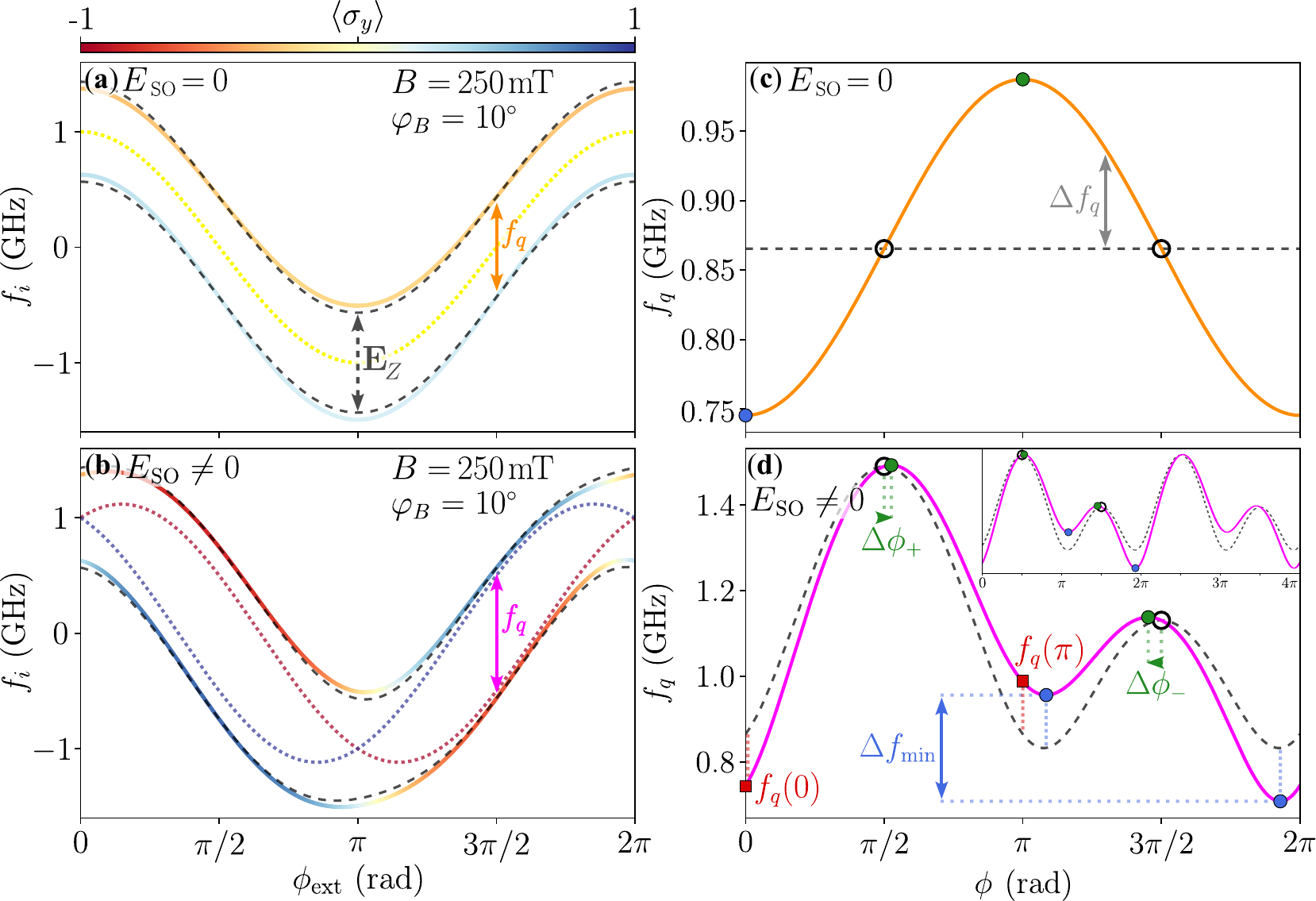}
    \caption{\textbf{Energy spectrum of the AHSQ.} \textbf{(a, b)} Spin-resolved energy levels $E_\pm/h$ as a function of $\phi$ at in-plane $B=250$ mT along $(\varphi_B,\theta_B)=(10^\circ,90^\circ)$. The color scale gives the spin polarization $\langle\sigma_y\rangle$ along the spin-orbit axis. Dotted lines show the spectrum for zero magnetic field, whereas black dashed lines show the spectrum for $\GB=0$ (coincident with the ASQ result). \textbf{(c, d)} Qubit frequency $f_q$ for the same field configuration, with (solid) and without (dashed) the $\GB$ term; $\Delta f_q$ denotes their difference. Open circles mark $\phi=\pi/2$ and $3\pi/2$, where the $\GB$ contribution vanishes identically and ASQ and AHSQ coincide. Green (blue) dots mark the maxima (minima) of $f_q$. In (d), red squares indicate $f_q(0)$ and $f_q(\pi)$, which admit closed-form expressions, Eq. (\ref{eq:fq_fixedpoints}). For $\GB=0$, the maxima lie exactly at $\phi=\pi/2$ and $3\pi/2$ (open circles) and the two minima are degenerate. A finite $\GB$ lifts the degeneracy of the minima by $\Delta f_\min$ and displaces the maxima by $\Delta\phi_\pm$ (see Appendix \ref{app:spectrum}). Inset: $f_q$ over $0\le\phi\le4\pi$, illustrating its overall shape and $2\pi$ periodicity. Top row: $\ESO=0$; bottom row: $\ESO/h=0.5$ GHz. Remaining parameters in Table \ref{tab:parameters}.}
    \label{fig:figSP}
\end{figure}

The Larmor frequency term $\mu_B(\gmat-\gB\cos\phi)\mathbf{B}$ in Eq.~\eqref{eq:larmor} has the form of a Zeeman term with a phase-dependent $g$-matrix. This term is odd in $\mathbf{B}$ but even in $\phi$ and $f_q(-\phi,-\mathbf{B})=f_q(\phi,\mathbf{B})$, as required by time-reversal symmetry. The valence-band origin of $\GB$ leads to: (i) $\gB \not\propto\gmat$ since the HH dot that dominates the Zeeman response, the virtual light-hole states behind magnetotunnel, and the proximitized gas behind the Knight term, all have different magnetic anisotropies (Appendix \ref{appendix:bandmodel}). The phase therefore modulates the direction of the Zeeman response as well as its magnitude; (ii) the relative size of the two vectors, $|\GB|/|\EZ|=|\gB\mathbf{b}|/2|\gmat\mathbf{b}|$, with $\mathbf{b}=\mathbf{B}/B$, depends only on the field direction and is strongly anisotropic.

At $\mathbf{B}=0$ the extra contributions from $\GB$ vanish and we recover the physics of a standard ASQ, dotted lines in Figs.~\ref{fig:figSP}(a,b). For $\ESO=0$, Fig.~\ref{fig:figSP}(a), the spectrum is a degenerate doublet $E_0\cos\phi$, while for $\ESO\neq0$, Fig.~\ref{fig:figSP}(b), it splits into two fully-polarized branches along $\mathbf{n}$, $E_0\cos\phi\pm\ESO\sin\phi$. 

For $\bf{B} \neq 0$ and $\ESO=0$, the ASQ qubit frequency $f_q$ is independent of $\phi$, dashed line in Fig.~\ref{fig:figSP}(c)~\footnote{This regime would correspond to the experiments in planar Ge junctions where the zero-field SO splitting seems negligible \cite{PRXQuantum.5.030357,tenkate2025finite}.}.
In contrast, in Eq.~(\ref{eq:fq-noSO}) $f_q$ acquires phase dependence and is monotonic in $\cos\phi$
for $|\EZ\cdot\GB|>2|\GB|^2$, with $\phi_\min=0$ and $\phi_\max=\pi$ for $\EZ\cdot\GB>0$ [blue and green dots in Fig. \ref{fig:figSP}(c)], and shows a dependence with opposite sign for $\EZ\cdot\GB<0$. For $|\EZ\cdot\GB|<2|\GB|^2$, which requires nearly perpendicular $\EZ$ and $\GB$ since generally $|\GB|\ll|\EZ|$, both $\phi=0$ and $\pi$ are maxima, and a pair of minima appears at $\cos\phi_\min=\EZ\cdot\GB/2|\GB|^2$; these additional phase sweet spots will be covered in Sec. \ref{sec:sweetspots}. 
Relative to the Zeeman frequency, the modulation (about $30\%$ in Fig.~\ref{fig:figSP}(c))
\begin{equation}
    \frac{f_q(\pi)-f_q(0)}{f_q(\pi/2)} \simeq \frac{4\ez\cdot\GB}{|\EZ|} = \frac{2(\gmat\mathbf{b})\cdot(\gB\mathbf{b})}{|\gmat\mathbf{b}|^2},
    \label{eq:fq_pi_0}
\end{equation}
depends only on the field direction $\mathbf{b}$. 
In Eq.~(\ref{eq:fq-noSO}) the component along the Zeeman field, $\ez\cdot\GB$, modulates the magnitude of the splitting linearly in $\cos\phi$ while the transverse component, $\ez\times\GB$, tilts the quantization axis: between $\phi=0$ and $\pi$, it rotates by $\simeq4|\ez\times\GB|/|\EZ|=2|\gmat\mathbf{b}\times\gB\mathbf{b}|/|\gmat\mathbf{b}|^2$, independent of the field magnitude and about $5^\circ$ in Fig. \ref{fig:figSP}(a).

For $\bf{B} \neq 0$ and arbitrary $\ESO$,  $f_q(\phi)$ in Eq. (\ref{eq:fq2}) is generally asymmetric about $\phi=\pi/2$, see Fig.~\ref{fig:figSP}(b,d). As a function of $\GB$ and $\ESO$
\begin{equation} \label{eq:fq_fixedpoints}
\begin{aligned}
    hf_q(0) &= |\EZ-2\GB|, & hf_q(\pi) &= |\EZ+2\GB|,
    \\
    hf_q(\tfrac{\pi}{2}) &= |\EZ-2\ESO\mathbf{n}|, & hf_q(\tfrac{3\pi}{2}) &= |\EZ+2\ESO\mathbf{n}|,
\end{aligned}
\end{equation}
which enables the estimation of $\ESO$ and $\GB$ through measurements at different phases.

For $|\EZpar|<2\ESO$, $f_q(\phi)$ forms a double well in $\phi$. For $\GB=\mathbf{0}$ (ASQ), dashed line in Fig. \ref{fig:figSP}(d), the double well has maxima at $\phi_\max=\pi/2$ and $3\pi/2$ and two degenerate minima at $\phi_\min$ and $\pi-\phi_\min$, with $\sin\phi_\min=\EZpar/2\ESO$.
For $\GB\neq \mathbf{0}$, to first order in the cosine field, the difference with the ASQ ($\GB=\mathbf{0}$) frequency, $\Delta f_q=f_q-f_q^\mathrm{ASQ}$, is
\begin{equation}\label{eq:dfq1}
    h\Delta f_q(\phi)\simeq-2\cos\phi \,\w_0(\phi)\cdot\GB,
\end{equation}
with $\w_0$ the direction of the ASQ Larmor vector. At both minima $\w_0=\eperp\equiv(\EZ-\EZpar\mathbf{n})/\EZperp$, lifting their degeneracy by
\begin{equation}\label{eq:dfmin}
    h\,\Delta f_\min\simeq 4|\GBperp\cos\phi_\min| = 4|\GBperp|\sqrt{1-(\EZpar/2\ESO)^2}\,,
\end{equation}
with $\GBperp=\eperp\cdot\GB$; in Fig.~\ref{fig:figSP}(d), $\Delta f_\min\simeq0.25$~GHz, about $30\%$ of the ASQ gap $\EZperp/h$. 
The cosine field also displaces the maxima by smaller shifts $\Delta\phi_\pm$, marked in Fig.~\ref{fig:figSP}(d) and derived in Appendix~\ref{app:spectrum} from the decomposition of $\GB$ into its three components.

Because $\EZ$ and $\GB$ are set by different $g$-matrices, the components of the cosine field, and with them the features above, change as the field is rotated (see Appendix~\ref{app:spectrum}); relative to the Zeeman field they depend on the direction only, whereas relative to $\ESO$ they grow linearly with $B$. The figures use the representative effective parameters of Table~\ref{tab:parameters}, motivated in Appendices~\ref{appendix:microscopic-model}--\ref{appendix:barriers}: for the doublet $\gmat=\mathrm{diag}(0.24,-0.39,7.32)$, compatible with the $g$-factors measured in recent Ge hybrid devices~\cite{Katsaros-granularAl}, and for the cosine field $\gB\simeq10^{-2}\,\mathrm{diag}(3.7,1.0,-10.6)$. 
\begin{figure*}[ht]
     \centering
     \includegraphics[width=\textwidth]{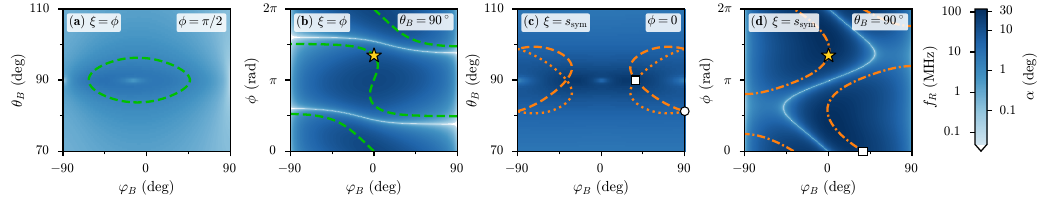}
     \caption{\textbf{Resonant drive at $f_q=2$ GHz.} Rabi frequency $f_R$ (left scale),  Eq.~(\ref{eq:rabi}), for reference pulses of the phase ($\delta\phi=0.1$\,rad; \textbf{a}, \textbf{b}) or of the symmetric barrier coordinate ($\delta s_\mathrm{sym}=0.05$; \textbf{c}, \textbf{d}); white: $f_R$ below $0.05$~MHz. Phase sweet lines in the phase panels; in the barrier panels sweet lines of $s_L$ (dashed) and $s_R$ (dotted), dash-dot in the plane, where the two coincide. Circle, square and star: the working points of Sec.~\ref{sec:sweetspots} (Fig.~\ref{fig:sweetness}), at the field of this protocol; the square at $\phi=0$ in \textbf{(d)}. \textbf{(a, c)} Field-direction dependence near the plane of the hole gas, at $\phi=\pi/2$ (a) and $\phi=0$ (c). \textbf{(b, d)} Phase dependence for in-plane fields ($\theta_B=90^\circ$). $E_{\rm SO}/h=0.5$ GHz. Remaining parameters in Table~\ref{tab:parameters}. The Rabi frequency for resonant AC operations shown here can be directly related to the hop angle $\alpha$ for baseband DC operation by comparing Eq.~(\ref{eq:rabi}) with Eq.~(\ref{eq:hop-linear}), see subsection~\ref{baseband}. We emphasize this by showing on the right side of the color bar the hop angle $\alpha$ on a logarithmic scale, either for a change $\Delta\phi=0.5$\,rad (a,b) or $\Delta s_\mathrm{sym}=0.25$ (c,d), centered on the corresponding operating point.}
     \label{fig:resonant}
\end{figure*}
\section{Qubit manipulation}\label{sec:manipulation}
At fixed magnetic field, the spin can be manipulated via the superconducting phase controlled by flux through a SQUID loop
~\cite{Hays_Science2021,Pita-Vidal_NatPhys2023}, and via the two barrier gates.
The phase acts through the Andreev harmonics in Eq.~(\ref{eq:larmor}), while the barriers change the hybridization of Sec.~\ref{sec:model}; which knob is most efficient depends on the magnitude of $E_\mathrm{SO}$ and $\GB$, and on how fast each can be pulsed.

A barrier gate $T_\eta$ rescales the spin-conserving $V_\eta$ and spin-flip $\mathbf{W}_\eta$ tunnel amplitudes of its junction, together with the magnetotunnel corrections (Appendix~\ref{appendix:microscopic-model}). We set $V_\eta=s_\eta V_0$, where the dimensionless effective barrier coordinate $s_\eta$ is $1$ at the working point, and $V_0=200\, \mu eV$ from recent hybrid Ge experiments~\cite{Katsaros-granularAl} (Appendix~\ref{appendix:barriers}). We take mirror-related barriers as the reference device. Because of their distinct symmetry properties, it is natural to work with $s_\mathrm{sym} = (s_L + s_R)/2$ and $s_\mathrm{asym} = (s_L - s_R)/2$.

The knobs act on the qubit through the Larmor vector of Eq.~(\ref{eq:larmor}). A small change of parameter $\xi$ leads to the longitudinal and transverse susceptibilities
\begin{equation}
    \frac{\partial f_q}{\partial\xi} = \frac{\w\cdot\partial_{\xi}\Om}{2\pi} , \qquad \nu_{\xi} = \frac{|\w\times\partial_{\xi}\Om|}{2\pi} ,
    \label{eq:susceptibility}
\end{equation}
with $\w=\Om/\Omq$ for $f_q>0$. The longitudinal part shifts the qubit frequency, with a sweet spot where $\partial_{\xi}\Om\perp\Om$ (Sec.~\ref{sec:sweetspots}); the transverse part tilts the quantization axis. We consider two manipulation protocols: (i) resonant driving, which modulates a knob at the qubit frequency to enable Rabi oscillations, and (ii) baseband hopping (not considered before for hybrid qubits), which switches a knob diabatically between two settings and lets the spin precess about the new quantization axis~\cite{wang2024hopping}. 

\subsection{Resonant AC operation}
A time-dependent parameter modulation $\xi\rightarrow\xi(t)=\xi+\delta\xi\cos(2\pi f_qt)$
drives Rabi oscillations at
\begin{equation}
    f_R=\frac{\delta\xi}{4\pi}\,\bigl|\w\times \partial_{\xi}\Om\bigr|{}=\frac{\delta\xi}{2}\,\nu_{\xi},
    \label{eq:rabi}
\end{equation}
set by the transverse susceptibility of Eq.~(\ref{eq:susceptibility}). 
As an illustrative example, Fig.~\ref{fig:resonant} compares the drive channels at a common, representative qubit frequency: at every field direction and phase, the field magnitude is set to $f_q=2$~GHz (note that because the $g$-matrix is strongly anisotropic, the required field for this fixed $f_q$ varies widely, e. g. from $19$~mT along $z$ to $360$~mT along $y$ and $698$~mT along $x$, for $\phi=0$). The susceptibilities are evaluated at that fixed $\mathbf{B}$, with a field-independent parent gap. The Rabi frequencies are quoted for two reference pulses, $\delta\phi=0.1$~rad for the phase and $\delta s_\mathrm{sym}=0.05$, a $5\%$ change of the tunnel amplitudes, for the barriers; these amplitudes are examples, and since $f_R$ is linear in $\delta\xi$ [Eq.~(\ref{eq:rabi})] other values simply rescale the maps. The phase pulse is a flux modulation of $1.6\%$ of a flux quantum, within the range of flux drives in superconducting circuits~\cite{strand2013sideband}, and its frequency is accessible to flux lines: fast-flux modulation has been demonstrated at $0.85$~GHz~\cite{mckay2016tunable} and flux pumping at tens of GHz~\cite{yamamoto2008flux}. The barrier pulse is a gate-voltage modulation, which gate lines deliver at GHz frequencies. With this protocol, we now examine the two channels in more detail: the phase, which drives the spin through the cosine field and the SO term, and the barriers, which drive it through the hybridization with the proximitized regions.

\subsubsection{Phase driving}
The phase drives the spin through $\hbar\partial_\phi\Om=2\GB\sin\phi-2\ESO\mathbf{n}\cos\phi$. At $\phi=\pi/2$ [Fig.~\ref{fig:resonant}(a)] the drive is $\hbar\,\partial_\phi\Om=2\GB$ and $f_R=\delta\phi\,|\GB\times\w|/h$ which rotates the spin even for $\ESO=0$.
The $g$-matrices of the Zeeman and cosine fields are both diagonal, and the two fields are parallel along $x$, $y$, $z$. The SO term enters $\hbar\Om$ as $-2E_\mathrm{SO}\mathbf{n}$, tilting the quantization axis toward $y$; the drive therefore is purely longitudinal along $y$, where $\EZ$, $\GB$, and $\mathbf{n}$ are collinear, but reaches $f_R=6.6$~MHz along $x$, where the tilt is $30^\circ$. The SO term also shifts the phase sweet spot condition from $\EZ\cdot\GB=0$, where $\phi=\pi/2$ is a sweet spot for $\ESO=0$, to the condition $\Om\cdot\GB=0$ (the green loop in Fig.~\ref{fig:resonant}), crossing the plane at $\varphi_B=-62^\circ$ and $47^\circ$: on it the drive is fully transverse and protected against phase noise.

At $\phi=0$ and $\pi$ the cosine term vanishes, $\hbar\,\partial_\phi\Om=\mp2\ESO\mathbf{n}$ and $f_R=\delta\phi\,(E_\mathrm{SO}/h)\sin\vartheta$, with $\vartheta=\arccos(\w\cdot\mathbf{n})$. The plateau at $\phi=0$ reaches at most $50$~MHz [Fig.~\ref{fig:resonant}(b)], requiring $19$~mT along $z$ and up to $698$~mT in the plane. On $b_y=0$, where the phase is sweet, $\Om\perp\mathbf{n}$ and protection (see Section~\ref{sec:sweetspots}) and maximal drive coincide. Between these phases the two terms interfere, with the drive vanishing where $\partial_\phi\Om\parallel\Om$ and at $b_x=0$. The phase sweet lines (green) carry up to $16$~MHz at $|\varphi_B|\ge45^\circ$ and $15$--$50$~MHz near $b_y=0$.

\subsubsection{Barrier driving}
We focus on hybrid-specific electric driving through the hybridization (Sec.~\ref{sec:model}), setting aside $g$-matrix and SO modulation of the bare dot, extensively studied elsewhere for standard hole spins~\cite{crippa2018electrical,liles2021electrical,michal2021longitudinal,martinez2022hole,AbadilloPRL2023}. Differentiating Eq.~(\ref{eq:larmor}) under symmetric driving,
\begin{equation}
\begin{aligned}
    \hbar\,\partial_{s_\mathrm{sym}}\Om &= \partial_{s_\mathrm{sym}}\mathbf{E}_Z-2\,\partial_{s_\mathrm{sym}}\GB\cos\phi \\
    &\quad-2\,\partial_{s_\mathrm{sym}}E_\mathrm{SO}\,\mathbf{n}\sin\phi.
\end{aligned}
\label{eq:barrier-drives}
\end{equation}
The symmetric drive is a proximity-induced $g$-tensor modulation resonance ($g$-TMR): its Zeeman term captures the $g$-matrix change as weight moves between the dot and leads, with transverse components arising from their different anisotropies; the $E_\mathrm{SO}$ and $\GB$ terms come from the tunneling harmonics (Appendix~\ref{appendix:barriers}). At $\phi=0$ [Fig.~\ref{fig:resonant}(c)], the map does not depend on $E_\mathrm{SO}$;
the drive is strongest in the plane at $83$~MHz ($|\varphi_B|=27^\circ$) and vanishes along the principal axes. Along the phase [Fig.~\ref{fig:resonant}(d)], the cosine term reverses sign with respect to the Zeeman term between $\phi=0$ and $\pi$, dropping from $67$ to $36$~MHz at $\varphi_B=45^\circ$ independently of $\ESO$, while the $\ESO$ term widens the modulation to $0$-$69$~MHz and raises the panel maximum to $119$~MHz.

For the reference pulses at $2$~GHz, the channels give $f_R/f_q\simeq0.5\%$ (negligible $\ESO$), $2.5\%$ ($E_\mathrm{SO}/h=0.5$~GHz), and $4\%$ ($s_\mathrm{sym}$ at $\phi=0$, up to $6\%$ for finite $\ESO$). For magnetic fields along $z$ at $\phi=0$, only the SO term and the antisymmetric drive survive (Appendix~\ref{app:asym}).

\subsection{Baseband DC operation \label{baseband}}
\begin{figure}[!t]
     \centering
     \includegraphics[width=\columnwidth]{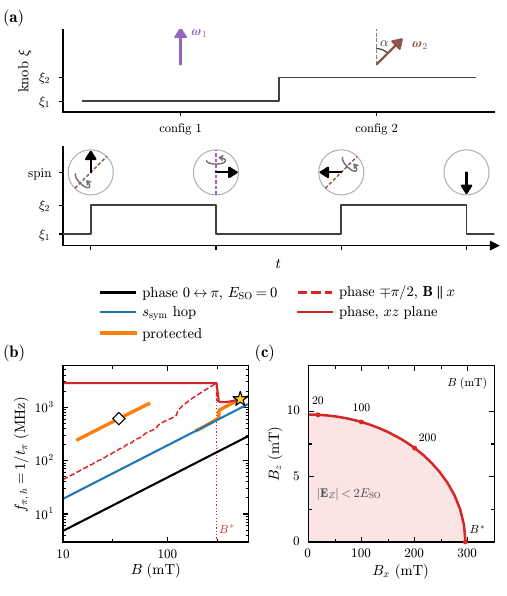}
     \caption{\textbf{Baseband hopping between two settings of one knob.} \textbf{(a)} Protocol: the knob switches between $\xi_1$ (axis $\w_1$) and $\xi_2$ (axis $\w_2$, tilted by $\alpha$); for $\alpha=45^\circ$, two half-period visits to $\xi_2$ separated by a half-period wait flip the spin. Clock faces: spin in the plane of the two axes at each switch, next precession axis (dashed) and its sense (gray arrow). \textbf{(b)} Hopping $\pi$-pulse frequency $f_{\pi,h}=1/t_\pi$ versus $B$ for the cosine-field phase hop $0\leftrightarrow\pi$ at $E_{\rm SO}=0$ (black) and the symmetric barrier hop $s_\mathrm{sym}\!:0.7\leftrightarrow1.3$ at $\phi=0$ (blue), each at the field direction of its largest hop angle, the phase hop $\mp\pi/2$ with $\mathbf B\parallel x$ (dashed red), the phase hop in the $xz$ plane (solid red: single visit on the ellipse of (c) up to $B^\ast{}=296$~mT (dotted line), free phases along $x$ above) and the protected hops of Sec.~\ref{sec:protected} (orange), in the mirror plane (diamond: $34$\,mT) and for $\mathbf B\parallel x$ (star: $499$\,mT). \textbf{(c)} Fields $(B_x,B_z)$ of the single-visit phase hop, $|\mathbf E_Z|=2E_{\rm SO}$ (dots labeled by $B$ in mT); it meets the $B_x$ axis at $B^\ast$. $E_{\rm SO}/h=0.5$\,GHz except for the black line in (b).}
     \label{fig:hopping}
\end{figure}
Operations relying on baseband hopping are determined by the hop angle $\alpha=\arccos|\w_1\cdot\w_2|\le90^\circ$ between the quantization axes at two knob settings $\xi_1$ and $\xi_2$, which sets how far the spin rotates when a parameter of the system, $\xi$, is changed between $\xi_1$ and $\xi_2$. For a small jump $\Delta\xi=\xi_2-\xi_1$,
\begin{equation}\label{eq:hop-linear}
    \alpha\simeq\frac{|\Delta\xi|\,\nu_{\xi}}{f_q}=2\,\frac{|\Delta\xi|}{\delta\xi}\,\frac{f_R}{f_q},
\end{equation}
to first order in $\Delta\xi$.
Fig.~\ref{fig:resonant} maps hop angles via its right scale.

Figure~\ref{fig:hopping}(a) illustrates the protocol for $\alpha=45^\circ$. A half-period at $\xi_2$ moves the spin, initially aligned with $\boldsymbol{\omega}_1$, by $2\alpha=90^\circ$ away from $\w_1$; a half-period wait at $\xi_1$ reflects it about $\w_1$; a second visit completes the flip. In general, a $\pi$ rotation needs $N=\lceil90^\circ/\alpha\rceil$ visits separated by $N-1$ waits, with dwell times adjusted to land the spin on $-\w_1$; in the many-visit limit~\cite{martinez2026disorder},
\begin{equation}
    f_{\pi,h}\approx \frac{4\alpha}{\pi}\frac{|f_1||f_2|}{f_1+f_2},
    \label{eq:fpih}
\end{equation}
which may reach hundreds of MHz to GHz even at low fields; $f_{1,2}$ are the Larmor frequencies at points $\xi_{1,2}$ and $t_\pi=1/f_{\pi,h}$ the sequence duration. For a small jump at nearly equal frequencies, $f_{\pi,h}\approx(4/\pi)(|\Delta\xi|/\delta\xi)f_R$: at the star of Fig.~\ref{fig:resonant}(d), $\Delta s_\mathrm{sym}=0.25$ gives a $27^\circ$ tilt and $f_{\pi,h}=640$~MHz, against $f_R=98$~MHz for the reference sinusoidal pulse.

For Andreev spins, switching times between configurations must satisfy $h/\Delta\approx20\ \text{ps}\ll\tau_\mathrm{switch}\ll\min(1/f_1,1/f_2)$. Hopping of Ge hole spins has used Larmor periods of $7$~ns~\cite{wang2024hopping}, and baseband flux pulses for superconducting qubits are shaped on the ns scale~\cite{rol2020cryoscope,zhang2021fastflux}; the GHz hops below require switching within tens of ps and represent optimal scenarios, though slower pulses can be adapted to hardware constraints.

\subsubsection{Phase hops}
Even with negligible $E_\mathrm{SO}$, a phase hop enables qubit rotations through the cosine field. The widest hop is $\phi=0\leftrightarrow\pi$, between $\Om_{1,2}=(\mathbf{E}_Z\mp2\GB)/\hbar$, with both ends at trivial phase sweet spots. The hop angle is independent of the field amplitude, vanishes for $\mathbf{B}$ along the principal axes since at those fields $\EZ\parallel\GB$ and the hop angle reaches a maximum of $\alpha=10^\circ$ at $|\varphi_B|\simeq32^\circ$. Under these conditions, a qubit flip takes nine visits at any field, with frequency growing linearly with $B$ [black line in Fig.~\ref{fig:hopping}(b)].

With non-negligible $E_\mathrm{SO}$, the hop $\phi=-\pi/2\to\pi/2$ can flip the spin in a single visit: $\Om_{1,2}=(\mathbf{E}_Z\pm2E_\mathrm{SO}\mathbf{n})/\hbar$, which are perpendicular to each other ($\Om_1\perp\Om_2$) when $|\mathbf{E}_Z|=2E_\mathrm{SO}$, satisfied along $x$ at $B^\ast=2\ESO/(\mu_B|g_{xx}|)=296$~mT [dotted red line in Fig.~\ref{fig:hopping}(b)]. At other field amplitudes the hop angle is $2\arctan(|\mathbf{E}_Z|/2E_\mathrm{SO})$ below $B^\ast$ and $2\arctan(2E_\mathrm{SO}/|\mathbf{E}_Z|)$ above, with the dashed line jumping wherever one less visit suffices.

The single visit is recovered below $B^\ast$ by tilting the field into the $xz$ plane [solid red line in Fig.~\ref{fig:hopping}(c)], where $\mathbf{E}_Z\perp\mathbf{n}$ and the pair $\phi=\mp\pi/2$ has equal Larmor frequencies. The condition $|\mathbf{E}_Z|=2E_\mathrm{SO}$ becomes the ellipse $(g_{xx}B_x)^2+(g_{zz}B_z)^2=(2E_\mathrm{SO}/\mu_B)^2$, with semi-axes $B^\ast=296$~mT along $x$ and $9.8$~mT along $z$. Since $|g_{zz}|\gg|g_{xx}|$ the ellipse is very flat: a single visit flips the spin for any field from $9.8$ to $296$~mT with $B_z\le9.8$~mT. On the ellipse $f_{\pi,h}=4\sqrt2\,E_\mathrm{SO}/h=2.83$~GHz, independent of field. A $y$-component makes the frequencies unequal while keeping $\alpha=90^\circ$: for $\mathbf{B}\simeq(37.6,92.3,8.36)$~mT, $f_1=1.0$ and $f_2=1.73$~GHz give $f_{\pi,h}=2f_2=3.46$~GHz, enabling extremely fast $\pi$ rotations for relatively low magnetic fields. Above $B^\ast$ the solid line follows the best hop along $x$ with both phases free, dropping to about $1.2$~GHz.

\subsubsection{Barrier hops}
For the symmetric barrier hop at $\phi=0$, the hop angle $\alpha$ reaches $24^\circ$ at $|\varphi_B|\simeq27^\circ$ for $\Delta s_\mathrm{sym}=0.25$. A swing $s_\mathrm{sym}: 0.7\leftrightarrow1.3$ changes the dot and lead $g$-matrix weights and rescales the cosine field: $g_{xx}$ falls from $0.32$ to $0.13$ at the open end, where the cosine field subtracts a further $0.11$. For an in-plane field near $x$, $\Om$ swings from the $x$ axis toward $y$, reaching $\alpha=66^\circ$ at $|\varphi_B|=13^\circ$, and a flip takes two visits at any field [blue line in Fig.~\ref{fig:hopping}(b)].

At $B^\ast$, the $\pi$-sequences give $f_{\pi,h}=2.83$~GHz for the single-visit SO phase hop ($t_\pi=0.35$~ns), $569$~MHz for the symmetric barrier hop ($1.8$~ns), and $143$~MHz for the cosine-field hop ($7.0$~ns), against $t_\pi=10$~ns and $4.2$~ns for the resonant SO phase and strongest barrier drives. The price of speed is timing precision: a $5$~ps dwell-time error costs a spin-flip infidelity of $5\times10^{-4}$ for the single visit, while static errors of $1\%$ in the phase swing or field cost less than $2\times10^{-4}$.

\begin{figure*}[ht]     \centering
    \includegraphics[width=\textwidth]{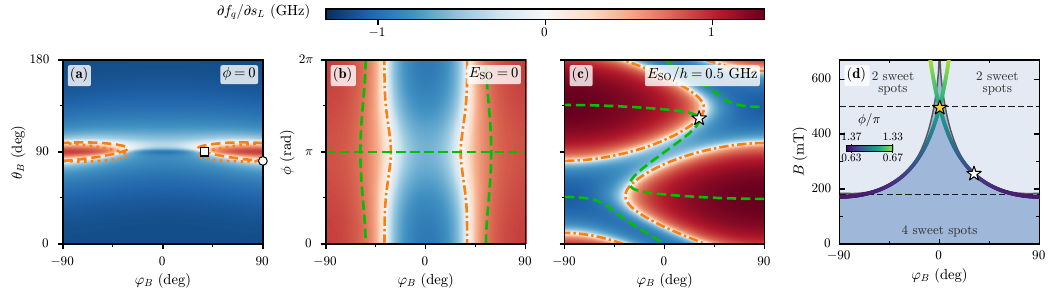}
     \caption{\textbf{Barrier and phase sweet lines.} \textbf{(a--c)} Longitudinal susceptibility $\partial f_q/\partial s_L$ to the left barrier at $B=255$~mT (signed log scale), with the sweet lines $\partial f_q/\partial\xi=0$ of the barriers (orange; $s_L$ dashed, $s_R$ dotted, dash-dot where they coincide) and of the phase (green, dashed). \textbf{(a)} Versus field direction at $\phi=0$, where the result is independent of $E_\mathrm{SO}$. Circle, square: sweet spots of both barriers. \textbf{(b, c)} Versus $\varphi_B$ and $\phi$ for in-plane fields ($\theta_B=90^\circ$), for $E_\mathrm{SO}=0$ (b) and $E_\mathrm{SO}/h=0.5$~GHz (c). \textbf{(d)} Number of phase sweet spots per period versus $\varphi_B$ and in-plane $B$, for $E_\mathrm{SO}/h=0.5$~GHz; dashed lines: $180$ and $500$~mT [Figs.~\ref{fig:phase-maps}(a, b)]. Colored curve: simultaneous sweet spots of the phase and both barriers, colored by their phase. Stars: unified sweet spots of (c) (white) and of Figs.~\ref{fig:resonant} and \ref{fig:noise} (yellow, $f_q=2$~GHz). Other parameters in Table~\ref{tab:parameters}.}
     \label{fig:sweetness}
\end{figure*}
\section{Sweet spots and coherence}\label{sec:sweetspots}
The knobs that rotate the spin through the susceptibilities of Eq.~(\ref{eq:susceptibility}) also expose it to noise: the phase to flux noise, the barriers to the charge noise that limits hole spin qubits in Ge today. The longitudinal susceptibility provides the first-order correction that dephases the qubit. The transverse susceptibility, which drives spin rotations (Sec.~\ref{sec:manipulation}), enables relaxation processes and, at sweet spots, where $f_q$ is insensitive to a knob, adds second-order dephasing. We locate these sweet spots, ideally shared by all three knobs (Fig.~\ref{fig:sweetness}), and estimate the dephasing they suppress.

Charge noise acting on the $g$-matrix and SO interaction affects any hole spin~\cite{bosco2021hole, michal2023tunable, mauro2024geometry} and limits coherence to several $\mu$s~\cite{liles2021electrical,piot2022single, hendrickx2024sweet, bassi2026optimal}; in-plane fields make a pristine device sweet to it~\cite{AbadilloPRL2023} and minimize dephasing due to hyperfine interaction~\cite{bosco2021fully,hendrickx2024sweet}, since it is Ising-like along the growth axis~\cite{fischer2008spin,testelin2009hole}. We focus here on charge noise acting through the hybridization with the proximitized 2DHGs, which can dominate, and on flux noise through the phase.

The noise in each knob is a classical Gaussian variable with $1/f$ spectrum $S_{\xi}(\omega)=2\pi A_{\xi}^2/|\omega|$ above an infrared cutoff $\omega_\mathrm{ir}$, $A_{\xi}$ being its amplitude at $1$~Hz ($E_0$ drops out of $f_q$ and does not dephase). In the second-cumulant approximation (Appendix~\ref{appendix:noise}), Ramsey coherence decays over a time $t$ as $\exp[-(t/T_\varphi)^2]$, with $T_\varphi^{-2}=\sum_n(T_\varphi^{(n)})^{-2}$ summing first- and second-order terms, the latter relevant at sweet spots:
\begin{equation}\label{eq:noise-Tphi}
    \begin{aligned}
        &\frac{1}{T_\varphi^{(1)}} = 2\pi A_{\xi}\left|\frac{\partial f_q}{\partial\xi}\right|\sqrt{|\ln\omega_\mathrm{ir}t|},
        \\
        &\frac{1}{T_\varphi^{(2)}} = 2\pi A_{\xi}^2\left|\frac{\partial^2 f_q}{\partial\xi^2}\right||\ln\omega_\mathrm{ir}t|,
    \end{aligned}
\end{equation}
with $A_{\xi}$, $\omega_\mathrm{ir}$ and $t$ in Table~\ref{tab:noise-params}. On sweet lines $T_\varphi^{(1)}$ diverges and the curvature
\begin{equation}\label{eq:noise-curvature}
    \frac{\partial^2 f_q}{\partial\xi^2} = \frac{\w\cdot\partial_{\xi}^2\Om}{2\pi} + \frac{\nu_{\xi}^2}{f_q}
\end{equation}
takes over; its second term is a level repulsion: a transverse displacement lengthens $\Om$ at second order. The transverse response also relaxes the qubit, at the golden-rule rate [Eq.~(\ref{eq:app-T1}), with the $1/f$ spectrum extrapolated to $f_q$]
\begin{equation}\label{eq:noise-T1}
    \frac{1}{T_1} = \frac{2\pi^2A_{\xi}^2\nu_{\xi}^2}{f_q} ,
\end{equation}
so $T_1\simeq(|\ln\omega_\mathrm{ir}t|/\pi)T_\varphi^{(2)}\approx 3T_\varphi^{(2)}$ where the level repulsion dominates the curvature.

\subsection{Charge sweet spots and barrier noise}\label{sec:barrier-noise}
The doublet $g$-matrix averages those of the dot and the leads with weights $\propto V_\eta^2\propto s_\eta^2$, and these differ strongly: the 2DHG in contact with Al has a much smaller out-of-plane component and a weaker anisotropy than the Ge dot~\cite{adelsberger2023microscopic} (Table~\ref{tab:parameters}). Barrier fluctuations shift the weights and make $\Om$ fluctuate.

Figure~\ref{fig:sweetness}(a) shows the response to $s_L$ at $\phi=0$. There, the SO term drops out of $\Om$ and $\partial_{s_\eta}\Om$, Eq.~\eqref{eq:larmor}, and the cosine term corrects the $g$-matrix response but keeps its sign pattern (Appendix~\ref{appendix:barriers}), thus the map holds for any $E_\mathrm{SO}$. Opening the barriers pulls the components of $\gmat$ toward its lead value: $g_{zz}$ drops steeply, the small $g_{xx}$ shrinks toward zero and $|g_{yy}|$ grows. The $g_{zz}$ drop is due to the proximity renormalization and the largest $g$-matrix effect in the device. It makes the susceptibility large and negative for any appreciable $B_z$, the main reason why barrier noise dominates out of the sweet lines. In the plane, the susceptibility is negative near $x$, positive near $y$, and vanishes on a $B$-independent cone around $y$, $\pm53^\circ$ wide in the plane ($|\varphi_B|=37^\circ$) but only about $9^\circ$ out of it, as the $z$ response is much larger. The cone requires different dot and lead anisotropies: proportional $g$-matrices would rescale $\Om$ without rotating it, leaving only the cosine field.

The $s_R$ susceptibility is mirror-symmetric with respect to the $s_L$ one about $\theta_B=90^\circ$, the two coinciding in that plane and on $b_x=0$. Spin-orbit coupling and the proximity effect tilt the 2DHG $g$-matrices about $\mathbf{n}$, with off-diagonal $g_{\mathrm{SC},xz}$, $g_{\mathrm{SC},zx}$ opposite in the two leads. Hence, the two sweet lines move slightly apart, to opposite sides of the plane (dashed, dotted). Both barriers are sweet only where their sweet lines cross, in the plane of the hole gas (square) and in the mirror plane $b_x=0$ (circle), for any $B$ and $E_\mathrm{SO}$ at $\phi=0$.

In the plane the two lines coincide. For $\ESO=0$ [Fig.~\ref{fig:sweetness}(b)] the line traces the cone, bent by the cosine term from $|\varphi_B|=37^\circ$ at $\phi=0$ to $32^\circ$ at $\phi=\pi$, for any $B$. For finite $\ESO$ [Fig.~\ref{fig:sweetness}(c)] the barriers also rescale the SO field: where its contribution to $\Omega_y$ opposes a larger Zeeman one, it grows faster, thus opening the barriers shrinks $|\Omega_y|$ and the response along $\mathbf{n}$ is negative (positive elsewhere). The sweet lines lie where this balances the loss of $|\Omega_x|$: near $\mathbf{B}\parallel x$, where $\mathbf{E}_Z\perp\mathbf{n}$, the SO term alone creates this balance at four phases per azimuth; near $\mathbf{B}\parallel y$ the lines approach $\phi=0$ and $\pi$, where the SO field vanishes.

A barrier gate sets $s_\eta$ exponentially, and the electrochemical noise of hole dots in planar Ge gives $A_s\sim10^{-3}$ for barriers of a few meV, independently for each barrier (Appendix~\ref{appendix:noise}, Table~\ref{tab:noise-params}). The hybridization that makes the barriers fast spin knobs hence makes barrier noise the dominant dephasing channel (Sec.~\ref{sec:noise}), at the worst working points comparable to hyperfine noise in InAs ASQs~\cite{Hays_Science2021,hoffman2024decoherence}, highlighting the importance of working at charge-noise sweet spots.

The plunger gate sets the dot level $\delta$ relative to the superconductor, measured from the middle of the Coulomb valley. As $\Om$ is even in $\delta$ in our model (Appendix~\ref{appendix:noise}), $\delta=0$ is sweet at every field and phase~\cite{Geier_PRR2024}: plunger noise acts only at second order, at a rate $\propto(2A_\delta/U)^2$ with the charging energy $U$ three orders of magnitude above the plunger fluctuations, and adds a smaller contribution, relevant only on the barrier sweet lines, where barrier noise is also of second order.

\begin{figure*}
    \includegraphics[width=\textwidth]{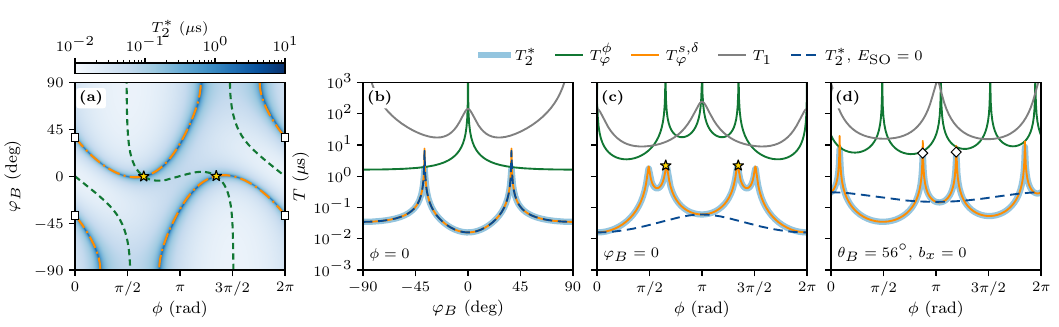}
    \caption{\textbf{Coherence budget at $f_q=2$~GHz}, the field magnitude being set at each point to reach it. \textbf{(a)} $T_2^*$ from flux, barrier and plunger noise (first and second order) and relaxation, versus $\phi$ and $\varphi_B$ for in-plane fields and $\ESO/h=0.5$~GHz (log scale). Orange dash-dot, green dashed: barrier and phase sweet lines; stars: unified sweet spots [yellow star of Fig.~\ref{fig:sweetness}(d)]; squares: sweet spots of both barriers at $\phi=0$. \textbf{(b)} Cut at $\phi=0$ [left edge of (a)]: flux ($T_\varphi^\phi$) and gate ($T_\varphi^{s,\delta}$, barriers and plunger) dephasing times, $T_1$, $T_2^*$, and (dashed) $T_2^*$ for $\ESO=0$, which differs only near the squares. \textbf{(c)} Same along $\varphi_B=0$ [$\mathbf{B}\parallel x$, midline of (a)], $0.19^\circ$ from the stars (drawn at their own phase and $T_2^*$); for $\ESO=0$ this cut meets no barrier sweet line. \textbf{(d)} Same versus $\phi$ in the mirror plane $b_x=0$ at $\theta_B=56^\circ$ ($29$--$35$~mT). Diamonds: phases of the mirror-plane hop of Fig.~\ref{fig:hopping}(b), sweet to both barriers. Noise parameters in Table~\ref{tab:noise-params}, others in Tables~\ref{tab:parameters} and \ref{tab:resonator-params}.}
    \label{fig:noise}
\end{figure*}

\subsection{Phase sweet spots and flux noise}\label{sec:flux-noise}
The phase is sweet at the extrema of $f_q(\phi)$ [Figs.~\ref{fig:figSP}(c, d), Sec.~\ref{sec:spectrum}], where $\Om\perp\partial_\phi\Om$, with $\hbar\,\partial_\phi\Om=2\GB\sin\phi-2E_\mathrm{SO}\mathbf{n}\cos\phi$. For $\ESO=0$ this occurs at $\phi=0,\,\pi$ for any field direction and at $\cos\phi^\ast=\mathbf{E}_Z\cdot\GB/2|\GB|^2$; as the Zeeman field dominates the cosine field, the latter requires them to be nearly perpendicular, which in the plane happens only for $|\varphi_B|=54^\circ$--$59^\circ$ [near-vertical green lines in Fig.~\ref{fig:sweetness}(b)]. These sweet spots signal the field-linear cosine term, which makes the phase-dependent part of $\Om$ a vector that can be perpendicular to $\mathbf{E}_Z$, unlike the scalar $E_0\cos\phi$ of a conventional junction.

For finite $\ESO$, the double well [Fig.~\ref{fig:figSP}(d)] has four phase sweet spots per period, two minima and two maxima, while $|E_Z^\parallel|<2E_\mathrm{SO}$ (for $\mathbf{B}\parallel y$ the minima are zero-gap crossings instead); at larger fields some of the minima merge with a maximum, leaving two. In the full model [Fig.~\ref{fig:sweetness}(d)] this boundary lies at $2E_\mathrm{SO}/\mu_B|g_{yy}|=185$~mT for $\mathbf{B}\parallel y$ and rises toward $x$; the cosine field lowers it away from $y$ and, along $x$, where $E_Z^\parallel$ vanishes, alone reduces four to two above $0.70$~T. Appendix~\ref{app:phase-sweet} maps the phase susceptibility on both sides and gives the exact sweet condition and an approximate analytic boundary.

Away from the sweet spots, flux noise dephases the qubit at first order. As the phase is the loop flux in units of the flux quantum over $2\pi$, $1/f$ flux noise is a weak phase noise, $A_\phi\sim10^{-5}$~\cite{PhysRevLett.97.167001,PhysRevB.89.020503} (Table~\ref{tab:noise-params}), and
\begin{equation}\label{eq:noise-flux-bound}
    T_\varphi^{(1)} \geq \frac{\hbar}{2(\ESO+|\GB|)A_\phi\sqrt{|\ln\omega_\mathrm{ir}t|}},
\end{equation}
a microsecond-scale bound for $\ESO/h=0.5$~GHz, approached near $\sin\phi=0$ for fields along $\pm\mathbf{n}$, where the phase susceptibility saturates at $\pm2\ESO/h$ (Appendix~\ref{app:phase-sweet}). $T_\varphi^{(1)}$ grows away from there and diverges on the phase sweet lines, where flux noise, acting only through Eq.~(\ref{eq:noise-curvature}) and suppressed by $A_\phi^2$, dephases beyond the millisecond scale at $f_q=2$~GHz.

\subsection{Simultaneous sweet spots}
For negligible $\ESO$ [Fig.~\ref{fig:sweetness}(a)] the barrier sweet line crosses the trivial phase sweet spots $\sin\phi=0$ (square at $\phi=0$): without zero-field splitting, these in-plane directions are sweet to all three knobs at any field. For finite $\ESO$ [Fig.~\ref{fig:sweetness}(c)] all three knobs are sweet where barrier and phase sweet lines cross (stars in Fig.~\ref{fig:sweetness}). As these two conditions fix two of $\varphi_B$, $\phi$ and $B$ in the plane, the triple sweet spots form a one-parameter family [colored curve in Fig.~\ref{fig:sweetness}(d)], from $\mathbf{B}\parallel y$ at $171$~mT, where $f_q\to0$, through $\mathbf{B}\parallel x$ at $499$~mT toward larger fields, its two branches related by $(\varphi_B,\phi)\to(-\varphi_B,2\pi-\phi)$. Every term of $\Om$ and its derivatives is linear in $B$ or $E_\mathrm{SO}$; therefore, rescaling both by a common factor preserves all sweet conditions: a larger zero-field splitting moves the family to proportionally larger fields and qubit frequencies. 

The barrier sweet lines matter most, as barrier noise dominates (Sec.~\ref{sec:barrier-noise}); a phase sweet spot is needed only where the phase susceptibility is large or $\phi$ is biased through a noisy element. Besides the in-plane lines, which reach $\phi=0$ at the square of Fig.~\ref{fig:sweetness}(a), both barriers are sweet in the mirror plane $b_x=0$: at the circle of Fig.~\ref{fig:sweetness}(a) for $\phi=0$ and, for finite $\ESO$, at pairs of other phases. On both, the phase is in general unprotected and flux noise stays first order, within the bound of Eq.~(\ref{eq:noise-flux-bound}); only the unified family also protects the phase, at the cost of exact field alignment.

\subsection{Coherence budget}\label{sec:noise}
Figure~\ref{fig:noise} combines all channels, $1/T_2^*=1/(2T_1)+[\sum_n(T_\varphi^{(n)})^{-2}]^{1/2}$ over knobs and orders with mixed terms (Appendix~\ref{appendix:noise}), at the resonant-driving frequency $f_q=2$~GHz (Sec.~\ref{sec:manipulation}), to compare directly with gate times. Outside the barrier sweet lines, first-order barrier noise alone dominates $T_2^*$ ($37$~ns at the median of Fig.~\ref{fig:noise}(a), $15$~ns at its minimum), dephasing one to three orders of magnitude faster than flux noise ($T_\varphi^\phi\geq1.6$~$\mu$s, Sec.~\ref{sec:flux-noise}). Only on the barrier sweet lines, $T_2^*$ reaches $1.5$--$3$~$\mu$s; there first-order flux noise ($T_\varphi^\phi\geq1.9$~$\mu$s) competes with second-order barrier noise. At the sweet spot of both barriers, squares in Fig.~\ref{fig:noise}(b), the barrier and plunger curvatures alone would give $7.7$~$\mu$s, but flux noise limits $T_2^*$ to $1.8$~$\mu$s. For $\mathbf{B}\parallel x$ [Fig.~\ref{fig:noise}(c)] the four barrier sweet phases are curvature-limited, $T_\varphi^{s,\delta}=2.0$ and $2.4$~$\mu$s; at the stars, sweet spots to all three knobs, flux noise is negligible, but the barrier curvature still sets $T_2^*=2.2$~$\mu$s.

Relaxation is comparatively slow: Eq.~(\ref{eq:noise-T1}) gives $T_1\gtrsim9$~$\mu$s for barrier noise, shortest where the transverse barrier response is strongest, and $T_1\gtrsim0.1$~s for flux noise. On the barrier sweet lines relaxation contributes at most a tenth of $1/T_2^*$.

The in-plane magnetic field working points combine several sweet spots with fast manipulation (Sec.~\ref{sec:manipulation}), but the small in-plane $g$-factors may lead to them occurring at high magnetic fields. Through its large $g_{zz}$, the mirror plane $b_x=0$ gives similar protection at lower fields: at $\theta_B=56^\circ$ (about $30$~mT) both barriers are sweet at four phases [Fig.~\ref{fig:noise}(d)]. There $T_2^*=5$--$9$~$\mu$s, longer than at the in-plane simultaneous sweet spots, and limited by the barrier curvature and, as these are not phase sweet spots, by first-order flux noise.

Within this model, $T_2^*$ scales differently with field than standard hole spins in some regimes. With negligible $\ESO$, the barriers and the phase rescale a Larmor vector linear in $B$. Hence, every dephasing rate is proportional to $B$ and $T_2^*\propto1/B$ on and off the sweet lines, as for hole spin qubits limited by charge noise through the $g$-matrix~\cite{piot2022single,hendrickx2024sweet}. However, with sizable $\ESO$, with $|\EZ|<2\ESO|\sin\phi|$ (equality at $B^\ast$ for $\mathbf{B}\parallel x$ and $\phi=\pi/2$), the SO term dominates $f_q$, and barrier noise on $\ESO$ holds $T_2^*$ at a field-independent plateau until $g$-matrix noise takes over and $T_2^*\propto1/B$ emerges.

These sweet lines are specific to our parameters (Appendices~\ref{appendix:microscopic-model}-\ref{appendix:barriers}), as the $g$-matrices and SO interaction depend on confinement, strain and disorder, but their existence is generic~\cite{mauro2024geometry, bassi2026optimal}: the proximity effect tends to lower the vertical $g$-factor and raise at least one in-plane one, placing barrier sweet lines between those directions; phase sweet lines arise from the competition of the SO, Zeeman and cosine fields; and simultaneous sweet spots occur where such lines cross.

\subsection{Protected operation}\label{sec:protected}
On the sweet lines of a knob $\xi$, driving and protection compete: the transverse susceptibility $\nu_{\xi}$ that drives the spin also limits its coherence, through the curvature. We measure this trade-off with quality factors counting the $\pi$ rotations within $T_2^*$,
\begin{equation}\label{eq:quality}
    Q_\mathrm{AC}=2f_RT_2^*,\qquad Q_\mathrm{DC}=f_{\pi,h}T_2^*,
\end{equation}
for resonant driving ($\pi$ pulses of duration $1/2f_R$) and baseband hopping. Off the sweet lines of $\xi$, where first-order noise limits $T_2^*$, $Q_\mathrm{AC}$ grows with the drive amplitude in units of the noise amplitude, $\delta\xi/A_{\xi}$, and with the ratio $\nu_{\xi}/|\partial_{\xi}f_q|$ of transverse to longitudinal susceptibility.

The reference pulses of Fig.~\ref{fig:resonant} drive the AHSQ at the protected points of Fig.~\ref{fig:sweetness}. At the star, a triple sweet spot with a sizable transverse response to both barriers, the symmetric barrier and phase drives reach $f_R=98$ and $26$~MHz; with $T_2^*=2.2$~$\mu$s, $Q_\mathrm{AC}\simeq430$ and $110$. At the square ($T_2^*=1.8$~$\mu$s) they reach $77$ and $28$~MHz, and $Q_\mathrm{AC}\simeq280$ and $100$. At the circle, flux noise limits $T_2^*$ to $4.9$~$\mu$s, and the phase drive ($47$~MHz) gives the largest value, $Q_\mathrm{AC}\simeq460$, against $180$ for the symmetric barrier drive ($18$~MHz). On the barrier sweet lines [orange lines in Fig.~\ref{fig:resonant}(d)], the barrier drive reaches $119$~MHz, the strongest protected symmetric drive in the plane.

The fast single-visit hops of Sec.~\ref{baseband} are barrier-sweet at neither end: over the family $|\mathbf{E}_Z|=2E_\mathrm{SO}$ the more exposed end has $T_2^*\le38$~ns and $Q_\mathrm{DC}\lesssim10^2$ ($107$ for the hop at $B^\ast$, $66$ for the $3.46$~GHz one). Hopping between two simultaneous sweet spots [orange lines in Fig.~\ref{fig:hopping}(b)] is slower but protected, at relatively low vertical and intermediate in-plane fields. The first case [diamonds in Fig.~\ref{fig:noise}(d)], at $\theta_B=56^\circ$ and $34$~mT, joins the mirror-plane barrier sweet spots $\phi=0.87\pi$ and $1.19\pi$: the axis tilts by $\alpha=28^\circ$, four visits flip the spin in $t_\pi=1.6$~ns ($f_{\pi,h}=0.61$~GHz) and, with $T_2^*\simeq5.5$~$\mu$s, $Q_\mathrm{DC}\simeq3\times10^3$, growing with field up to $66$~mT, where one of the two phases disappears. The second case joins in-plane triple sweet spots: for $\mathbf{B}\parallel x$, $0.19^\circ$ from the mirror-image stars of Fig.~\ref{fig:noise}(a), the two branches of the unified family meet at $499$~mT, at $\phi_s=0.655\pi$ and $2\pi-\phi_s$ [star in Fig.~\ref{fig:hopping}(b)]. Their Larmor vectors have equal length and opposite components along $\mathbf{n}$, $\alpha=2\arctan|\Omega_y/\Omega_x|=52^\circ$, thus two visits flip the spin, in $t_\pi=0.71$~ns ($f_{\pi,h}=1.4$~GHz), nearly as fast as the best phase hop along $x$ at this field yet protected. Both ends are sweet to all three knobs, and the barrier curvature sets $T_2^*=2.2$~$\mu$s [Fig.~\ref{fig:noise}(c)]: again $Q_\mathrm{DC}\simeq3\times10^3$, now also protected against first-order flux noise. Away from $499$~mT the pair $\phi_s\leftrightarrow2\pi-\phi_s$ stays sweet to both barriers up to $524$~mT, with $T_2^*=1.9$--$3.9$~$\mu$s. Both protected hops gain more than an order of magnitude in $Q_\mathrm{DC}$ over the single-visit ones.

\section{Microwave response and susceptibility}\label{sec:cqed}
ASQs integrate naturally with cQED~\cite{blais2021circuit}: their spin states carry different supercurrents, coupling the junction inductively to resonators and other superconducting circuits. Hole spins in Si and Ge couple to photons electrically, usually via multi-dot wavefunctions, yielding strong spin-photon coupling in Si~\cite{yu2023strong} and strong charge-photon coupling in planar Ge~\cite{de2023strong,janik2024strong}. The AHSQ can reach strong spin-photon coupling with a single dot, as the phase acts on the spin through the cosine field even without zero-field splitting (Sec.~\ref{sec:model}).

The junction sits in a superconducting loop inductively coupled to a resonator of frequency $\OmR$ [Fig.~\ref{fig:fig1}(b)], whose current fluctuations give the phase a quantized component~\cite{metzger2021circuit}, $\phi\to\phi+\lambda(a+a^\dagger)$, with $\phi$ set by the external flux, $H_\mathrm{res}=\hbar\OmR{}a^\dagger a$, and $\lambda\ll1$ the zero-point phase amplitude set by the resonator impedance and inductive coupling. Writing Eq.~(\ref{eq:H_AHSQ}) as $H_\mathrm{AHSQ}=\bar{E}+\frac{\hbar}{2}\Om\cdot\boldsymbol{\sigma}$, with $\bar{E}=E_0\cos\phi-\GO\sin\phi$, we expand to second order in $\lambda$, keeping only the spin-diagonal part of the quadratic term, which suffices for the energy shifts at order $\lambda^2$ (Appendix~\ref{app:resonator-shift}). In the spin eigenbasis [$\tilde{\sigma}_z=\ket{1}\bra{1}-\ket{0}\bra{0}$, $\tilde{\sigma}_x$ along the transverse part of $\Om'$, where prime denotes phase derivatives],
\begin{equation}
\begin{aligned}
    H =\;& \bar{E}+\frac{\hbar\Omq}{2}\tilde{\sigma}_z+\hbar\OmR{}a^\dagger a
    \\
    &+(a+a^\dagger)\big(\lambda\bar{E}'+\hbar g_\parallel\tilde{\sigma}_z+\hbar g_\perp\tilde{\sigma}_x\big)
    \\
    &+\frac{\lambda^2}{2}(a+a^\dagger)^2\Big[\bar{E}''+\frac{\hbar}{2}(\w\cdot\Om'')\,\tilde{\sigma}_z\Big],
\end{aligned}
\label{eq:H-qubit-basis}
\end{equation}
with longitudinal and transverse couplings
\begin{equation}
    g_\parallel=\frac{\lambda}{2}\,\w\cdot\Om'=\pi\lambda\,\frac{\partial f_q}{\partial\phi},
    \qquad
    g_\perp=\frac{\lambda}{2}\,\bigl|\w\times\Om'\bigr|=\pi\lambda\,\nu_\phi.
    \label{eq:couplings}
\end{equation}
The transverse coupling, the quantized Rabi frequency of Eq.~(\ref{eq:rabi}) ($g_\perp/2\pi=f_R$ for $\delta\phi=\lambda$), exchanges excitations, giving in the rotating-wave approximation a vacuum Rabi splitting $2g_\perp$ at $\Omq=\OmR$~\cite{blais2021circuit}. The longitudinal coupling, proportional to the phase susceptibility and zero on the phase sweet lines of Fig.~\ref{fig:sweetness}, displaces the resonator spin-dependently without exchanging energy.

Away from resonance, $g_\perp\ll|\Omq-\OmR|$, a Schrieffer-Wolff transformation eliminates the linear coupling to second order (Appendix~\ref{appendix:readout}),
\begin{equation}
    H_\mathrm{eff}=\sum_{i=0,1}\left(\tilde{\varepsilon}_i+\hbar\tilde{\Omega}_i\,a^\dagger a\right)\ket{i}\bra{i},
    \label{eq:H-eff}
\end{equation}
where state $i$ dresses the resonator to $\tilde{\Omega}_i$, and $\tilde{\varepsilon}_i$ are the vacuum- and displacement-shifted qubit levels (Appendix~\ref{app:line-separation}). The two resonator lines have mean and separation 
\begin{align}
    \bar{\Omega}&\equiv\frac{\tilde{\Omega}_0+\tilde{\Omega}_1}{2}=\OmR+\frac{\lambda^2}{\hbar}\bar{E}'',
    \label{eq:line-mean}
    \\
    \tilde{\Omega}_1-\tilde{\Omega}_0&=\lambda^2\,\w\cdot\Om''+\frac{4g_\perp^2\,\Omq}{\Omq^2-\OmR^2}.
    \label{eq:line-separation}
\end{align}
The mean follows the spin-independent curvature $\bar{E}''$; the separation follows the spin-dependent curvature and virtual spin flips through $g_\perp$, a term that grows near resonance and changes sign across it.

\subsection{Spectroscopy and readout}\label{sec:spectroscopy}

\begin{figure}[t]
    \centering
    \includegraphics[width=\columnwidth]{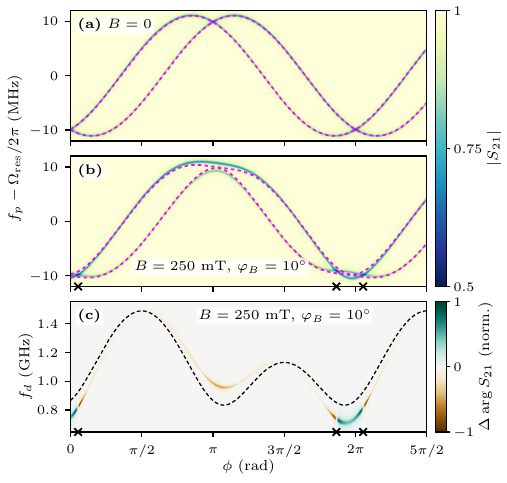}
    \caption{\textbf{Single- and two-tone spectroscopy} for $\ESO/h=0.5$~GHz. \textbf{(a, b)} $|S_{21}|$, Eq.~(\ref{eq:S21-G}), versus $\phi$ and probe detuning $f_p-\OmR/2\pi$ at (a) $\mathbf{B}=0$ and (b) $B=250$~mT, $\varphi_B=10^\circ$ [Fig.~\ref{fig:figSP}(b, d)]. Each qubit state $i$ gives a dip at $f_p=\tilde{\Omega}_i/2\pi$, Eqs.~(\ref{eq:H-eff})--(\ref{eq:line-separation}); dashed: $\GB=0$, exact at $\mathbf{B}=0$. \textbf{(c)} Drive-induced change of the probe phase, $\Delta\arg S_{21}$ (Appendix~\ref{app:two-tone-transmission}), normalized to its largest magnitude, versus $\phi$ and drive frequency $f_d$ in the field of (b), probing at the midpoint of the two lines, $f_p=(\tilde{\Omega}_0+\tilde{\Omega}_1)/4\pi$. It traces $f_q$ and vanishes and changes sign at the crossings of the single-tone lines (crosses on the phase axes of b, c). Dashed: $f_q$ for $\GB=0$ [Fig.~\ref{fig:figSP}(d)]. Boltzmann populations at $T=100$~mK; other parameters in Tables~\ref{tab:parameters} and \ref{tab:resonator-params}, with $\gamma_{01}=1/T_2^*$ at each operating point (Sec.~\ref{sec:sweetspots}).}
    \label{fig:figMW}
\end{figure}

Figure~\ref{fig:figMW} simulates single- and two-tone spectroscopy of the features of Sec.~\ref{sec:spectrum}, with the resonator above the qubit frequency (Table~\ref{tab:resonator-params}, Appendix~\ref{appendix:readout}). Single-tone spectroscopy measures the complex transmission $S_{21}$ of a weak probe versus its frequency $f_p$~\cite{metzger2021circuit}, reading the qubit states through the two lines $\tilde{\Omega}_i$, resolved when their separation exceeds their linewidths. Their mean is $\hbar(\bar{\Omega}-\OmR)=-\lambda^2E_0\cos\phi$ for $\GO=0$; the spin information is in their separation. At zero field [Fig.~\ref{fig:figMW}(a)] the spin projection on $\mathbf{n}$ is conserved, therefore $g_\perp=0$ and the lines follow exactly the curvatures of the two branches of Sec.~\ref{sec:spectrum}, $\tilde{\Omega}_\pm-\OmR\propto-(E_0\cos\phi\mp\ESO\sin\phi)$ for spin $\pm\mathbf{n}$: they cross at $\phi=0$ and $\pi$ and merge into one spin-degenerate line for $\ESO=0$.

At finite field with negligible $\ESO$, only the cosine field makes the curvature spin dependent and splits the line; to first order in $\GB$ only the curvature term survives, $\hbar(\tilde{\Omega}_1-\tilde{\Omega}_0)\simeq2\lambda^2\cos\phi\,\ez\cdot\GB$ (Appendix~\ref{app:line-separation}), and dividing by the mean shift removes the dependence on $\lambda$ and $\phi$:
\begin{equation}\label{eq:split-1tone}
    \frac{\tilde{\Omega}_1-\tilde{\Omega}_0}{\OmR-\bar{\Omega}}\simeq\frac{2\ez\cdot\GB}{E_0},
\end{equation}
valid away from $\pi/2$ and $3\pi/2$, independent of $\OmR$, up to relative corrections of order $|\GB|/|\EZ|$. It measures the projection $\ez\cdot\GB$ that sets $f_q(\pi)-f_q(0)$ [Eq.~(\ref{eq:fq_pi_0})] in units of the Josephson energy, once any spin-independent background curvature is subtracted.

With SO splitting [Fig.~\ref{fig:figMW}(b)], the cosine field changes the separation $\tilde{\Omega}_1-\tilde{\Omega}_0$ but not the mean: the lines cross near $0$ and $2\pi$ but not near $\pi$. At $\phi=0,\pi$ the SO curvature vanishes, leaving for $\GB=0$ only the virtual-transition term, negative as $\OmR>\Omq$; the cosine field adds $\approx\pm2\lambda^2\ez\cdot\GB/\hbar$, which for $\ez\cdot\GB>0$ reverses the separation near $0$ (marked crossings) and reinforces it near $\pi$. The difference between the two signed separations, $\approx4\lambda^2\ez\cdot\GB/\hbar$ (SO virtual terms cancel up to a relative correction $4\ESO^2/[(\hbar\OmR)^2-|\EZ|^2]$), divided by $\bar{\Omega}(\pi)-\bar{\Omega}(0)=2\lambda^2E_0/\hbar$, recovers Eq.~(\ref{eq:split-1tone}) for finite $\ESO$.

The line separation also enables dispersive readout~\cite{blais2021circuit} without transverse coupling. At $\phi=0,\pi$ without SO splitting, $g_\parallel=g_\perp=0$ and the qubit sits at the phase sweet spot; the separation $\pm2\lambda^2\w\cdot\GB/\hbar$ comes entirely from  the curvature term, independent of $\OmR$, as the resonator senses each spin's inductance~\cite{park2020adiabatic} ($1.2$~MHz for Table~\ref{tab:resonator-params} at $B=250$~mT, $\varphi_B=10^\circ$). A finite $g_\parallel$ also allows modulated longitudinal readout~\cite{kerman2013quantum,didier2015fast} which exchanges no excitations and avoids Purcell decay. In contrast to spin
qubits where a large static electric longitudinal coupling brings
a large charge-noise sensitivity that hampers this protocol~\cite{michal2023tunable}, in the AHSQ it brings the much weaker flux noise susceptibility (Sec.~\ref{sec:noise}).

Two-tone spectroscopy adds an ac phase drive, $\phi\to\phi+\phi_d\cos\omega_dt$~\cite{Hays_Science2021}, probing the resonator at fixed frequency (Appendix~\ref{app:two-tone-spectroscopy}). The drive moves population between the
qubit states, and hence between the two lines, changing
the probe transmission [Fig.~\ref{fig:figMW}(c)]~\cite{schuster2005ac,wesdorp2024microwave}. The signal is resonant at the renormalized qubit frequency $(\tilde{\varepsilon}_1-\tilde{\varepsilon}_0)/h$ [Eq.~(\ref{eq:H-eff})] and traces $f_q(\phi)$, yielding the cosine field (Sec.~\ref{sec:spectrum}), provided $g_\perp\neq0$ and $\tilde{\Omega}_1\neq\tilde{\Omega}_0$. The first condition ($g_\perp\neq0$) fails near $\phi=\pi/2$ and $3\pi/2$, where $\Om'\parallel\Om$ [Fig.~\ref{fig:resonant}(b)] and the line fades. For an in-plane field $\EZ$, $\GB$ and $\mathbf{n}$ are coplanar and the cosine field only displaces these fading points; for a field tilted out of the plane they are lifted by its component normal to that plane, $\GBN$, which enters the drive matrix element at first order but the spectrum and single-tone lines only at second. The second condition leaves readout holes at the single-tone crossings, displaced from $0$ and $2\pi$ depending on $\OmR$ [crosses in Figs.~\ref{fig:figMW}(b, c)], across which the signal changes sign (Appendix~\ref{app:two-tone-resolved}).

\subsection{Spin-photon coupling}\label{sec:spin-photon}
\begin{figure}[t]
     \centering
     \includegraphics[width=\columnwidth]{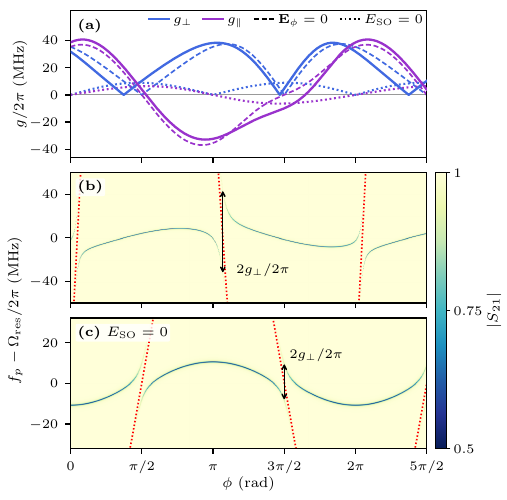}
     \caption{\textbf{Spin-photon coupling through the quantized phase,} for $\lambda=0.1$ and in-plane $B=493$~mT along $\varphi_B=32^\circ$ ($|\EZ|/h=2$~GHz). \textbf{(a)} $g_\perp$ and $g_\parallel$, Eq.~(\ref{eq:couplings}), versus phase; dashed: $\GB=0$; dotted: $\ESO=0$. \textbf{(b, c)} Single-tone $|S_{21}|$ of the joint ground state, Eqs.~(\ref{eq:S21-G}) and (\ref{eq:G-resonance}), versus phase and probe frequency $f_p$ for $\OmR/2\pi=2$~GHz, with (b) and without (c) zero-field SO splitting; $\kappa_0$, $\kappa_\mathrm{ext}$ of Table~\ref{tab:resonator-params}, $\gamma_{01}=1/T_2^*$. Red dotted: $f_q$. Arrows: vacuum Rabi splitting, $\simeq2g_\perp/2\pi$, at $\phi=1.069\pi$ (b) and $3\pi/2$ (c). Other parameters in Table~\ref{tab:parameters}.}
     \label{fig:spinphoton}
\end{figure}

Previously, we focused on a regime where the AHSQ and the resonator frequencies were off-resonant, focusing on the spectroscopic properties. Here, we go beyond this limit analyzing the hybridization of the Andreev spin with photons.
We take $\lambda=0.1$ (Table~\ref{tab:resonator-params}), the reference phase pulse used in Fig.~\ref{fig:resonant}, whose panels (a, b) thus map $g_\perp/2\pi$ at $f_q=2$~GHz. Both terms of $\hbar\Om'=2\GB\sin\phi-2\ESO\mathbf{n}\cos\phi$ contribute to $g$ [Fig.~\ref{fig:spinphoton}(a)]. The SO term alone (dashed, $\GB=0$) gives couplings governed by $\Om'\propto\cos\phi$: the transverse one is the SO phase drive of Sec.~\ref{sec:manipulation}, up to $37$~MHz near $\phi=0,\pi$, and both vanish at $\pi/2$ and $3\pi/2$, the only phase sweet spots for $\GB=0$ at this field (Sec.~\ref{sec:sweetspots}). The cosine field alone (dotted) gives couplings $\propto\sin\phi$, largest near these phases at $g_\perp/2\pi=8.9$~MHz and $|g_\parallel|/2\pi=6.4$~MHz. This $g_\perp$ scales with $B$, like $f_q$; at fixed $f_q$, it peaks for in-plane fields at $|\varphi_B|\simeq32^\circ$, with $4.5$~MHz per GHz of $f_q$.

With both terms (solid), the cosine field fills the zeros of the SO coupling: at $\phi=\pi/2,3\pi/2$, $\hbar\Om'=\pm2\GB$, leading to $g_\perp/2\pi=10.3$ and $4.8$~MHz in Fig.~\ref{fig:spinphoton}. The phase sweet spots shift in phase, now appearing at $0.53\pi$ and $1.65\pi$, where both terms contribute to $\Om'$ and the purely transverse coupling is finite, $g_\perp/2\pi=12.5$ and $25.8$~MHz. The zeros of $g_\perp$ move to $0.37\pi$ and $1.47\pi$, where $\Om'\parallel\Om$ and the coupling is purely longitudinal [cf.\ white lines in Fig.~\ref{fig:resonant}(b)]. A $2^\circ$ out-of-plane tilt at the same azimuth ($370$~mT) removes these zeros, and already gives $g_\perp/2\pi\ge6.9$~MHz at every phase.

In the single-tone spectroscopy, Sec.~\ref{sec:spectroscopy}, with the resonator now at $\OmR/2\pi=|\EZ|/h=2$~GHz [Fig.~\ref{fig:spinphoton}(b)], $f_q$, that spans $1.4$--$2.8$~GHz, crosses the resonator near $\phi=0$ and $\pi$, where the SO term of $\Om'$ is largest, and the line splits there by the vacuum Rabi splitting, $2g_\perp/2\pi\simeq56$ and $76$~MHz (arrow). For $\GB=0$, $f_q$ is symmetric about $\phi=\pi/2$ and crosses exactly at $\phi=0$ and $\pi$, with equal splittings of $71$~MHz; the cosine field moves the crossings to $\phi=0.048\pi$ and $1.069\pi$ and makes the splittings differ, hence the broken symmetry $\phi\to\pi-\phi$ of Sec.~\ref{sec:spectrum} shows directly in the single-tone spectrum. For $\ESO=0$ [Fig.~\ref{fig:spinphoton}(c)], $f_q$ varies only between $1.88$ and $2.13$~GHz and crosses the resonator at $\phi=\pi/2$ and $3\pi/2$, close to the maximum of the cosine-field $g_\perp$, with a vacuum Rabi splitting $2g_\perp/2\pi\simeq18$~MHz due to the cosine field alone (arrow).

Strong coupling is compatible with the charge sweet spots of Sec.~\ref{sec:sweetspots}: for $\ESO/h=0.5$~GHz, $g_\perp/2\pi=47$, $28$ and $26$~MHz at the circle and square, sweet to both barriers at $\phi=0$, and at the star of Fig.~\ref{fig:resonant}, also sweet to the phase ($g_\parallel=0$), more than ten times $\kappa_0$ and $1/T_2^*$.

\subsection{Two-qubit gates}\label{sec:two-qubit}
A resonator can also be used to couple two AHSQs in separate loops. 
Each junction $j=1,2$ adds the single-qubit terms of Eq.~(\ref{eq:H-qubit-basis}), with frequency $\Omega_{q,j}=|\Om(\phi_j)|$, zero-point amplitude $\lambda_j$ and couplings $g_{\parallel j}$, $g_{\perp j}$ [Eq.~(\ref{eq:couplings})] at its phase $\phi_j$. The two AHSQs move the mean resonator line of Eq.~(\ref{eq:line-mean}) to $\bar{\Omega}_{12}=\OmR+\sum_j\lambda_j^2\bar{E}''_j/\hbar$. In the dispersive regime, $g_{\perp j}\ll|\Omega_{q,j}-\bar{\Omega}_{12}|$, eliminating the resonator (Appendix~\ref{app:two-qubit}) leaves, besides the terms of Eq.~(\ref{eq:H-eff}), a direct qubit-qubit interaction, in the rotating-wave approximation
\begin{equation}
    \frac{H_{12}}{\hbar}=J_\parallel\,\tilde{\sigma}_z^{(1)}\tilde{\sigma}_z^{(2)}+J_\perp\bigl(\tilde{\sigma}_+^{(1)}\tilde{\sigma}_-^{(2)}+\mathrm{H.c.}\bigr),
    \label{eq:H12}
\end{equation}
\begin{equation}
    J_\parallel=-\frac{2g_{\parallel1}g_{\parallel2}}{\OmR},\quad
    J_\perp=g_{\perp1}g_{\perp2}\sum_{j}\frac{\bar{\Omega}_{12}}{\Omega_{q,j}^2-\bar{\Omega}_{12}^2},
    \label{eq:J12}
\end{equation}
with $\tilde{\sigma}_\pm$ the qubit raising and lowering operators; $J_\perp$ includes the shift of the resonator line, which matters at small detuning.

The first term, the inductive interaction between the spin-dependent supercurrents, proposed~\cite{padurariu2010theoretical} and demonstrated~\cite{pitavidal2024strong} for ASQs, needs no frequency matching and gives a controlled-phase gate in $t_\mathrm{CZ}=\pi/(4|J_\parallel|)$~\cite{quantum_engineer}. The second exchanges an excitation through a virtual photon~\cite{dijkema2025cavity}, as demonstrated between Andreev pair qubits~\cite{cheung2024photon}; for $J_\parallel=0$ it gives an iSWAP gate between resonant qubits in $t_\mathrm{iSWAP}=\pi/(2|J_\perp|)$~\cite{schuch2003natural,quantum_engineer}, both gates up to single-qubit $z$ rotations, and a detuning much larger than $|J_\perp|$ suppresses it. With both terms the evolution is an fSim gate~\cite{PhysRevLett.125.120504}, combining iSWAP and CZ, with exchange angle and conditional phase set by the operating points and interaction time.

We take $\OmR/2\pi=2.5$~GHz and $\lambda=0.1$. The field direction and phases select the interaction: for $\hat{g}_\mathrm{eff}\mathbf{B}\parallel\mathbf{n}$ all terms of $\Om$ are collinear and the coupling is longitudinal at every phase, while at a phase sweet spot $g_\parallel=0$ and only the exchange remains, wherever $g_\perp\neq0$. For $\mathbf{B}\parallel\mathbf{n}$ at $400$~mT and $\ESO/h=0.5$~GHz, the two phases sweet to both barriers (Sec.~\ref{sec:sweetspots}) have $g_\parallel/2\pi=\mp43$~MHz at the same $f_q=1.6$~GHz, giving $|J_\parallel|/2\pi=1.4$~MHz and $t_\mathrm{CZ}=87$~ns; moving one qubit to its other sweet phase reverses $J_\parallel$, thus the interaction can be refocused.

At the star, $g_\perp/2\pi=26$~MHz gives $|J_\perp|/2\pi=1.5$~MHz and $t_\mathrm{iSWAP}=170$~ns. At the circle the field sets $f_q$: $120$~mT places it ten times $g_\perp/2\pi$ below the line, and $g_\perp/2\pi=47$~MHz gives $|J_\perp|/2\pi=5.1$~MHz, $t_\mathrm{iSWAP}=49$~ns. Without SO splitting both couplings vanish at $\phi_j=0$ and $\pi$, and at the square $\phi=0$ is sweet to all three knobs, therefore the qubits idle there decoupled from the resonator to first order in $\lambda$; an adiabatic phase pulse of both qubits to $\phi=\pi/2$, where the barriers stay close to their sweet line, switches the exchange on.

Equivalently, $\hbar J_\parallel=-M_{12}I_1I_2$, with $I_j=2eg_{\parallel j}/\lambda_j$ half the supercurrent difference between the two spin states and $M_{12}=2\lambda_1\lambda_2(\hbar/2e)^2/(\hbar\OmR)$ the resonator-mediated mutual inductance. A coupling junction can provide an inductance several times larger, as in the strong coupling of Ref.~\cite{pitavidal2024strong} and in proposed all-to-all architectures~\cite{pitavidal2025blueprint}, which the AHSQ would enter with $I_j$ up to $2e\ESO/\hbar\simeq1$~nA from the SO term, or $0.3$~nA from the cosine field alone at an in-plane $0.6$~T; with $M_{12}=10$~nH, $1$~nA gives $|J_\parallel|/2\pi\simeq15$~MHz. Nearby dots can also be exchange coupled, through a tunnel barrier as in Ge spin qubits~\cite{hendrickx2020fast} or through a common superconductor~\cite{spethmann2022coupled}; for holes this exchange is generally anisotropic, and describing it requires extending the model of Appendix~\ref{appendix:microscopic-model} to two dots, which we leave for future work.

\section{Conclusions}\label{sec:conclusions}
We have shown that a hole spin in a Josephson junction can be operated as an Andreev spin qubit even without a zero-field spin-orbit (SO) splitting. We derived the effective Hamiltonian of the AHSQ from a four-band Luttinger–Kohn model for a quantum dot in a planar Ge hole gas between two regions with proximity-induced superconductivity. A magnetic field induces a spin-dependent Josephson term through magnetotunneling and the Knight shift. The resulting field, proportional to the cosine of the superconducting phase, is generally not parallel to the Zeeman field, which makes the Larmor vector, and hence the qubit frequency and the quantization axis, phase dependent. This dependence leaves fingerprints in the qubit spectrum and in the single- and two-tone response of a resonator, from which the cosine field can be extracted. A zero-field SO splitting further enhances the tunability and manipulability of the system through the competition with the cosine term.

The phase and the two barrier gates that control the hybridization between hole and superconductors act as three control knobs. Each has its own sweet lines, which cross at simultaneous sweet spots; on the barrier sweet lines, the dephasing time rises from tens of nanoseconds to microseconds within our noise model. The same knobs drive the spin, resonantly with Rabi frequencies of tens of MHz and by baseband hops within a single dot, with subnanosecond $\pi$ pulses in the limit of fast switching. Sweet working points give estimated quality factors of a few hundred for resonant driving and a few thousand for hops between simultaneous sweet spots. Through the phase the spin also couples inductively to microwave photons, with no need for an electric dipole: for the parameters considered, $g_\perp/2\pi$ reaches tens of MHz at protected working points, in the strong-coupling regime, and gives dispersive readout and resonator-mediated two-qubit gates in tens to hundreds of nanoseconds.

The ingredients have been demonstrated separately in planar Ge: hole spin qubits with sweet spots~\cite{hendrickx2024sweet}, proximitized dots with magnetotunneling~\cite{Katsaros-granularAl}, junctions probed by microwave spectroscopy~\cite{PRXQuantum.5.030357,tenkate2025finite}, and strong charge-photon coupling~\cite{de2023strong,janik2024strong}. Hole spin-photon coupling has been demonstrated in Si~\cite{yu2023strong}. The Andreev hole spin qubit combines these ingredients in a single device, in a host that can be purified of nuclear spins, and is a candidate for hybrid architectures that join the density of Ge spin qubits with the long-range connectivity of superconducting circuits~\cite{pitavidal2025blueprint}. Characterizing the features predicted by Eq.~(\ref{eq:H_AHSQ}), most notably the novel $\GB\cos\phi$ term, through microwave spectroscopy and circuit QED is thus a natural next step, and will pave the way toward the first experimental demonstration of a hole-based Andreev spin qubit in germanium.

\acknowledgments
We acknowledge Georgios Katsaros, Giorgio Fabris, Paul Falthansl-Scheinecker, and Devashish Shah for fruitful discussions. Our work is supported by the Horizon Europe Framework Program of the European Commission through the European Innovation Council Pathfinder Grant No. 101115315 (QuKiT), the Spanish Comunidad de Madrid (CM) ``Talento Program'' (Project No. 2022-T1/IND-24070), the Spanish Ministry of Science, Innovation, and Universities, Agencia Estatal de Investigación (AEI) through Grants CEX2024-001445-S (Severo Ochoa Centres of Excellence program), RYC2022-037527-I, PID2023-148257NA-I00, PID2024-161156NB-I00,  PID2025-169814NB-I00 and PRE2022-103741.
Support from the CSIC Interdisciplinary Thematic Platform (PTI+) on Quantum Technologies (PTI-QTEP+) is also acknowledged.

\appendix

\section{Microscopic derivation of the model} \label{appendix:microscopic-model}
In this Appendix, we derive the effective QD doublet Hamiltonian in Eq.~(\ref{eq:H_AHSQ}) for the geometry of Fig.~\ref{fig:fig1} by reducing the four-band Ge hole gas to its heavy-hole sector, projecting the gated central region onto one dot orbital, and integrating out the two proximitized regions. In Appendix~\ref{appendix:barriers} we provide the different parameters and their dependence on barriers, and in Sec.~\ref{appendix:orbital} we discuss orbital corrections.

\subsection{Hybrid 2DHG 4KP model}\label{appendix:bandmodel}
Figure~\ref{fig:fig1} contains three regions of the same Ge quantum well. The regions beneath the Al or grAl contacts, $\mathrm{SC}_L$ and $\mathrm{SC}_R$, are proximitized Ge reservoirs with phases $\phi_L$ and $\phi_R$; the uncovered central region is controlled by the gates. Vertical confinement and compressive strain separate the HH and LH subbands. Each region $\eta\in\{L,R,C\}$ is described by a four-band ($4$KP) Hamiltonian in Bogoliubov-de Gennes (BdG) form,
\begin{equation}
    H_\mathrm{4KP}^\mathrm{BdG} = \begin{pmatrix}
        H_\mathrm{4KP} & H_v^\Delta
        \\
        (H_v^\Delta)^\dagger & -H_\mathrm{4KP}^*
    \end{pmatrix}
\end{equation}
where we will assume dominating direct pairing to heavy and light holes~\cite{Pino-holes,babkin2024superconducting},
\begin{equation}
    H_v^\Delta = \begin{pmatrix}
        0 & 0 & 0 & \Delta_{\mathrm{HH},\eta} \\
        0 & 0 & \Delta_{\mathrm{LH},\eta} & 0 \\
        0 & -\Delta_{\mathrm{LH},\eta} & 0 & 0 \\
        -\Delta_{\mathrm{HH},\eta} & 0 & 0 & 0
    \end{pmatrix},
\end{equation}
with $\Delta_{\mathrm{HH},\eta}=|\Delta_\mathrm{HH}|e^{i\phi_\eta}$ and $\Delta_{\mathrm{LH},\eta}=|\Delta_\mathrm{LH}|e^{i\phi_\eta}$, and $H_{v,\eta}^\Delta=0$ in the central region $\eta=C$. Additional interband and momentum-dependent pairing channels, including their effects on the even-parity sector, are left for future work. Components of this kind would not change the odd doublet qualitatively: the dot probes only the Fermi-surface average of the Nambu propagator of each region, in which anisotropic $p$-, $d$- or $f$-wave components~\cite{babkin2024superconducting,Pino-holes} survive only through dot-averaged combinations that renormalize the coefficients of Eq.~(\ref{eq:H_AHSQ}). Any odd-in-momentum correction to the static pairing induced on the dot couples its empty and doubly occupied states and drops out of the odd sector (Appendix~\ref{appendix:dot-theory}).
Here $H_\mathrm{4KP}=H_\mathrm{LK}+H_Z$. In the basis of the $J=3/2$ states $\{3/2,1/2,-1/2,-3/2\}$, the Luttinger-Kohn Hamiltonian reads
\begin{equation}
\begin{aligned}
    & H_\mathrm{LK} = \begin{pmatrix}
        P+Q & -S & R & 0 \\
        -S^\dagger & P-Q & 0 & R \\
        R^\dagger & 0 & P-Q & S \\
        0 & R^\dagger & S^\dagger & P+Q
    \end{pmatrix},
    \\
    & P = \frac{\hbar^2}{2m_0}\gamma_1 k^2, \qquad Q = \frac{\hbar^2}{2m_0}\gamma_2\left(k_x^2+k_y^2-2k_z^2\right),
    \\
    & R = \frac{\sqrt{3}\hbar^2}{2m_0}\left[-\gamma_2\left(k_x^2-k_y^2\right)+i\gamma_3\{k_x,k_y\}\right],
    \\
    & S = \frac{\sqrt{3}\hbar^2\gamma_3}{2m_0}\,\{k_x-ik_y,k_z\},
\end{aligned}
\label{eq:Appendix_LK}
\end{equation}
with $\{A,B\}=AB+BA$, $\gamma_{1,2,3}$ the Luttinger parameters and $m_0$ the bare electron mass. The Zeeman term is $H_Z=2\kappa\mu_B\mathbf{J}\cdot\mathbf{B}+2q\mu_B\boldsymbol{\mathcal{J}}\cdot\mathbf{B}$, with $\boldsymbol{\mathcal{J}}=(J_x^3,J_y^3,J_z^3)$ and $\kappa$, $q$ the magnetic Luttinger parameters. For convenience, we define $\delta_{BS}=-\frac{\sqrt{3}}{4}\mu_B(4\kappa+7q)(B_x-iB_y)$. 

\subsection{Coupling between the central and proximitized 2DHG regions}\label{appendix:interface}
We now focus on the coupling between the proximitized regions and the central region. In the most general form, we can assume that the interface between them may break the symmetry along any spatial direction, but must preserve spin and momentum. In this general scenario, $p$-valence orbitals $p_{x,y,z}$ in each region may tunnel to each other with coupling $t_{nm}^{\eta}=t_{mn}^{\eta}$, with $n,m\in \{x,y,z\}$. The effective tunneling Hamiltonian is then
\begin{equation}
    H_\mathrm{tunnel}^{\eta=L,R} = \sum_{\sigma,\mathbf{k}}\sum_{n,m=x,y,z} t_{nm}^{\eta} b^\dagger_{\sigma,p_m,\mathbf{k}}h_{\sigma,p_n,\mathbf{k}}^\eta + \mathrm{H.c.}
\end{equation}
where $b_{\sigma,p_n,\mathbf{k}}$ ($h_{\sigma,p_n,\mathbf{k}}^\eta$) destroys a $p_n$ hole in the bare ($\eta=L,R$ hybrid) region with momentum $\mathbf{k}$ and spin $\sigma$. In the 4KP basis, the lead $\rightarrow$ dot tunnel Hamiltonian is given by
\begin{equation}
H_\mathrm{tunnel}^{\eta=L,R}=\begin{pmatrix}
    t_H^\eta & -t_S^\eta & t_R^\eta & 0 \\
    -(t_S^\eta)^* & t_L^\eta & 0 & t_R^\eta \\
    (t_R^\eta)^* & 0 & t_L^\eta & t_S^\eta \\
    0 & (t_R^\eta)^* & (t_S^\eta)^* & t_H^\eta
\end{pmatrix}
\label{eq:Appendix_tunnel-4KP}
\end{equation}
where $t_H^\eta = \frac{1}{2}(t_{xx}^\eta + t_{yy}^\eta)$, $t_L^\eta=\frac{1}{6}(t_{xx}^\eta+t_{yy}^\eta+4t_{zz}^\eta)$, $t_R^\eta=\frac{\sqrt{3}}{6}(t_{yy}^\eta-t_{xx}^\eta+2it_{xy}^\eta)$ and $t_S^\eta=\frac{\sqrt{3}}{3}(t_{xz}^\eta-it_{yz}^\eta)$.
For a junction along $x$, $t^\eta_{xx}$ dominates; in this directional model we neglect $t^\eta_{yy}$, $t^\eta_{zz}$, $t^\eta_{xy}$ and $t^\eta_{yz}$, and keep $t^\eta_{xz}$, the leading element that mixes in-plane and out-of-plane orbitals. It requires an interface that breaks $z\to-z$, is odd under the mirror $x\to-x$ ($t^L_{xz}=-t^R_{xz}$), and is the only source of $t^\eta_S$. Therefore, we get:
\begin{equation}
\begin{aligned}
    t_H^\eta = \frac{1}{2}t_{xx}^\eta \quad,&\quad t_L^\eta = \frac{1}{6}t_{xx}^\eta
    \\
    t_R^\eta = -\frac{\sqrt{3}}{6}t_{xx}^\eta \quad,&\quad t_S^\eta = \frac{\sqrt{3}}{3}t_{xz}^\eta
\end{aligned}
\label{eq:p-couplings}
\end{equation}

\subsection{Heavy-hole model and dot projection}\label{appendix:HH}
The vertical confinement and the compressive strain separate the lowest HH and LH subbands by $E_{hl}>0$, making the HH the dominating character of planar Ge holes. To obtain a heavy-hole theory of the proximitized and central (QD) region, we integrate out the light-hole degrees of freedom. We choose the energy origin such that every energy scale is relative to the HH-LH energy difference $E_{hl}=E_\mathrm{LH}-E_\mathrm{HH}$. 

Ordering the HH ($m_J=\pm3/2$) and LH ($m_J=\pm1/2$) components of the normal Hamiltonian, the sum of the three $H_\mathrm{4KP}$ and of $H^L_\mathrm{tunnel}$ and $H^R_\mathrm{tunnel}$, into blocks,
\begin{equation}
    H=\begin{pmatrix}H_\mathrm{HH}&H_\mathrm{HL}\\ H_\mathrm{LH}&H_\mathrm{LL}\end{pmatrix},\qquad H_\mathrm{LH}=H_\mathrm{HL}^\dagger ,
\end{equation}
the HH block of the resolvent $(E-H)^{-1}$, with $E$ the complex energy, is that of
\begin{equation}
    H^\mathrm{eff}_\mathrm{HH}(E)=H_\mathrm{HH}+H_\mathrm{HL}(E-H_\mathrm{LL})^{-1}H_\mathrm{LH},
    \label{eq:Appendix_resolvent}
\end{equation}
in which a HH state visits a virtual LH state and returns. $H_\mathrm{HH}$ contains the HH kinetic and Zeeman terms of each region and the transfers $t^\eta_H$; $H_\mathrm{LL}$ the LH subbands, including the virtual vertical ones, their Zeeman terms and $t^\eta_L$; and $H_\mathrm{HL}$ the elements $R$, $S$ and $\delta_{BS}$ within each region [Eq.~(\ref{eq:Appendix_LK})] as well as the $t^\eta_R$, $t^\eta_S$ across each interface [Eq.~(\ref{eq:Appendix_tunnel-4KP})].

The result is a HH model of the three regions with the HH-LH paths within it contributing to its magnetic response, and tunneling between blocks; each interface acquires a spin-active HH transfer through the LH states on either side of it; and the two proximitized regions become connected directly through the LH states of the central region (cotunnel). The plunger and barrier gates laterally confine the HH sector of the central region into a quantum dot. We project the central region to the lowest Kramers pair $(b_\Uparrow,b_\Downarrow)$ of the QD, at the level $-\mu$ set by the plunger gate and including the confinement energy. The result is the HH model of the dot coupled to the two proximitized regions. We write each region in the Nambu spinor $(h_{\mathbf{k}\Uparrow}^\eta,h_{\mathbf{k}\Downarrow}^\eta,h_{-\mathbf{k}\Uparrow}^{\eta\dagger},h_{-\mathbf{k}\Downarrow}^{\eta\dagger})$; $\sigma_0$ is the identity and $\boldsymbol{\sigma}$ acts on the HH pseudospin of the dot spinor $(b_\Uparrow,b_\Downarrow)$. The transfers are $b^\dagger H_{T,\eta}h^\eta_{\mathbf{k}}+\mathrm{H.c.}$ (dot$\,\leftarrow\,$lead $\eta$) and $h^{L\dagger}_{\mathbf{k}}H_\mathrm{CT}h^R_{\mathbf{k}'}+\mathrm{H.c.}$ (lead $L\leftarrow$ lead $R$), with
\begin{equation}
\begin{aligned}
    & H_\mathrm{QD} = \varepsilon_\mathrm{QD} - \mu + \frac{1}{2}\mu_B \boldsymbol{\sigma}\cdot(\gmat_\mathrm{QD}\mathbf{B})
    \\
    & H_{\mathrm{SC},\eta} =
    \\
    &\quad \begin{pmatrix}
        \varepsilon_{k,\eta} + \frac{1}{2}\mu_B\boldsymbol{\sigma}\cdot(\gmat_{\mathrm{SC}}^{\eta}\mathbf{B}) & i\sigma_y\Delta e^{i\phi_\eta}
        \\
        -i\sigma_y\Delta e^{-i\phi_\eta} & - \varepsilon_{k,\eta} - \frac{1}{2}\mu_B\boldsymbol{\sigma}^*\cdot(\gmat_{\mathrm{SC}}^{\eta}\mathbf{B})
    \end{pmatrix}
    \\
    & H_{T,\eta} = V_\eta\sigma_0 - i\mathbf{W}_\eta\cdot\boldsymbol{\sigma} - iV_{\mathrm{MT},\eta}\sigma_0 + \mathbf{W}_{\mathrm{MT},\eta}\cdot\boldsymbol{\sigma}
    \\
    & H_\mathrm{CT} = V_\mathrm{CT}\sigma_0 - i\mathbf{W}_\mathrm{CT}\cdot\boldsymbol{\sigma}
\end{aligned}
\label{eq:Appendix_HH-model}
\end{equation}
Here $\gmat_\mathrm{QD}$ is the magnetic response of the confined dot pair after local HH-LH and orbital mixing, before its coupling to the proximitized regions; it is the isolated-dot matrix used in Sec.~\ref{sec:model}. The matrices $\gmat_\mathrm{SC}^\eta$ describe the corresponding proximitized regions; the field-linear terms $\propto R\,\delta_{BS}/E_{hl}$ generated within each region belong to these regional responses. $V_\eta$ and $\mathbf{W}_\eta$ are the scalar and spin-active parts of the zero-field interface transfer, $V_{\mathrm{MT},\eta}$ and $\mathbf{W}_{\mathrm{MT},\eta}$ its field-linear magnetotunnel correction, and $H_\mathrm{CT}$ the interlead cotunnel (CT). All amplitudes are real energies, even (zero-field) or odd (field-linear) under time reversal. The HH projection of $H_v^\Delta$, $\Delta_{\mathrm{HH},\eta}\,i\sigma_y$, defines the effective gap $\Delta$, up to LH corrections of relative order $|R|^2/E_{hl}^2$. The energies are
\begin{equation}
\begin{aligned}
    & \varepsilon_\mathrm{QD} = -\frac{|R|^2}{E_{hl}} - \sum_{\eta=L,R}\frac{|t_R^\eta|^2 + |t_S^\eta|^2}{E_{hl}+\mu}
    \\
    & \varepsilon_{k,\eta} = (P+Q)_\mathbf{k}-\frac{|R|^2}{E_{hl}}
\end{aligned}
\end{equation}
where $\varepsilon_\mathrm{QD}$ is the LH-induced shift of the dot level and $(P+Q)_\mathbf{k}$ the bare HH dispersion; terms quadratic in $\delta_{BS}$ are dropped. The dot LH pair also mediates local intralead scattering, $-[(|t_R^\eta|^2+|t_S^\eta|^2)/(E_{hl}-\mu)]\sum_{\mathbf{k}\mathbf{k}'}h^{\eta\dagger}_{\mathbf{k}}h^\eta_{\mathbf{k}'}$, a contact potential whose phase-independent shift of the dot level is absorbed into the level origin and whose higher-order dressing of the contacts is neglected. The interface amplitudes are
\begin{equation}
\begin{aligned}
    & V_\eta = t_H^\eta - \frac{1}{4}[t_R^\eta R^* + (t_R^\eta)^*R](\delta E_-+\delta E_+)
    \\
    & \mathbf{W}_\eta = \frac{1}{4}(\delta E_- - \delta E_+)\begin{pmatrix}
        -it_S^\eta R \\
        t_S^\eta R \\
        it_R^\eta R^*
    \end{pmatrix} + \mathrm{c.c.}
    \\
    & V_{\mathrm{MT},\eta} = \frac{1}{4}[it_S^\eta\delta_{BS}^* - i(t_S^\eta)^*\delta_{BS}](\delta E_- - \delta E_+)
    \\
    & \mathbf{W}_{\mathrm{MT},\eta} = \frac{1}{4}(\delta E_- + \delta E_+)\begin{pmatrix}
        t_R^\eta\delta_{BS} \\
        -i(t_R^\eta)^*\delta_{BS}^* \\
        -t_S^\eta\delta_{BS}^*
    \end{pmatrix} + \mathrm{c.c.},
\end{aligned}
\label{eq:Appendix_tunneling-terms}
\end{equation}
with $\delta E_\pm=1/E_{hl}+1/(E_{hl}\pm\mu)$.
For the geometry of Eq.~(\ref{eq:p-couplings}) and a real $R$, $\mathbf{W}_\eta$ points along $y$, which sets $\mathbf{n}=\mathbf{e}_y$, and $\mathbf{W}_L=-\mathbf{W}_R$. A transfer between HH states of the two regions ($\varepsilon^{(0)}_a=\varepsilon^{(0)}_b=0$) through a virtual dot LH state ($\varepsilon^{(0)}_\ell=E_{hl}-\mu$), along $\mathrm{SC}_R$ HH $\to$ dot LH $\to$ $\mathrm{SC}_L$ HH, gives the cotunnel
\begin{equation}
\begin{aligned}
    & V_\mathrm{CT} = -\frac{t_R^L(t_R^R)^* + t_S^L(t_S^R)^*}{2(E_{hl}-\mu)} + \mathrm{c.c.}
    \\
    & \mathbf{W}_\mathrm{CT} = \frac{1}{E_{hl}-\mu}\,\mathrm{Im}\begin{pmatrix}
        t_R^Lt_S^R - t_S^Lt_R^R \\
        it_R^Lt_S^R - it_S^Lt_R^R \\
        t_R^L(t_R^R)^* + t_S^L(t_S^R)^*
    \end{pmatrix}
\end{aligned}
\label{eq:Appendix_cotunnel}
\end{equation}
The virtual dot LH states thus generate a real interlead hopping $\propto s_Ls_R$, the hole counterpart of the transfer through nonresonant dot levels in the supplement of Ref.~\cite{PhysRevLett.131.097001}, whose scalar hopping corresponds to $V_\mathrm{CT}$.

\subsection{Effective quantum dot doublet theory}\label{appendix:dot-theory}
The remaining step to obtain Eq.~\eqref{eq:H_AHSQ} is to integrate out the superconducting degrees of freedom. We perform this step through their Green function (GF), projecting to the dot Nambu spinors $(b_\Uparrow,b_\Downarrow,b_\Uparrow^\dagger,b_\Downarrow^\dagger)$. Here $\omega$ has units of energy. The GFs are given by
\begin{equation}
\begin{aligned}
    G_\mathrm{SC}(\omega) &= \begin{pmatrix}
        G_{\mathrm{SC},L}^{-1}(\omega) & -H_\mathrm{CT} \\
        -H_\mathrm{CT}^\dagger & G_{\mathrm{SC},R}^{-1}(\omega)
    \end{pmatrix}^{-1}
\end{aligned}
\end{equation}
\begin{equation}
\begin{aligned}
    \Sigma(\omega)=\sum_{\eta,\eta'=L,R}&\mathrm{diag}(H_{T,\eta},-H_{T,\eta}^*)\,G_{\mathrm{SC},\eta\eta'}(\omega)
    \\
    &\times\mathrm{diag}(H_{T,\eta'},-H_{T,\eta'}^*)^\dagger ,
\end{aligned}
\label{eq:Appendix_Sigma-full}
\end{equation}
\begin{equation}
    G_\mathrm{QD}^{-1}(\omega)=\omega-\mathrm{diag}(H_\mathrm{QD},-H_\mathrm{QD}^*)-\Sigma(\omega),
    \label{eq:Appendix_Dyson}
\end{equation}
where $G_{\mathrm{SC},\eta}$ is the $4\times4$ GF of region $\eta$ alone, $H_\mathrm{CT}$ stands for its Nambu form $\mathrm{diag}(H_\mathrm{CT},-H_\mathrm{CT}^*)$ and $G_{\mathrm{SC},\eta\eta'}$ the blocks of $G_\mathrm{SC}$. The doublet is the pole of $G_\mathrm{QD}$ inside the gap.

The reservoirs have a constant normal density of states $\rho$ per spin and we take the infinite bandwidth limit, hence for $|\omega|<\Delta$ and $\mathbf{B}=0$
\begin{equation}
\begin{aligned}
    G_{\mathrm{SC},\eta}(\omega) &= \int d\varepsilon_{k,\eta}\,\rho\,[\omega - H_{\mathrm{SC},\eta}]^{-1}
    \\
    &=-\pi\rho\,\frac{\omega+H_{\mathrm{SC},\eta}\big|_{\varepsilon_{k,\eta}=0,\mathbf{B}=0}}{\sqrt{\Delta^2-\omega^2}} .
\end{aligned}
    \label{eq:Appendix_lead-GF}
\end{equation}
By expanding linearly in $\mathbf{B}$, $G_{\mathrm{SC},\eta}(0)$ acquires the correction $(\pi\rho/\Delta)\,\mathrm{diag}(\mathbf{h}_\eta\cdot\boldsymbol{\sigma},-\mathbf{h}_\eta\cdot\boldsymbol{\sigma}^*)$ with $\mathbf{h}_\eta=\frac{1}{2}\mu_B\gmat^\eta_\mathrm{SC}\mathbf{B}$.

For a pole close to the gap center, $|\omega|\ll\Delta$, we expand $\Sigma(\omega)\simeq\Sigma(0)+\omega\,\partial_\omega\Sigma(0)$ in Eq.~(\ref{eq:Appendix_Dyson}). The frequency derivative has a physical meaning: the dressed dot level is a superposition of the dot orbital and of quasiparticle states of the reservoirs, and $-\partial_\omega\Sigma$ measures the weight it carries in the reservoirs. Since $\partial_\omega G_{\mathrm{SC},\eta}(0)=-(\pi\rho/\Delta)\,1$ and $H_{T,\eta}H_{T,\eta}^\dagger=(V_\eta^2+|\mathbf{W}_\eta|^2)\sigma_0$ at zero field, at zero field and zero cotunnel order the derivative is a scalar and the weight on the dot can be estimated as
\begin{equation}
    w_0=\left[1+\frac{\pi\rho}{\Delta}\sum_\eta(V_\eta^2+|\mathbf{W}_\eta|^2)\right]^{-1},
    \label{eq:Appendix_Z}
\end{equation}
with the remaining weight $1-w_0$ in the reservoirs, $w_0\pi\rho(V_\eta^2+|\mathbf{W}_\eta|^2)/\Delta$ in region $\eta$. The spin of the dressed level responds with the local $g$-matrix of the region in which it resides, which is how the reservoirs enter its Zeeman term below.

The pole is then that of the static Nambu Hamiltonian
\begin{equation}
    H_\mathrm{QD}^\mathrm{eff} = w_0\begin{pmatrix}
        H_\mathrm{QD}+\Sigma_\mathrm{QD} & \Delta_\mathrm{QD} \\
        \Delta_\mathrm{QD}^\dagger & -H_\mathrm{QD}^*-\Sigma_\mathrm{QD}^*
    \end{pmatrix},
    \label{eq:Appendix_HQD-eff}
\end{equation}
where $\Sigma_\mathrm{QD}$ and $\Delta_\mathrm{QD}$ are the normal and anomalous blocks of $\Sigma(0)$. At leading order and simplifying for a single orbital, the zero-field anomalous block is
\begin{equation}
    \Delta_\mathrm{QD}=\pi\rho\sum_{\eta}e^{i\phi_\eta}(V_\eta^2+|\mathbf{W}_\eta|^2)\,i\sigma_y .
    \label{eq:Appendix_pairing}
\end{equation}
Local singlet pairing couples the empty and doubly occupied dot states; projection onto the singly occupied sector, the odd doublet that forms the qubit, therefore leaves the normal block $w_0(H_\mathrm{QD}+\Sigma_\mathrm{QD})$, and the phase dependence of the doublet comes from $\Sigma_\mathrm{QD}$. With the dimensionless cotunnel $t=\pi\rho V_\mathrm{CT}$, at leading order in $t$, keeping the scalar part of $H_\mathrm{CT}$, linear order in $\mathbf{B}$ and second order in the interface amplitudes of each region, we get
\begin{equation}
\begin{aligned}
    \Sigma_\mathrm{QD} =\;& E_0\cos\phi-\GO\sin\phi-E_\mathrm{SO}\,\mathbf{n}\cdot\boldsymbol{\sigma}\sin\phi
    \\
    &-\mathbf{E}_\mathrm{MT}\cdot\boldsymbol{\sigma}\cos\phi+\frac{\mu_B}{2}\boldsymbol{\sigma}\cdot(\delta\gmat\mathbf{B}),
\end{aligned}
\label{eq:Appendix_spin-doublet}
\end{equation}
up to a phase-independent scalar absorbed into the level origin. The phase $\phi$ is the gauge-invariant junction phase $\phi=\phi_L-\phi_R$.
The four harmonics come from the two pairing blocks connected by $H_\mathrm{CT}$,
\begin{equation}
\begin{aligned}
    E_0 &= -2\pi\rho\,t\,(V_LV_R+\mathbf{W}_L\cdot\mathbf{W}_R),
    \\
    \GO &= -2\pi\rho\,t\,(V_LV_{\mathrm{MT},R} - V_RV_{\mathrm{MT},L}
    \\
    &\qquad\quad + \mathbf{W}_R\cdot\mathbf{W}_{\mathrm{MT},L} - \mathbf{W}_L\cdot\mathbf{W}_{\mathrm{MT},R}),
    \\
    \ESO\mathbf{n} &= 2\pi\rho\,t\,(V_R\mathbf{W}_L - V_L\mathbf{W}_R - \mathbf{W}_L\times\mathbf{W}_R),
    \\
    \mathbf{E}_\mathrm{MT} &= 2\pi\rho\,t\sum_{\eta\neq\eta'}(V_\eta\mathbf{W}_{\mathrm{MT},\eta'} + \mathbf{W}_\eta\times\mathbf{W}_{\mathrm{MT},\eta'}
    \\
    &\qquad\quad + V_{\mathrm{MT},\eta}\mathbf{W}_{\eta'}).
\end{aligned}
\label{eq:Appendix_mapping}
\end{equation}
The zero-field transfers give the Josephson and spin-orbit harmonics, the field-linear components provide their time-reversal-odd partners. With $\mathbf{W}_L=-\mathbf{W}_R$ along $y$ in the frame of Eq.~(\ref{eq:Appendix_HH-model}), $E_\mathrm{SO}\mathbf{n}$ lies along $\mathbf{n}=\mathbf{e}_y$. Spin-orbit cotunneling, $\mathbf{W}_\mathrm{CT}$ in Eq.~(\ref{eq:Appendix_cotunnel}), and magnetic cotunneling, the field-linear correction to $H_\mathrm{CT}$, may further contribute to these harmonics. We leave them out of the analysis for simplicity, since they only renormalize the coefficients of Eq.~(\ref{eq:H_AHSQ}) without bringing new physics. The phase-independent term comes from the Zeeman part of the reservoir GF,
\begin{equation}
\begin{aligned}
    \delta\gmat\mathbf{B}=\frac{\pi\rho}{\Delta}\sum_{\eta=L,R}\Big[&(V_\eta^2-|\mathbf{W}_\eta|^2)(\gmat_\mathrm{SC}^\eta\mathbf{B})
    \\
    &+2\mathbf{W}_\eta\big(\mathbf{W}_\eta\cdot\gmat_\mathrm{SC}^\eta\mathbf{B}\big)
    \\
    &+2V_\eta\mathbf{W}_\eta\times(\gmat_\mathrm{SC}^\eta\mathbf{B})\Big],
\end{aligned}
\label{eq:Appendix_dg}
\end{equation}
the response of the spin weight residing in the proximitized regions, rotated by the spin-active transfers: $\delta\gmat\mathbf{B}\cdot\boldsymbol{\sigma}=(\pi\rho/\Delta)\sum_\eta H_{T,\eta}(\gmat^\eta_\mathrm{SC}\mathbf{B}\cdot\boldsymbol{\sigma})H_{T,\eta}^\dagger$ at zero field. It introduces a proximity-induced correction to $\gmat_\mathrm{QD}$. The Zeeman term is, therefore
\begin{equation}
    \mathbf{E}_Z=w_0\,\mu_B\,(\gmat_\mathrm{QD}+\delta\gmat)\mathbf{B}.
    \label{eq:Appendix_EZ}
\end{equation}

The low-energy truncation above does not retain the full phase dependence of the hybridization-induced Zeeman response. Such a response is present already for a non-interacting level when its finite-energy poles are retained. The correction to the odd doublet contribution is evaluated in Appendix~\ref{appendix:knight}: it is fourth order in the interface amplitudes, like $E_0$, and its magnetic response reflects the contrast between the dot and proximitized-hole $g$-matrices. The figures combine it with hole magnetotunneling through $\gB=\gmat_\mathrm{MT}+\gmat_\mathrm{K}$.

\subsection{Orbital corrections}\label{appendix:orbital}
Additional nonresonant dot levels provide further paths between the regions independent of the LH states~\cite{PhysRevLett.131.097001}. Let $\ell$ label additional, well-separated zero-field eigenpairs of the isolated dot with energy $\varepsilon_\ell$ from the Fermi level and $2\times2$ transfer $H_{T,\ell\eta}$ from region $\eta$, in the convention of $H_{T,\eta}$. Their elimination, as in Eq.~(\ref{eq:Appendix_resolvent}), extends the bridge of Eq.~(\ref{eq:Appendix_HH-model}) to
\begin{equation}
    H_\mathrm{CT}\ \longrightarrow\ H_\mathrm{CT}+\sum_\ell\frac{H_{T,\ell L}^\dagger H_{T,\ell R}}{E-\varepsilon_\ell},
    \label{eq:Appendix_level-sum}
\end{equation}
which introduces non-resonant excited level contributions to cotunnel~\cite{PhysRevLett.131.097001}. Spin-orbit cotunneling and magnetic cotunneling through these processes are also possible; however, we do not treat them separately, since these corrections retain the Hamiltonian structure of Eq.~(\ref{eq:H_AHSQ}) at the order considered and are absorbed in its coefficients.

For hole spins, another important orbital contribution is the vector potential in Eq.~(\ref{eq:Appendix_LK}). Its local magnetic response is included in the regional $g$-matrices, while the resulting changes in $H_{T,\eta}$ and $H_\mathrm{CT}$ enter the same reservoir self-energy, Eq.~(\ref{eq:Appendix_Sigma-full}). Virtual excited states, including the odd vertical LH subbands reached through $S$, also contribute to these matrix elements.

\section{Interacting dot and Knight shift}\label{appendix:knight}
Appendix~\ref{appendix:microscopic-model} treats the dot as a single level without interaction. For a dot with charging energy $U\gg\Delta$ the qubit doublet is the odd-occupancy ground state of an Anderson impurity coupled to two superconducting leads, here the proximitized leads with their induced gap, which is the model of Ref.~\cite{pavesic2023impurity}. Adapting our hole spin model from Appendix~\ref{appendix:microscopic-model} requires adding the charging energy to the dot term in Eq.~(\ref{eq:Appendix_HH-model}); the leads $H_{\mathrm{SC},\eta}$ and the transfers $H_{T,\eta}$ are unchanged. With $b=(b_\Uparrow,b_\Downarrow)^T$ and $n=n_\Uparrow+n_\Downarrow$ the number of holes in the dot, the dot term becomes
\begin{equation}
\begin{aligned}
    b^\dagger H_\mathrm{QD}\,b+U n_\Uparrow n_\Downarrow=\;&\frac{U}{2}(n-1)^2+\delta\,(n-1)
    \\
    &+\frac{\mu_B}{2}\,b^\dagger\boldsymbol{\sigma}\cdot(\gmat_\mathrm{QD}\mathbf{B})b,
\end{aligned}
    \label{eq:anderson-dot}
\end{equation}
up to a constant, where $\delta=\varepsilon_\mathrm{QD}-\mu+U/2$ is the dot level of Eq.~(\ref{eq:Appendix_HH-model}) measured from the midpoint of the odd Coulomb valley and set by the plunger gate. The singly occupied dot, $n=1$, hosts the doublet onto which Appendix~\ref{appendix:dot-theory} projects; the empty and the doubly occupied dot lie $U/2-\delta$ and $U/2+\delta$ above it. Throughout this work the plunger is set to $\delta=0$, where Eq.~(\ref{eq:H_AHSQ}) and the parameters of Table~\ref{tab:parameters} are evaluated.

The interaction introduces corrections to the quasiparticle weight $w_0$ of Eq.~(\ref{eq:Appendix_Z}), and its phase dependence, the impurity Knight shift. At zero field, the dot spin doublet projects onto $w(\phi)\,\boldsymbol{\sigma}/2$ and that of the quasiparticles of the proximitized leads onto $[1-w(\phi)]\,\boldsymbol{\sigma}/2$. To linear order in the field, the former responds with $\gmat_\mathrm{QD}$ and the latter with $\gmat_\mathrm{SC}$. Before including magnetotunneling, the effective $g$-matrix is
\begin{equation}
\begin{aligned}
    \gmat_\mathrm{eff}(\phi)&=\gmat_\mathrm{SC}+w(\phi)\,(\gmat_\mathrm{QD}-\gmat_\mathrm{SC})
    \\
    &=\gmat+k_1\cos\phi\,(\gmat_\mathrm{QD}-\gmat_\mathrm{SC})=\gmat-\gmat_\mathrm{K}\cos\phi,
\end{aligned}
    \label{eq:geff-knight}
\end{equation}
where the second line expands $w(\phi)=w+k_1\cos\phi+\cdots$ in harmonics. The first term is the weighted average of the $g$-matrix, with the interaction-renormalized spin weight $w$; the second is the Knight shift, $\gmat_\mathrm{K}=k_1(\gmat_\mathrm{SC}-\gmat_\mathrm{QD})$, which vanishes for identical $g$-matrices, when a uniform field couples to the conserved total spin. In Eq.~(\ref{eq:H_AHSQ}) it adds to the magnetotunneling, $\gB=\gmat_\mathrm{MT}+\gmat_\mathrm{K}$.

We evaluate $w$ and $k_1$ in perturbation theory in the hybridizations $\Gamma_\eta=\pi\rho V_\eta^2$, following Ref.~\cite{pavesic2023impurity}. The phase-averaged weight arises at second order, from single tunnel events that return through the same contact, and the phase dependence at fourth order, from the transfer of a Cooper pair between the two leads through the dot, the same processes that give the doublet its Josephson energy $E_0$. Each tunnel event takes the dot from $n=1$ to $n=0$ or $n=2$ and leaves a quasiparticle in a lead. Without interaction such a state costs the quasiparticle energy alone, and Eq.~(\ref{eq:Appendix_Z}) gives $1-w_0\simeq(\Gamma_L+\Gamma_R)/\Delta$ to leading order; with interaction it costs in addition the charging energy $U/2\mp\delta$ of Eq.~(\ref{eq:anderson-dot}). For $\Delta\ll U$ the two terms of $w(\phi)=w+k_1\cos\phi$ can be approximated by
\begin{equation}
\begin{aligned}
    1-w&\simeq\frac{\Gamma_L+\Gamma_R}{\pi}\left[\frac{1}{U/2-\delta}+\frac{1}{U/2+\delta}\right],
    \\
    k_1&\simeq\frac{2\Gamma_L\Gamma_R}{\pi^2}\left[\frac{1}{U/2-\delta}+\frac{1}{U/2+\delta}\right]^2,
\end{aligned}
    \label{eq:w-delta}
\end{equation}
where $w$ is the phase-averaged weight and the bracket equals $(4/U)/[1-(2\delta/U)^2]$. The midpoint is the chosen working point for two reasons. First, the phase-averaged weight on the dot is maximal there: the nearer of the two charge states is as far as the valley allows, $U/2$, and the perturbation theory in $\Gamma_\eta$ used here, which treats the doublet as a dot spin weakly dressed by the leads, is best. Toward the edges of the valley the weight moves into the leads~\cite{pavesic2023impurity} and the doublet gives way to the singlet~\cite{Katsaros-granularAl}. Second, at the midpoint charge noise shifts in $\delta$ change $w$, $E_0$ and $k_1$, and through them the $g$-matrices of Eq.~(\ref{eq:H_AHSQ}), only to second order; with the parameters of Table~\ref{tab:parameters}, $1-w$ and $k_1$ are only corrected to order $O(4\delta^2/U^2)$, and the fluctuations in $\delta$ are extremely small compared to $U$. The noise estimate of Appendix~\ref{appendix:noise} retains the $\delta$ dependence of $w$ and $k_1$ only.

For the chosen parameters in Table~\ref{tab:parameters}, keeping the finite ratio $\Delta/U$ and with the hybridization $\pi\rho V_0^2$ for which these fourth-order processes give the quoted $E_0$, we find $w=0.856$: the dot carries most of the spin weight, hence $\gmat$ keeps the signs of $\gmat_\mathrm{QD}$. We also get $k_1=0.0115$ and $\gmat_\mathrm{K}=-\mathrm{diag}(0.013,0.015,0.054)$. Combined with $\gmat_\mathrm{MT}=(E_0/V_0)\gmat_T$ (Appendix~\ref{appendix:barriers}), the ratio of the two cosine terms along each principal axis,
\begin{equation}
    \left|\frac{g_{\mathrm{K},ii}}{g_{\mathrm{MT},ii}}\right|=(0.25,0.60,1.04),
    \label{eq:knight-ratio}
\end{equation}
does not depend on the hybridization or on $E_0$: the Knight term cannot be made small by weakening the barriers at fixed $E_0$. It is controlled by the strength of magnetotunneling per tunnel event, $\gmat_T/V_0$, measured against the magnetic contrast $(\gmat_\mathrm{QD}-\gmat_\mathrm{SC})/\Delta$, and only weakly by $U$. 

\section{Parameters and barrier dependence}\label{appendix:barriers}
\begin{table}[t]
\caption{Parameters of the quantitative figures; Fig.~\ref{fig:figSP} is an illustrative spectrum. Energies in $\mu$eV unless stated; $g$-matrices in the $(x,y,z)$ frame of Fig.~\ref{fig:fig1}, with $z$ the growth axis and $x$ the junction direction; $\mathbf{n}=\mathbf{e}_y$ and $\GO=0$; $g$-matrices, $w$ and $k_1$ are dimensionless. Blocks: inputs (Appendix~\ref{appendix:barriers}); outputs of Appendix~\ref{appendix:knight}; algebraic consequences at the working point $s_\text{sym}=1$, $s_\text{asym}=0$, Eqs.~(\ref{eq:g-barriers})--(\ref{eq:gB-nominal}). In the wide-band limit, $V_0$ and $\pi\rho V_0^2$ fix $\rho=1.39\times10^{-3}~\mu\mathrm{eV}^{-1}$.}
\label{tab:parameters}
\begin{ruledtabular}
\begin{tabular}{ll}
$\Delta$ & 200 \\
$U$ & 3000 \\
$V_0$ & 200 \\
$E_0/h$ & 1~GHz \\
$E_\mathrm{SO}/h$ & 0 or 0.5~GHz \\
$\gmat_\mathrm{QD}$ & $\mathrm{diag}(0.4,-0.2,8)$ \\
$\gmat_\mathrm{SC}$ & $\mathrm{diag}(-0.7,-1.5,3.3)$ \\
$g_{zx}$, $g_{xz}$ & $-0.4$, $-1.9$ \\
$\gmat_T$ & $\mathrm{diag}(2.4,1.2,-2.5)$ \\
\hline
$\pi\rho V_0^2$ & 175 \\
$w$ & 0.856 \\
$k_1$ & 0.0115 \\
\hline
$\gmat$ & $\mathrm{diag}(0.24,-0.39,7.32)$ \\
$\gmat_\mathrm{MT}$ & $10^{-2}\,\mathrm{diag}(5.0,2.5,-5.2)$ \\
$\gmat_\mathrm{K}$ & $10^{-2}\,\mathrm{diag}(-1.3,-1.5,-5.4)$ \\
$\gB$ & $10^{-2}\,\mathrm{diag}(3.7,1.0,-10.6)$ \\
$\partial_{s_\text{sym}}\gmat$ & $\mathrm{diag}(-0.32,-0.37,-1.35)$ \\
\end{tabular}
\end{ruledtabular}
\end{table}
Table~\ref{tab:parameters} collects the parameters of the quantitative figures: the inputs of Eq.~(\ref{eq:H_AHSQ}), the outputs of Appendix~\ref{appendix:knight} at these inputs, and their algebraic consequences. We first motivate the inputs and then give their dependence on the two tunnel barriers.

The energy scales are those of Al/Ge hybrid devices. $\Delta=200~\mu$eV is the gap of a thin Al film~\cite{meservey1971properties}, of the order of the gaps induced in planar Ge~\cite{Tosato2023,Katsaros-granularAl}, and $U=3$~meV is a representative charging energy of the Coulomb diamonds of Ref.~\cite{Katsaros-granularAl}. $E_0/h=1$~GHz and $E_\mathrm{SO}/h=0.5$~GHz are in the range of the size observed for spin-split Andreev levels~\cite{tosi2019spin,Hays_Science2021}; $E_\mathrm{SO}=0$ covers devices where it is negligible. $V_0=200~\mu$eV and $\gmat_T$ are compatible with proximitized Ge dots~\cite{Katsaros-granularAl} and motivated by the Luttinger-Kohn calculation of spin-dependent magnetotunneling in a Ge heavy-hole double dot~\cite{JC_magneto}, which gives the proportionality of the magnetotunnel matrix to the tunnel amplitude.

The magnetic responses are representative inputs. $\gmat_\mathrm{QD}=\mathrm{diag}(0.4,-0.2,8)$ is compatible with a heavy-hole dot in strained planar Ge, with an out-of-plane $g$ of order $10$ and in-plane components of order $0.1$--$0.5$, as measured~\cite{hendrickx2021four,jirovec2021singlet,hendrickx2024sweet}, compatible with a slightly elongated or strained dot~\cite{terrazos2021theory,martinez2022hole,rodriguez2023linear,AbadilloPRL2023}; a circular dot would give $g_{xx}=-g_{yy}$, and the unequal in-plane magnitudes describe a dot elongated along $x$. $\gmat_\mathrm{SC}=\mathrm{diag}(-0.7,-1.5,3.3)$ is the response of the proximitized hole gas, constructed as an intermediate between the heavy-hole tensor of the bare hole gas and that of the Al film, with weights of about $40\%$ and $60\%$ common to all axes: metallization renormalizes the semiconductor $g$-factors toward that of the superconductor~\cite{adelsberger2023microscopic}. The implied 2DHG bare tensor, $\mathrm{diag}(1.25,-0.75,11.25)$, has the large out-of-plane value of the Ge heavy-hole gas; its unequal in-plane magnitudes, like those of $\gmat_\mathrm{QD}$, are a working assumption. The mirror-odd elements $g_{zx}=-0.4$ and $g_{xz}=-1.9$ of the left region (opposite signs for the right region) are proximity- and spin-orbit-induced off-diagonal response of the kind obtained in Ref.~\cite{babkin2024superconducting} and ~\cite{JC_magneto}. They can be understood from the element $t_{xz}$, which makes the transfer across each barrier spin dependent, an effective SOC along $y$ for motion along $x$ ($\mathbf{W}_L=-\mathbf{W}_R\parallel\mathbf{n}$). A hole crossing the left (right) barrier therefore precesses about $\mathbf{n}=\mathbf{e}_y$ by an angle $-\theta$ ($+\theta$), and the response of each region seen from the dot is the lead tensor rotated by this angle. Normalizing the rotated tensor to keep $\gmat_\mathrm{SC}$ as its even part, the rotation adds $g_{zx}=g_{\mathrm{SC},xx}\tan\theta$ and $g_{xz}=-g_{\mathrm{SC},zz}\tan\theta$ to the left region and the opposite to the right one. The two elements therefore come together, in the ratio $g_{xz}/g_{zx}=-g_{\mathrm{SC},zz}/g_{\mathrm{SC},xx}=4.7$ set by the anisotropy of the lead; $g_{zx}=-0.4$ corresponds to $\tan\theta=0.57$ ($\theta\simeq30^\circ$), a strong precession across the barrier, chosen to illustrate this kind of mechanism. A more realistic value would require going beyond the perturbative theory that we present in this manuscript. These $g$-matrices, like $\gmat_T$, are representative values guided by the references above, not the outcome of a microscopic calculation for a specific device, and we treat them and $\ESO$ as independent effective parameters. A microscopic calculation may shift the sweet lines and the optimal working points, but the qualitative physics will persist: a proximity effect that lowers the vertical $g$-factor and enhances an in-plane one, and a cosine field not parallel to the Zeeman field.

A barrier gate rescales the interface elements of its junction, Eq.~(\ref{eq:p-couplings}), to which the amplitudes $V_\eta$, $\mathbf{W}_\eta$, $V_{\mathrm{MT},\eta}$ and $\mathbf{W}_{\mathrm{MT},\eta}$ of Eq.~(\ref{eq:Appendix_tunneling-terms}) are all proportional. We write $V_\eta=s_\eta V_0$, $\mathbf{W}_\eta=s_\eta\mathbf{W}_0^\eta$, $V_{\mathrm{MT},\eta}=s_\eta V_{\mathrm{MT},0}^\eta$ and $\mathbf{W}_{\mathrm{MT},\eta}=s_\eta\mathbf{W}_{\mathrm{MT},0}^\eta$, with fixed nominal spin structures in the common pseudospin frame of Eq.~(\ref{eq:Appendix_HH-model}) ($\mathbf{W}_0^L=-\mathbf{W}_0^R$, since $t_S^\eta\propto t_{xz}^\eta$ is odd under the mirror $x\to-x$, and $\mathbf{W}_{\mathrm{MT},0}^L=\mathbf{W}_{\mathrm{MT},0}^R$ to leading order in $t_S^\eta/t_R^\eta$), $V_0$ the nominal interface element and $s_\eta$ a dimensionless barrier coordinate, equal to one at the working point and exponentially sensitive to the barrier gate voltage. The hybridization with each proximitized region is then $\Gamma_\eta=\pi\rho V_\eta^2=s_\eta^2\,\pi\rho V_0^2$. We use the symmetric and antisymmetric combinations $s_\text{sym}=(s_L+s_R)/2$ and $s_\text{asym}=(s_L-s_R)/2$, thus $s_{L,R}=s_\text{sym}\pm s_\text{asym}$ and the working point is $s_\text{sym}=1$, $s_\text{asym}=0$.

Furthermore, a barrier change modifies the hybridizations and therefore the spin weight of the doublet on the dot: at the retained order, $1-w\propto\Gamma_L+\Gamma_R$ (Appendix~\ref{appendix:knight}). The figures use the two-region model
\begin{align}
    w(s_L,s_R)&=1-\frac{1-w(1,1)}{2}\,(s_L^2+s_R^2),
    \label{eq:w-barriers}
    \\
    \gmat(s_L,s_R)&=\gmat_\mathrm{QD}+\frac{1-w(1,1)}{2}\sum_{\eta=L,R}s_\eta^2\,(\gmat_\mathrm{SC}^\eta-\gmat_\mathrm{QD}),
    \label{eq:g-barriers}
\end{align}
over $0.7\le s_\text{sym}\le1.3$ and $|s_\text{asym}|\le0.3$, with $w(1,1)=0.856$ from Appendix~\ref{appendix:knight}. The common-region projection of Eq.~(\ref{eq:geff-knight}) motivates the weighted form; the mirror $x\to-x$ exchanges the two regions, $\gmat_\mathrm{SC}^{L,R}=\gmat_\mathrm{SC}\pm\hat{O}$, and we retain the two mirror-odd elements, $O_{zx}=g_{zx}$, which couples $B_x$ to $\sigma_z$, and $O_{xz}=g_{xz}$, which couples $B_z$ to $\sigma_x$, as phenomenological parameters. At balance the odd parts cancel; a symmetric change moves $\gmat$ along the line joining $\gmat_\mathrm{QD}$ and $\gmat_\mathrm{SC}$, and an antisymmetric change uncovers the odd part,
\begin{equation}
\begin{aligned}
    \partial_{s_\text{sym}}\gmat\big|_{s_\text{asym}=0} &= (\partial_{s_\text{sym}}w)\,(\gmat_\mathrm{QD}-\gmat_\mathrm{SC}),
    \\
    \partial_{s_\text{asym}}\gmat\big|_{s_\text{asym}=0} &= \frac{2(1-w)}{s_\text{sym}}\,\hat{O},
\end{aligned}
    \label{eq:g-derivatives}
\end{equation}
with $\partial_{s_\text{sym}}w=-2(1-w)/s_\text{sym}$. Hence $\hbar\,\partial_{s_\text{asym}}\Om=2(1-w)\mu_B(g_{zx}B_x\mathbf{e}_z+g_{xz}B_z\mathbf{e}_x)/s_\text{sym}$, which gives the antisymmetric drive of Eq.~(\ref{eq:asym-drive}). It is transverse to $\Om$ in the plane of the hole gas, $B_z=0$, and on the mirror plane $b_x=0$, where $\Omega_x=0$; elsewhere its longitudinal part is proportional to $b_xb_z[g_{xz}(g_{xx}-g_{\phi,xx}\cos\phi)+g_{zx}(g_{zz}-g_{\phi,zz}\cos\phi)]$, which does not vanish for the parameters of Table~\ref{tab:parameters}.

Finally, $E_0$, $E_\mathrm{SO}$ and $\mathbf{E}_\mathrm{MT}$ of Eq.~(\ref{eq:Appendix_mapping}) are products of the two interface amplitudes with the cotunnel $t\propto V_LV_R$, fourth order in the interface hopping with two tunnel events per barrier, and the Knight harmonic $k_1\propto\Gamma_L\Gamma_R$ is of the same order (Appendix~\ref{appendix:knight}). Under a barrier change we scale all of them alike, by
\begin{equation}
    F(s_L,s_R) = (s_Ls_R)^2 =(s_\text{sym}^2-s_\text{asym}^2)^2 ,
    \label{eq:F-barriers}
\end{equation}
even in $s_\text{asym}$ and with $\partial_{s_\text{sym}}F=4$ at the working point, keeping $\gmat_\mathrm{QD}$, $\gmat_\mathrm{SC}$, $\hat{O}$ and $\gmat_T$ fixed. The total cosine field is $\GB=\frac{1}{2}\mu_B\gB\mathbf{B}$, with
\begin{equation}
\begin{aligned}
    &\gmat_\mathrm{MT}=\frac{E_0}{V_0}\,\gmat_T,\qquad
    \gmat_\mathrm{K}=k_1(\gmat_\mathrm{SC}-\gmat_\mathrm{QD}),
    \\
    &\gB=\gmat_\mathrm{MT}+\gmat_\mathrm{K},
\end{aligned}
    \label{eq:gB-nominal}
\end{equation}
at the working point and $\gB(s_L,s_R)=F\,\gB$. The bare magnetotunnel matrix $\gmat_T$ is the field-linear fraction of the tunneling harmonic per interface element, $\mu_B\gmat_T\mathbf{B}/(2V_0)\equiv-2\mathbf{W}_{\mathrm{MT},0}/V_0$ at the working point [Eq.~(\ref{eq:Appendix_mapping}), $|\mathbf{W}_\eta|\ll V_\eta$]; it collects the interface light-hole contributions, and its value is a representative input, as is the prescription $\gmat_\mathrm{MT}=(E_0/V_0)\gmat_T$ with the $E_0$ of Appendix~\ref{appendix:knight}.

\section{Detailed corrections to the AHSQ spectrum}\label{app:spectrum}
\begin{figure}[t]
    \centering
    \includegraphics[width=\linewidth]{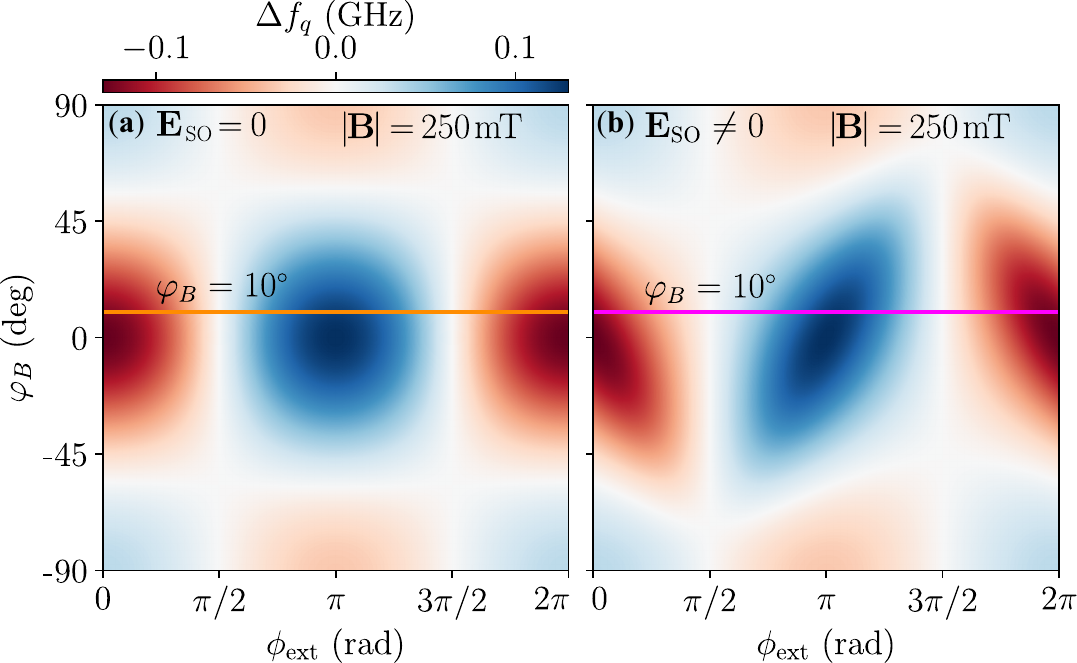}
    \caption{\textbf{Qubit frequency difference $\Delta f_q$.} $\Delta f_q$ at $B=250$ mT as a function of $\phi$ and the in-plane field angle $\varphi_B$ ($\theta_B=90^\circ$), for \textbf{(a)} $\ESO=0$ and \textbf{(b)} $\ESO/h=0.5$ GHz. Horizontal lines at $\varphi_B=10^\circ$ indicate the cuts shown in Fig. \ref{fig:figSP}(c, d). Remaining parameters in Table \ref{tab:parameters}.}
    \label{fig:figSP_app}
\end{figure}
Here we complete the description of the distortion of the ASQ double well by the cosine field, Fig.~\ref{fig:figSP}(d), and discuss the symmetries of the maps in Fig.~\ref{fig:figSP_app}. It is convenient to decompose $\GB$ in terms of the Zeeman and spin-orbit fields. We define a complete basis in spin space using $\mathbf{n}$ together with the direction $\eperp$ of the Zeeman component perpendicular to it, for $\EZperp>0$. To complete the full space, we add the normal to the plane formed by the SO and Zeeman vectors $\eN=\mathbf{n}\times\eperp$, and write $\GB=\GBpar\mathbf{n}+\GBperp\eperp+\GBN\eN$. The ASQ Larmor vector is parallel to $(\EZpar-2\ESO\sin\phi)\mathbf{n}+\EZperp\eperp$, in the plane of $\mathbf{n}$ and $\eperp$, and the first-order correction of Eq.~(\ref{eq:dfq1}) becomes
\begin{equation}\label{eq:dfq1-components}
    h\Delta f_q(\phi)\simeq-2\cos\phi\,\frac{(\EZpar-2\ESO\sin\phi)\GBpar+\EZperp\GBperp}{hf_q^\mathrm{ASQ}(\phi)} .
\end{equation}
The normal component $\GBN$ has no first-order effect on the spectrum, although it can rotate the spin. The other two components act differently.

The component along the SO axis $\GBpar$ makes the Josephson energy itself spin dependent along $\mathbf{n}$, $E_0\to E_0\mp\GBpar$ for spin $\pm\mathbf{n}$, and combines exactly with the SO term, $\ESO\sin\phi+\GBpar\cos\phi=[\ESO^2+(\GBpar)^2]^{1/2}\sin(\phi+\beta)$, with $\tan\beta=\GBpar/\ESO$: the ASQ spectrum is shifted rigidly in phase by $-\beta$, up to a second-order renormalization of $\ESO$. The perpendicular component $\GBperp$ produces the distortion seen in Fig.~\ref{fig:figSP}(d), where the frequencies of the two minima differ by $\Delta f_{\min}$. This feature follows from Eq.~(\ref{eq:dfq1-components}), whose $\GBperp$ part has the sign of $-\cos\phi$: it lowers $f_q$ on the half of the period where $\cos\phi>0$ and raises it on the half where $\cos\phi<0$ (for $\GBperp>0$, and the reverse otherwise). Consider first the minima, which lie on opposite sides of the $\phi\approx 3\pi/2$ maximum. Due to the different sign of the cosine field on each, their degeneracy is lifted by the splitting $\Delta f_\min$ of Eq.~(\ref{eq:dfmin}). Being of first order in $\GBperp$, this splitting is the most direct trace of this component in the spectrum. Besides, at the ASQ maxima, $\phi_{\max,+}=\pi/2$ and $\phi_{\max,-}=3\pi/2$, the $\GB$ correction vanishes but its slope in general does not. The maxima are then displaced from $\phi_{\max,\pm}$ to $\phi_{\max,\pm}+\Delta\phi_\pm$, with
\begin{equation}\label{eq:dphi}
    \Delta\phi_\pm\simeq -\frac{\GBpar}{\ESO} - \frac{\GBperp\EZperp}{\ESO(\EZpar\mp2\ESO)}.
\end{equation}
The parallel component shifts both maxima alike, which is the rigid shift above, whereas $\GBperp$ shifts them in opposite directions whenever the double well exists. Both equations assume a cosine field small compared with $\ESO$ and with the ASQ gap $\EZperp$, and extrema away from coalescence: the shifts must remain small compared with the separation of neighboring extrema, which fails near $\EZpar=\pm2\ESO$.

Figures \ref{fig:figSP_app}(a, b) maps $\Delta f_q$ for in-plane fields ($\theta_B=90^\circ$) as a function of phase and field azimuth $\varphi_B$. Without SO spin-splitting [Fig. \ref{fig:figSP_app}(a)], Eq.~(\ref{eq:dfq1}) factorizes into $h\Delta f_q\simeq-2\cos\phi\,\ez\cdot\GB$: every horizontal cut is a cosine, and the map vanishes on the vertical lines $\phi=\pi/2$ and $3\pi/2$. Here the two fields go from parallel, with $f_q(\pi)>f_q(0)$ [Eq. (\ref{eq:fq_pi_0})], to antiparallel as $\mathbf{B}$ rotates from $x$ to $y$, and they are perpendicular at the azimuth $|\varphi_B^0|\simeq56^\circ$ in Fig. \ref{fig:figSP_app}(a). On these nodal lines $f_q(\pi)=f_q(0)$, and the first-order correction of Eq. (\ref{eq:dfq1}) vanishes and reverses its sign across them. Such nodal lines can occur only if $\gB\not\propto\gmat$. The effect is thus strongly directional: at $B=250$~mT the correction reaches $\pm0.13$~GHz for $\mathbf{B}\parallel x$, but only $\pm0.035$~GHz for $\mathbf{B}\parallel y$. For finite $\ESO$ [Fig. \ref{fig:figSP_app}(b)] the map no longer factorizes, because $\w_0$ depends on the phase, but it keeps a similar magnitude and directionality and still vanishes at $\phi=\pi/2$ and $3\pi/2$.

The maps of Figs.~\ref{fig:figSP_app} inherit the symmetries of the junction. The map of Fig.~\ref{fig:figSP_app}(a) is even in $\varphi_B$, since reversing $b_y$ leaves Eq. (\ref{eq:fq-noSO}) unchanged for diagonal $g$-matrices, and its nodal azimuth is given by $\tan^2\varphi_B^0=-g_{xx}g_{\phi,xx}/(g_{yy}g_{\phi,yy})$. For finite $\ESO$ [Fig. \ref{fig:figSP_app}(b)] its symmetry is reduced to $(\varphi_B,\phi)\to(-\varphi_B,2\pi-\phi)$, the mirror $x\to-x$ of the junction, which reverses $b_y$ and the phase. The two principal directions isolate the two components of the previous paragraphs. For $\mathbf{B}\parallel x$, which is invariant under this mirror, $f_q(\phi)=f_q(2\pi-\phi)$; moreover, $\EZ\perp\mathbf{n}$ and $\GB\parallel\EZ$. Hence $\phi=0$ and $\pi$ remain stationary phases, as in the ASQ. Both are minima while $|\EZ\cdot\GB|<2(\ESO^2-|\GB|^2)$; then, with $|\EZ|>2|\GB|$, their splitting is exactly $h\Delta f_\min=4|\GB|$, and the maxima move symmetrically about $\pi$. For $\mathbf{B}\parallel y$, instead, $\EZ$, $\GB$ and $\mathbf{n}$ are collinear, and $f_q(\phi)$ is exactly that of an ASQ with SO amplitude $[\ESO^2+(\GBpar)^2]^{1/2}$, rigidly shifted by the angle $-\beta$, whose magnitude grows with the field.

\section{Noise model}\label{appendix:noise}

We treat each knob $\xi$ as a classical, stationary, Gaussian variable of zero mean, $\langle\delta\xi(t)\delta\xi(0)\rangle=\int\frac{d\omega}{2\pi}S_{\xi}(\omega)e^{-i\omega t}$, uncorrelated with the other knobs. Low-frequency noise of this kind arises from ensembles of fluctuators with a broad distribution of switching rates \cite{RevModPhys.86.361}: charge traps near the gates for the barriers and the plunger, and surface spins for the flux through the loop. The Gaussian assumption holds when many fluctuators couple weakly to the qubit; a single strongly coupled fluctuator would instead produce telegraph noise, which we do not consider. Table \ref{tab:noise-params} collects the noise parameters.

\begin{table}[h]
    \begin{ruledtabular}
        \begin{tabular}{lll}
            $A_\Phi$ & $5\mu\Phi_0$ & flux; $1-10\mu\Phi_0$ \cite{PhysRevLett.97.167001,PhysRevB.89.020503}
            \\
            $A_\phi=2\pi\frac{A_\Phi}{\Phi_0}$ & $3.1\times10^{-5}$ & phase
            \\
            $A_s$ & $10^{-3}$ & each barrier
            \\
            $A_\delta$ & $1.8$ $\mu$eV & dot level \cite{borovkov2026low}; $0.6$ $\mu$eV in \cite{Lodari_2021}
            \\
            $\omega_\mathrm{ir}/2\pi$ & $1$ Hz & infrared cutoff
            \\
            $t$ & $10$ $\mu$s & $|\ln\omega_\mathrm{ir}t|=9.7$
        \end{tabular}
    \end{ruledtabular}
    \caption{Noise parameters of Sec. \ref{sec:sweetspots}. Each knob $\xi$ has the two-sided spectrum $S_{\xi}(\omega)=2\pi A_{\xi}^2/|\omega|$ above $\omega_\mathrm{ir}$, extrapolated to $f_q$ for $T_1$, such that $A_{\xi}^2$ is the spectral density at $1$ Hz; experimental values are taken as reported, which is conservative: if they refer to one-sided spectra, the two-sided amplitudes are smaller by $\sqrt{2}$.}
    \label{tab:noise-params}
\end{table}

We estimate the barrier amplitude $A_s$ in a WKB picture, $V_\eta\propto\exp(-\kappa_BL_B)$, with $L_B$ the barrier width, $\kappa_B=\sqrt{2m^*U_B}/\hbar$, $U_B$ the barrier height above the dot level and $m^*$ the in-plane heavy-hole mass, such that a fluctuation $\delta U_B$ of the local potential gives $\delta s_\eta/s_\eta=-(\kappa_BL_B/2)\delta U_B/U_B$. For a barrier of a few meV that suppresses the amplitude by a few $e$-folds, $\kappa_BL_B\sim3$, and $\delta U_B$ of the size of the dot-level noise $A_\delta$, this gives $A_s\sim10^{-3}$. The estimate assumes local-potential noise near the barriers comparable to that near the dot; a measurement of the low-frequency noise of $E_0\propto(s_Ls_R)^2$ would fix $A_s$.

\subsection{Dephasing}\label{app:noise-dephasing}

Fluctuations $\delta\xi(t)$ of the knobs $\xi\in\{\phi,s_\mathrm{sym},s_\mathrm{asym},\delta\}$ change the qubit frequency by
\begin{equation}\label{eq:app-dOmq}
    \delta\Omq(t)=\sum_{\xi}\partial_{\xi}\Omq\delta\xi(t) + \frac{1}{2}\sum_{\xi,\xi'}\partial_{\xi}\partial_{\xi'}\Omq\delta\xi(t)\delta\xi'(t),
\end{equation}
with the susceptibility of Eq. (\ref{eq:susceptibility}) and the curvatures
\begin{equation}\label{eq:app-mixed-curvature}
    \partial_{\xi}\partial_{\xi'}\Omq=\w\cdot\partial_{\xi}\partial_{\xi'}\Om+\frac{(\w\times\partial_{\xi}\Om)\cdot(\w\times\partial_{\xi'}\Om)}{\Omq},
\end{equation}
which for $\xi=\xi'$ reduce to Eq. (\ref{eq:noise-curvature}). This holds for noise slow compared with $\Omq$, which the spin follows adiabatically; noise components at $\pm\Omq$ relax the qubit instead (Appendix \ref{app:noise-relaxation}). Since the two barrier gates fluctuate independently with identical spectra, $s_\mathrm{sym}$ and $s_\mathrm{asym}$ are uncorrelated and fluctuate with amplitude $A_s/\sqrt{2}$ each. A superposition accumulates the random phase $\delta\theta(t)=\int_0^tdt'\,\delta\Omq(t')$, whose cumulant expansion to second order reads $\ln\langle e^{i\delta\theta}\rangle=i\langle\delta\theta\rangle-\frac{1}{2}\Var[\delta\theta]+\mathcal{O}(\delta\theta^3)$. The mean, $\langle\delta\theta\rangle=\frac{1}{2}\sum_{\xi}\partial_{\xi}^2\Omq\langle\delta\xi^2\rangle t$, finite for any high-frequency cutoff of the spectrum, only adds a phase: it is a static shift of the qubit frequency, absorbed in the calibration, and the coherence decays as $\exp[-(t/T_\varphi)^2]$ with $(t/T_\varphi)^2=\frac{1}{2}\Var[\delta\theta]$ \cite{quantum_engineer}. For Gaussian knobs of zero mean the odd powers of $\delta\xi$ vanish. Wick's theorem then splits $\langle\delta\theta^2\rangle$ into pairings of the knobs at equal times, which reproduce $\langle\delta\theta\rangle^2$ and cancel in the variance, and pairings at different times, which give
\begin{equation}\label{eq:app-var}
\begin{aligned}
    \Var[\delta\theta] =& 2 \int_0^td\tau\,(t-\tau)\Big[ \sum_{\xi}(\partial_{\xi}\Omq)^2\langle\delta\xi(\tau)\delta\xi(0)\rangle
    \\
    & +\frac{1}{2}\sum_{\xi,\xi'}(\partial_{\xi}\partial_{\xi'}\Omq)^2\langle\delta\xi(\tau)\delta\xi(0)\rangle\langle\delta\xi'(\tau)\delta\xi'(0)\rangle \Big],
\end{aligned}
\end{equation}
with $\tau$ the delay between the two fluctuations. For $S_{\xi}(\omega)=2\pi A_{\xi}^2/|\omega|$ above $\omega_\mathrm{ir}\ll1/t$, both integrals are dominated by the noise slower than $1/t$, and to leading order in the logarithm they are $A_{\xi}^2t^2|\ln\omega_\mathrm{ir}t|$ \cite{PhysRevB.72.134519} and $2A_{\xi}^2A_{\xi'}^2t^2\ln^2\omega_\mathrm{ir}t$. Hence $(t/T_\varphi)^2=(t/T_\varphi^{(1)})^2+(t/T_\varphi^{(2)})^2$, with
\begin{equation}\label{eq:app-Tphi-multi}
\begin{aligned}
    \left(\frac{1}{T_\varphi^{(1)}}\right)^2&=|\ln\omega_\mathrm{ir}t|\sum_{\xi}A_{\xi}^2(\partial_{\xi}\Omq)^2,
    \\
    \left(\frac{1}{T_\varphi^{(2)}}\right)^2&=\ln^2\omega_\mathrm{ir}t\sum_{\xi,\xi'}A_{\xi}^2A_{\xi'}^2(\partial_{\xi}\partial_{\xi'}\Omq)^2,
\end{aligned}
\end{equation}
which for a single knob are the two lines of Eq. (\ref{eq:noise-Tphi}), and which give the dephasing of Fig. \ref{fig:noise}. The two orders add in quadrature, the first dominating away from a sweet spot and the second at it. At first order $\delta\theta$ is Gaussian and this decay is exact; at second order the higher cumulants do not vanish, and the Gaussian form describes the onset of the decay.

For the plunger-noise estimate we retain the $\delta$ dependence of $w$ and $k_1$ in Eq.~(\ref{eq:w-delta}), with $E_0$, $\ESO$, $\gmat_\mathrm{MT}$, the tunneling amplitudes and the regional $g$-matrices fixed at their operating-point values. Of the mixed terms in Eq. (\ref{eq:app-Tphi-multi}), those with the plunger vanish at $\delta=0$, where $\Om$ is even in $\delta$, and those with $s_\mathrm{asym}$ vanish at the working points of Fig. \ref{fig:resonant}. The antisymmetric coordinate acts through the mirror-odd elements $g_{xz}$ and $g_{zx}$, which turn $B_x$ into a Larmor component along $z$ and $B_z$ into one along $x$ (Appendix \ref{appendix:barriers}). For fields in the plane of the hole gas (square and star) or in the mirror plane $b_x=0$ (circle), this component is perpendicular to $\Om$ and to its derivatives with respect to the other knobs. The term between the phase and $s_\mathrm{sym}$ is suppressed by the ratio of noise amplitudes, $A_\phi/A_s\simeq0.03$, hence the second order is set by the diagonal terms of the barriers and the plunger.

\subsection{Relaxation}\label{app:noise-relaxation}

The transverse part of $\frac{\hbar}{2}\delta\xi\partial_{\xi}\Om\cdot\boldsymbol{\sigma}$ couples the two qubit states with the matrix element $\frac{\hbar}{2}|\w\times\partial_{\xi}\Om|\delta\xi$, as the resonant drive of Eq. (\ref{eq:rabi}). To second order in this coupling, Fermi's golden rule gives the rates of decay and excitation, $\frac{1}{4}|\w\times\partial_{\xi}\Om|^2S_{\xi}(\pm\Omq)$, and their sum
\begin{equation}\label{eq:app-T1}
    \frac{1}{T_1} = \frac{1}{4}|\w\times\partial_{\xi}\Om|^2\left[ S_{\xi}(\Omq)+S_{\xi}(-\Omq) \right].
\end{equation}
In a quantum environment at temperature $T$, excitation is weaker than decay, $S_{\xi}(-\Omq)=e^{-\hbar\Omq/k_BT}S_{\xi}(\Omq)$. Their sum, which sets $1/T_1$, is nevertheless twice the symmetrized spectrum, the quantity given by a classical description and by low-frequency measurements of $1/f$ noise \cite{RevModPhys.82.1155}. For a classical $1/f$ noise extrapolated to $\Omq$, $S_{\xi}(\Omq)+S_{\xi}(-\Omq)=4\pi A_{\xi}^2/\Omq$, and with $\nu_{\xi}$ of Eq.~(\ref{eq:susceptibility}), Eq. (\ref{eq:app-T1}) gives Eq. (\ref{eq:noise-T1}). Relaxation multiplies the coherence by $\exp(-t/2T_1)$, and Fig. \ref{fig:noise} combines both decays as $1/T_2^*=1/(2T_1)+1/T_\varphi$ \cite{quantum_engineer}, which underestimates the $1/e$ time of $\exp[-t/2T_1-(t/T_\varphi)^2]$ by at most $20\%$. Where the level repulsion dominates the curvature, $|\partial_{\xi}^2\Omq|\simeq|\w\times\partial_{\xi}\Om|^2/\Omq$, the second line of Eq. (\ref{eq:noise-Tphi}) becomes $1/T_\varphi^{(2)}\simeq A_{\xi}^2|\ln\omega_\mathrm{ir}t||\w\times\partial_{\xi}\Om|^2/\Omq$, and the same transverse response sets both rates: $T_1\simeq(|\ln\omega_\mathrm{ir}t|/\pi)T_\varphi^{(2)}\approx3T_\varphi^{(2)}$ for any knob and working point, such that relaxation adds to $1/T_2^*$ about $1/6$ of the second-order dephasing rate.

The readout resonator couples to the phase as $\lambda(a+a^\dagger)\partial_\phi H_\mathrm{AHSQ}$ (Sec. \ref{sec:cqed}), with the transverse coupling $g_\perp=\pi\lambda\nu_\phi$ of Eq. (\ref{eq:couplings}). For $|\Omq-\OmR|\gg g_\perp,\kappa_0$, the qubit-like state contains a photon with amplitude $g_\perp/(\Omq-\OmR)$, which the resonator loses at the rate $\kappa_0$; this gives the Purcell rate $\kappa_0g_\perp^2/(\Omq-\OmR)^2$ \cite{blais2021circuit}, within the rotating-wave approximation and the Lindblad damping of Appendix \ref{appendix:readout}; it is included in Fig.~\ref{fig:noise}, where the Purcell decay alone gives $T_1>1$~ms for the resonator of Table~\ref{tab:resonator-params}.

\section{Phase sweet spots}\label{app:phase-sweet}
\begin{figure}[t]
    \centering
    \includegraphics[width=\columnwidth]{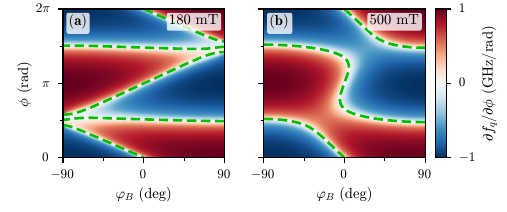}
    \caption{\textbf{Phase susceptibility for in-plane fields.} Longitudinal susceptibility $\partial f_q/\partial\phi$ versus field azimuth $\varphi_B$ and phase $\phi$, for $\theta_B=90^\circ$ and $E_\mathrm{SO}/h=0.5$~GHz, at \textbf{(a)} $B=180$~mT and \textbf{(b)} $B=500$~mT, the fields marked by dashed lines in Fig.~\ref{fig:sweetness}(d); signed logarithmic color scale. Green dashed lines: phase sweet lines $\partial f_q/\partial\phi=0$, four per period in (a), two of which become zero-gap crossings for $\mathbf{B}\parallel y$, and two in (b), except within $5^\circ$ of the $x$ axis. Remaining parameters in Table~\ref{tab:parameters}.}
    \label{fig:phase-maps}
\end{figure}

Here we map the phase susceptibility for in-plane fields (Fig.~\ref{fig:phase-maps}), give the sweet condition of the phase and derive the boundary of Fig.~\ref{fig:sweetness}(d).

For finite $\ESO$, at $\phi=0$, $\partial_\phi f_q=-2E_\mathrm{SO}\,\w\cdot\mathbf{n}/h$: the phase displaces $\Om$ along $\mathbf{n}$ and is sweet only on the plane $b_y=0$. The susceptibility therefore grows from zero at $\mathbf{B}\parallel x$ to its saturation value $\pm2E_\mathrm{SO}/h=\pm1$~GHz/rad as $\Om$ turns toward $\mathbf{n}$, and the sweet lines leave $\phi=0$ and $\pi$ as soon as the field turns away from $x$.

With $\hbar\,\partial_\phi\Om=2\GB\sin\phi-2E_\mathrm{SO}\mathbf{n}\cos\phi$, the sweet condition $\Om\cdot\partial_\phi\Om=0$ becomes
\begin{equation}
\begin{aligned}
\hbar^2\Om\cdot\partial_\phi\Om =&\; 2\sin\phi\,(\mathbf{E}_Z-2\GB\cos\phi)\cdot\GB
    \\
    & - 2E_\mathrm{SO}\cos\phi\,(\mathbf{E}_Z\cdot\mathbf{n}-2E_\mathrm{SO}\sin\phi)
    \\
    & + 4E_\mathrm{SO}\,(\GB\cdot\mathbf{n})\cos2\phi .
\end{aligned}
\label{eq:phase-sweet}
\end{equation}
For $\ESO=0$ only the first line survives, which gives the sweet spots $\sin\phi=0$ and $\cos\phi^\ast=\mathbf{E}_Z\cdot\GB/2|\GB|^2$ of Sec.~\ref{sec:sweetspots}.

For finite $\ESO$, the number of sweet spots follows from the competition between the SO and Zeeman fields. Neglecting the cosine field, Eq.~(\ref{eq:phase-sweet}) reduces to its second line, $-2E_\mathrm{SO}\cos\phi\,(E_Z^\parallel-2E_\mathrm{SO}\sin\phi)$, where $E_Z^\parallel=\mathbf{E}_Z\cdot\mathbf{n}$ and $\mathbf{E}_Z^\perp{}=\EZ-E_Z^\parallel\mathbf{n}$ are the Zeeman components along and across the SO axis. The phase is then sweet at $\phi=\pi/2$ and $3\pi/2$ and where $2E_\mathrm{SO}\sin\phi=E_Z^\parallel$. While $|E_Z^\parallel|<2E_\mathrm{SO}$, the SO field, which sweeps the component of $\hbar\Om$ along $\mathbf{n}$ between $E_Z^\parallel-2E_\mathrm{SO}$ and $E_Z^\parallel+2E_\mathrm{SO}$, cancels it at two phases, where $f_q$ has its minima, $hf_q=|\mathbf{E}_Z^\perp|$; together with the maxima at $\pi/2$ and $3\pi/2$ they make four sweet spots. At $180$~mT this holds for every in-plane direction [Fig.~\ref{fig:phase-maps}(a)], except $y$ itself, where $\mathbf{E}_Z^\perp=0$ and the minima are zero-gap crossings rather than sweet spots. At $|E_Z^\parallel|=2E_\mathrm{SO}$ the two minima merge with the maximum at $\pi/2$ ($E_Z^\parallel>0$) or $3\pi/2$ ($E_Z^\parallel<0$); beyond it the SO field can no longer cancel the Zeeman component, and the dispersion of Fig.~\ref{fig:figSP} keeps one maximum and one minimum [Fig.~\ref{fig:phase-maps}(b)]. For $\mathbf{B}\parallel y$ this happens at $2E_\mathrm{SO}/\mu_B|g_{yy}|=185$~mT.

The product of the cosine and Zeeman fields adds to $f_q^2$ a term that grows as $B^2$. To first order, the component of $\GB$ along $\mathbf{n}$ only shifts the SO term in phase, by $|\GB\cdot\mathbf{n}|/E_\mathrm{SO}$ on the merger line. Measuring $\phi$ from this shift, $h^2f_q^2$ has a second harmonic $-2E_\mathrm{SO}^2\cos2\phi$ from the SO field, with two maxima and two minima, and two first harmonics from the Zeeman field, $-4E_\mathrm{SO}E_Z^\parallel\sin\phi$ and $-4\,\mathbf{E}_Z^\perp\cdot\GB\cos\phi$. To leading order in $|\GB|/E_\mathrm{SO}$, the four sweet spots survive while the two first-harmonic coefficients approximately lie inside the astroid condition
\begin{equation}
    \left(\frac{|E_Z^\parallel|}{2E_\mathrm{SO}}\right)^{2/3}+\left(\frac{|\mathbf{E}_Z^\perp\cdot\GB|}{2E_\mathrm{SO}^2}\right)^{2/3}<1 ,
    \label{eq:four-sweet}
\end{equation}
and the second term takes over near $\mathbf{B}\parallel x$, where $E_Z^\parallel$ vanishes. The boundary of Fig.~\ref{fig:sweetness}(d), which counts the phase sweet spots versus field azimuth and magnitude, is approximately given by the equality in Eq.~\eqref{eq:four-sweet}. The lowest field at which this occurs is $183$~mT, near $|\varphi_B|=80^\circ$, just below its value along $y$, where the second term vanishes, and it grows toward $x$. In the full model, at $500$~mT only two sweet spots remain, except within $5^\circ$ of $x$ [Fig.~\ref{fig:phase-maps}(b)]; along $x$, where the exact condition is $\mathbf{E}_Z\cdot\GB<2(E_\mathrm{SO}^2-|\GB|^2)$, the pair survives up to $0.70$~T.

\section{Antisymmetric barrier driving}\label{app:asym}
\begin{figure}[t]
    \centering
    \includegraphics[width=\columnwidth]{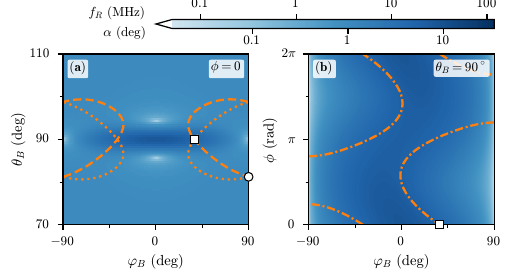}
    \caption{\textbf{Antisymmetric barrier driving at $f_q=2$ GHz.} Rabi frequency $f_R$ for the reference pulse $\delta s_\mathrm{asym}=0.05$ (upper scale) and linear estimate of the hop angle $\alpha$ for the jump $\Delta s_\mathrm{asym}=0.25$ [lower scale, Eq.~(\ref{eq:hop-linear})], as in Fig.~\ref{fig:resonant}: \textbf{(a)} versus field direction at $\phi=0$ and \textbf{(b)} versus azimuth and phase for in-plane fields, with $E_\mathrm{SO}/h=0.5$~GHz. Barrier sweet lines and working points as in Fig.~\ref{fig:resonant}; remaining parameters in Table~\ref{tab:parameters}.}
    \label{fig:asym}
\end{figure}

The antisymmetric barrier coordinate $s_\mathrm{asym}=(s_L-s_R)/2$ changes neither $E_\mathrm{SO}$ nor $\GB$ at first order about $s_\mathrm{asym}=0$ and acts on the spin only through the Zeeman term,
\begin{equation}
    \hbar\,\partial_{s_\mathrm{asym}}\Om=\partial_{s_\mathrm{asym}}\mathbf{E}_Z.
    \label{eq:asym-drive}
\end{equation}
 Figure~\ref{fig:asym} maps its resonant drive and, through Eq.~(\ref{eq:hop-linear}), its small hops, with the conventions of Fig.~\ref{fig:resonant}. The antisymmetric drive relies on mirror-odd elements of the $g$-matrices. For superconductivity induced by proximity mainly along  $x$ in the frame of Fig.~\ref{fig:fig1}, the proximitized lead 2DHGs acquire $g$-matrix components $g_{zx}$ and $g_{xz}$ depending on the direction of the coupling~\cite{babkin2024superconducting}. Spin-orbit coupling may also introduce rotations in the $g$-matrices about the axis $\mathbf{n}$. A quantitative estimation goes beyond our qualitative perturbative theory. To illustrate these mechanisms, we use $g^{L,R}_{\mathrm{SC},zx}=\mp0.4$ and $g^{L,R}_{\mathrm{SC},xz}=\mp1.9$, an effective spin rotation of $30^\circ$ across each barrier (Appendix~\ref{appendix:barriers}). These elements cancel for a symmetric change of the barriers and add for an antisymmetric one, which turns $B_x$ into a Larmor component along $z$ and $B_z$ into one along $x$: $\hbar\,\partial_{s_\mathrm{asym}}\Om=2(1-w)\mu_B(g_{zx}B_x\mathbf{e}_z+g_{xz}B_z\mathbf{e}_x)/s_\mathrm{sym}$, with $w$ the spin weight of the doublet on the dot. The mechanism is analogous to the Rashba-mediated driving of hole spin qubits in planar Ge, where an electric field modulates off-diagonal elements of the $g$-matrix that turn an in-plane field into an out-of-plane Larmor component~\cite{bosco2021hole,AbadilloPRL2023,rodriguez2023linear}. For in-plane fields $\Om$ lies in the plane and the drive points along $z$: the plane $\theta_B=90^\circ$ is at once the maximum of the antisymmetric drive and its sweet plane, with $f_R\simeq40~\mathrm{MHz/T}\times|B_x|$. In the mirror plane $b_x=0$, instead, $\Om$ has no $x$ component and the drive, now along $x$ through $g_{xz}$, is again transverse: this plane is also sweet to $s_\mathrm{asym}$, with $f_R\simeq190~\mathrm{MHz/T}\times|B_z|$, $3.5$~MHz at the circle. Since the tunneling harmonics do not respond to $s_\mathrm{asym}$ at first order, the modulation in Fig.~\ref{fig:asym}(b) only follows $|B_x|$, with the field magnitude set by $f_q=2$~GHz. At the square, sweet to both barriers, the antisymmetric drive is $16$~MHz. For the reference pulse at $2$~GHz the antisymmetric drive reaches $f_R/f_q\simeq1.4\%$, against $4\%$ for the symmetric one at $\phi=0$, and the star is driven at $20$~MHz.

At $\phi=0$, with $s_\mathrm{sym}=1$, an antisymmetric swing between $s_\mathrm{asym}=-0.3$ and $+0.3$ gives Larmor components along $z$ (from $B_x$) and along $x$ (from $B_z$) of opposite sign at the two ends. For $\mathbf{B}\parallel x$ the two Larmor vectors are mirror images of each other, each tilted out of the plane by $g_{zx}$ relative to the in-plane response, and $\alpha=2\arctan|\Omega_z/\Omega_x|=20^\circ$ is the maximum over field directions, which lies in the plane and grows with the assumed $|g_{zx}|$, linearly for small angles. At $b_x=0$, where the knob is sweet (Sec.~\ref{sec:sweetspots}), $g_{xz}$ still tilts the two Larmor vectors out of the mirror plane in opposite senses, and the hop is $2.5^\circ$ over most of the mirror plane ($2.4^\circ$ at the circle), falling to zero only within a few degrees of $\mathbf{B}\parallel y$. At the $20^\circ$ maximum for $\mathbf{B}\parallel x$ the flip takes five visits at any field, with $f_{\pi,h}=190$~MHz ($t_\pi=5.3$~ns) at $B^\ast$. Small jumps follow the lower scale of Fig.~\ref{fig:asym}, at most $8^\circ$ for $\Delta s_\mathrm{asym}=0.25$.

\section{Readout and spectroscopy}\label{appendix:readout}

This Appendix gives the transmission of the readout resonator used in Sec. \ref{sec:cqed}. We first recall the second-order shifts of the resonator and of the circuit levels and evaluate them for the AHSQ, then obtain the single- and two-tone transmission from a master equation of the circuit and the resonator, and finally derive the interaction between two qubits that share the resonator.

\subsection{Resonator and level shifts}\label{app:resonator-shift}

Consider a circuit with Hamiltonian $H_0(\phi)$, eigenvalues $\varepsilon_i$ and eigenstates $\ket{\psi_i}$. We write matrix elements of circuit operators as $X_{ij}=\bra{\psi_i}X\ket{\psi_j}$, and define $\varepsilon_{ij}\equiv\varepsilon_i-\varepsilon_j$ and $\Omega_{ij}\equiv\varepsilon_{ij}/\hbar$; the indices $i,j,k$ label circuit states. The circuit couples to the resonator, $H_\mathrm{res}=\hbar\OmR a^\dagger a$, through the phase fluctuations that the resonator induces across the junction, $\phi\to\phi+\delta\phi$, where $\phi$ is the phase set by the external flux and $\delta\phi=\lambda(a+a^\dagger)$, with $\lambda\ll1$ the amplitude of the zero-point phase fluctuations (Sec. \ref{sec:cqed}). Expanding $H_0(\phi+\delta\phi)$ to second order in $\delta\phi$ gives the circuit-resonator coupling
\begin{equation}\label{eq:CR-coupling-H}
\begin{aligned}
    H_\mathrm{CR} &= \lambda(a+a^\dagger)H_0' + \frac{\lambda^2}{2}(a + a^\dagger)^2H_0'' + \mathcal{O}(\lambda^3),
\end{aligned}
\end{equation}
where the primes denote derivatives with respect to the phase, at the external phase $\phi$. To order $\lambda^2$, the terms $a^2$ and $(a^\dagger)^2$ of the second term, which change the photon number by two, do not shift the levels, and it reduces to $\lambda^2H_0''(a^\dagger a+\frac{1}{2})$. In second-order perturbation theory in $H_\mathrm{CR}$, valid away from resonance, $\lambda|(H_0')_{ji}|\ll|\varepsilon_{ji}\pm\hbar\OmR|$, the state $\ket{\psi_i}$ with $n$ photons is shifted by $\hbar\delta\OmRi n+\delta\varepsilon_i$: both the resonator frequency and the circuit level shift, by amounts conditioned on the circuit state \cite{park2020adiabatic,metzger2021circuit},
\begin{align}
    &\begin{aligned}
    \delta\OmRi = \frac{\lambda^2}{\hbar}&(H_0'')_{ii} - \frac{\lambda^2}{\hbar^2}\sum_{j\neq i}|(H_0')_{ji}|^2
    \\
    &\times\left( \frac{1}{\Omega_{ji}-\OmR} + \frac{1}{\Omega_{ji}+\OmR} \right), 
    \end{aligned}
    \label{eq:resonator-shift}
    \\
    &\delta \varepsilon_i = \frac{\lambda^2}{2}(H_0'')_{ii} - \lambda^2\frac{(H_0')_{ii}^2}{\hbar\OmR} - \lambda^2\sum_{j\neq i}\frac{|(H_0')_{ji}|^2}{\varepsilon_{ji}+\hbar\OmR}. \label{eq:circuit-shift}
\end{align}
The three terms of $\delta\varepsilon_i$ correspond to: (i) the zero-point diamagnetic term, (ii) the displacement of the resonator without a transition, and (iii) the virtual emission of a photon while the circuit jumps to $\ket{\psi_j}$. In the adiabatic limit, $\OmR\ll|\Omega_{ji}|$, the bracket of Eq. (\ref{eq:resonator-shift}) tends to $2/\Omega_{ji}$ and, with the Hellmann-Feynman identity $(H_0'')_{ii}=\varepsilon_i''+2\sum_{j\neq i}|(H_0')_{ji}|^2/\varepsilon_{ji}$, the resonator shift reduces to $\delta\OmRi=\lambda^2\varepsilon_i''/\hbar$: it is proportional to the curvature of the circuit level, i.e. to the inverse of its effective inductance. When $\OmR$ lies close to some $\Omega_{ji}$, instead, the resonant term dominates the resonator shift, which then comes from the virtual exchange of photons of the dispersive (Jaynes-Cummings) regime \cite{park2020adiabatic,blais2021circuit}. Equivalently, the resonator probes the current susceptibility of the circuit at its frequency, whose Josephson, diagonal and non-diagonal parts follow from a relaxation-time master equation \cite{PhysRevB.38.9581,PhysRevB.97.041415}; with frozen populations and no relaxation, the response conditioned on $\ket{\psi_i}$ gives Eq. (\ref{eq:resonator-shift}).

\subsection{Mean and separation of the resonator frequencies}\label{app:line-separation}

For the AHSQ, the circuit states are the two qubit states, $i,j\in\{0,1\}$, with the levels $\tilde{\varepsilon}_i=\varepsilon_i+\delta\varepsilon_i$ and resonator frequencies $\tilde{\Omega}_i=\OmR+\delta\OmRi$ of Eq. (\ref{eq:H-eff}), and each shift contains a single virtual transition, to the other state. Since $\Omega_{10}=-\Omega_{01}=\Omq$ and $|(H_0')_{01}|=|(H_0')_{10}|$, the virtual terms of the two states have equal magnitudes and opposite signs: they push the two resonator frequencies apart, but cancel in their mean, $\bar{\Omega}=(\tilde{\Omega}_0+\tilde{\Omega}_1)/2$, which contains only the diagonal terms,
\begin{equation}\label{eq:line-mean-appendix}
    \bar{\Omega}-\OmR=\frac{\lambda^2}{2\hbar}\Tr H_0''=-\frac{\lambda^2}{\hbar}(E_0\cos\phi-\GO\sin\phi),
\end{equation}
where the trace runs over the two qubit states. The second equality uses that the spin-dependent part of $H_\mathrm{AHSQ}$, $\frac{\hbar}{2}\Om\cdot\boldsymbol{\sigma}$, and hence that of its second derivative, is traceless. The mean thus follows the spin-independent curvature of the doublet, for any $\GB$ and $\ESO$, and the spin enters only the separation of the two resonator frequencies, ${\tilde{\Omega}}_1-{\tilde{\Omega}}_0$. To evaluate it, we note that the phase derivatives of the spin-dependent part of $H_\mathrm{AHSQ}$ are $\frac{\hbar}{2}\partial_\phi\Om\cdot\boldsymbol{\sigma}$ and $\frac{\hbar}{2}\partial_\phi^2\Om\cdot\boldsymbol{\sigma}$, with $\hbar\partial_\phi\Om=2\GB\sin\phi-2\ESO\mathbf{n}\cos\phi$ and $\hbar\partial_\phi^2\Om=2\GB\cos\phi+2\ESO\mathbf{n}\sin\phi$ from Eq. (\ref{eq:larmor}). In the qubit states, the diagonal elements of a term $\mathbf{v}\cdot\boldsymbol{\sigma}$ are $\pm\w\cdot\mathbf{v}$, its component along the quantization axis, and the modulus of its off-diagonal element is $|\mathbf{v}\times\w|$, its component transverse to it. The matrix element of the first derivative between the two qubit states, $(H_0')_{10}=\bra{1}\partial_\phi H_\mathrm{AHSQ}\ket{0}$, is therefore
\begin{equation}\label{eq:matrix-element}
    |(H_0')_{10}|=|(\GB\sin\phi-\ESO\mathbf{n}\cos\phi)\times\w|,
\end{equation}
and Eq. (\ref{eq:resonator-shift}) then gives Eq. (\ref{eq:line-separation}) of the main text. The first term is the longitudinal part of the second derivative. The second is quadratic in the transverse part of the first derivative, Eq. (\ref{eq:matrix-element}), which enters through two processes: the level repulsion between the two qubit states, which is part of the curvature of the levels, and the virtual transitions.

Without SO spin-splitting, this transverse part, $|\GB\times\w||\sin\phi|$, is proportional to $\GB$, and the second term is therefore quadratic in $\GB$. 
To first order in $\GB$, only the first term remains, with $\w\simeq\ez$. For $\GO=0$, this separation and the mean of Eq. (\ref{eq:line-mean-appendix}) share the factor $\frac{\lambda^2}{\hbar}\cos\phi$, and their ratio gives Eq. (\ref{eq:split-1tone}) of the main text, independently of $\phi$ and $\OmR$. The second term displaces the crossings of the two resonator frequencies from $\phi=\pi/2$ and $3\pi/2$, by $|\delta\phi|\simeq2|\EZ||\ez\times\GB|^2/\{|\ez\cdot\GB||(\hbar\OmR)^2-|\EZ|^2|\}$, which is linear in $\GB$ but small unless $\GB$ is nearly perpendicular to $\EZ$ or $\OmR$ is close to $2\pi f_q$. For finite $\ESO$, instead, the second term of Eq. (\ref{eq:line-separation}) is finite already for $\GB=0$ and depends on $\OmR$, and the separation has no such simple form.

Equations (\ref{eq:line-mean-appendix}) and (\ref{eq:line-separation}) hold to second order in $\lambda$ and assume that the resonator couples to the qubit doublet alone, without virtual transitions to other states. A spin-independent phase dependence of the rest of the circuit, such as additional transport channels in parallel with the dot or another junction in the loop, adds the same curvature to both qubit states: it shifts the mean of the resonator frequencies, which then no longer gives $E_0$ alone, but not their separation.

\subsection{Single-tone spectroscopy}\label{app:single-tone-spectroscopy}

In single-tone spectroscopy, a weak probe tone at frequency $\omega_p$ is sent along a feedline coupled to the resonator, and its transmission $S_{21}(\omega_p)$ is measured. By input-output theory, $S_{21}$ is fixed by the steady-state amplitude $\langle a\rangle$ of the resonator field driven by the probe \cite{blais2021circuit}.

Second-order perturbation theory is equivalent to a Schrieffer-Wolff transformation that eliminates the linear coupling $\lambda(a+a^\dagger)H_0'$, connecting $\ket{\psi_i,n}$ to $\ket{\psi_j,n\pm 1}$ for every $j$. What remains is diagonal in $\ket{\psi_i,n}$, with the eigenvalues $\tilde{\varepsilon}_i + \hbar{\tilde{\Omega}}_i\,n$ of Sec. \ref{app:resonator-shift},
\begin{equation} \label{eq:full-Hamiltonian-circuit-resonator-projected}
    \tilde{H} = \sum_i\left(\tilde{\varepsilon}_i + \hbar\tilde{\Omega}_i a^\dagger a\right)P_i,
\end{equation}
where $P_i=\ket{\psi_i}\bra{\psi_i}\otimes\mathbb{I}_\mathrm{res}$ projects onto the whole ladder $\{\ket{\psi_i,n}\}_n$ of the circuit state $\ket{\psi_i}$.
In equilibrium the circuit occupies $\ket{\psi_i}$ with the Boltzmann probability $p_i=e^{-\varepsilon_i/k_BT}/Z$, where $Z$ sums over the many-body states of one fermion parity, conserved during the measurement. We write $\rho_\mathrm{eq}=\sum_i p_i\ket{\psi_i}\bra{\psi_i}$ for the corresponding equilibrium state of the circuit.

A coherent probe of amplitude $b_\mathrm{in}e^{-i\omega_pt}$, incident on the feedline, enters as the drive $H_p(t) = -i\hbar\sqrt{{\kappa_\mathrm{ext}/2}}(b_\mathrm{in}e^{-i\omega_pt}a^\dagger - b_\mathrm{in}^*e^{i\omega_pt}a)$ \cite{blais2021circuit}, where $\kappa_\mathrm{ext}$ is the decay rate of the resonator into the feedline. The joint master equation is
\begin{equation} \label{eq:master-equation-circuit-resonator}
\begin{aligned}
    \dot{\rho} = -\frac{i}{\hbar}[\tilde{H}+H_p,\rho] + \kappa_0\left( a\rho a^\dagger - \frac{1}{2}\{a^\dagger a,\rho\} \right) + \mathcal{D}_\gamma[\rho].
\end{aligned}
\end{equation}
The first dissipator is a Lindblad damping of the mode that neglects thermal photons, with $\kappa_0\geq\kappa_\mathrm{ext}$ the total decay rate of the resonator through its feedline and internal losses. The second describes the relaxation of the circuit toward equilibrium \cite{PhysRevB.38.9581},
\begin{equation}\label{eq:qubit-dissipator}
    \mathcal{D}_\gamma[\rho] = -\gamma(\rho - \rho_\mathrm{eq}\otimes\Tr_C\rho),
\end{equation}
where the tensor $\gamma$ acts element by element on the circuit indices, and $\rho_{ij}=\bra{\psi_i}\rho\ket{\psi_j}$ are operators on the Fock space. Its off-diagonal elements $\gamma_{i\neq j}$ damp coherences and, away from resonance, do not enter the single-tone response. Its diagonal elements relax the populations. Conservation of the trace, $\Tr\mathcal{D}_\gamma[\rho]=-\sum_k\left(\gamma_{kk}-\sum_ip_i\gamma_{ii}\right)\Tr_\mathrm{res}\rho_{kk}=0$ for every $\rho$, imposes a common rate on every circuit state, $\gamma_{ii}=\gamma_0$, and the diagonal blocks are $(\mathcal{D}_\gamma[\rho])_{ii}=-\sum_k\Lambda_{ik}\rho_{kk}$, with $\Lambda_{ik}=\gamma_0(\delta_{ik}-p_i)$ the population relaxation matrix of the circuit. Since every $P_i$ commutes with both $\tilde{H}$ and $H_p$, the probe does not change the circuit populations, which remain $p_i$. The transmitted field follows from the input-output relation $\langle b_\mathrm{out}\rangle = b_\mathrm{in}e^{-i\omega_pt} + \sqrt{{\kappa_\mathrm{ext}/2}}\langle a\rangle$ \cite{janik2024strong}.

The field splits into the contributions of the circuit states, through the conditional amplitudes $\langle a_i\rangle = \Tr_\mathrm{res}[a\rho_{ii}]$, with $\langle a\rangle = \sum_i \langle a_i\rangle$. Taking $\Tr_\mathrm{res}[a\cdot]$ of the $ii$ block of Eq. (\ref{eq:master-equation-circuit-resonator}) yields
\begin{equation} \label{eq:a-EOM}
\begin{aligned}
    \frac{d}{dt}\langle a_i\rangle =& \sum_j K_{ij} \langle a_j\rangle - \sqrt{\frac{\kappa_\mathrm{ext}}{2}}b_\mathrm{in}e^{-i\omega_pt}p_i ,
    \\
    K_{ij} =& \left( -i{\tilde{\Omega}}_i - \frac{\kappa_0}{2}\right)\delta_{ij} - \Lambda_{ij}.
\end{aligned}
\end{equation}
Each amplitude evolves as a resonator of frequency $\tilde{\Omega}_i$, driven in proportion to the population of its state, and the relaxation of the circuit, through $\boldsymbol{\Lambda}$, is the only term that couples them, as for the cavity field in the dispersive readout of a qubit \cite{PhysRevA.80.043840}. In the steady state, $\langle a_i\rangle\propto e^{-i\omega_pt}$, and the transmission is
\begin{equation}\label{eq:S21-G}
    S_{21}(\omega_p) = \frac{\langle b_\mathrm{out}\rangle}{b_\mathrm{in}e^{-i\omega_pt}} = 1 - \frac{i\kappa_\mathrm{ext}}{2}G(\omega_p),
\end{equation}
with the response function of the field
\begin{equation}\label{eq:full-G-function}
    G(\omega) = \boldsymbol{1}^T(\omega\mathbb{I}-i\mathbf{K})^{-1}\mathbf{p}.
\end{equation}
For a bare resonator, $G=(\omega_p-\OmR+i\kappa_0/2)^{-1}$; the circuit replaces this single Lorentzian by Eq. (\ref{eq:full-G-function}). Its imaginary part sets the depth of the transmission dip, $1-\Re S_{21}=-\kappa_\mathrm{ext}\Im G/2$, and its real part the phase, $\Im S_{21}=-\kappa_\mathrm{ext}\Re G/2$. At fixed $\kappa_0$, the coupling $\kappa_\mathrm{ext}$ sets the depth of the dips of $|S_{21}|$ in Figs. \ref{fig:figMW}(a, b), while the positions and widths of the lines do not depend on it.

The inverse of $\Delta{\tilde{\Omega}}_{ij}=|{\tilde{\Omega}}_j -{\tilde{\Omega}}_i|$ is the time the field needs to tell the states $i$ and $j$ apart. When the circuit relaxes slowly, $\gamma_0\ll\Delta{\tilde{\Omega}}_{ij}$, the off-diagonal elements of $\boldsymbol{\Lambda}$, which in the frame of each line rotate at $\tilde{\Omega}_i-\tilde{\Omega}_k$, average out (secular approximation). The channels decouple, and
\begin{equation}\label{eq:G-resolved}
    G(\omega)=\sum_i\frac{p_i}{\omega-{\tilde{\Omega}}_i + \frac{i\kappa_0}{2} + i\Lambda_{ii}},
\end{equation}
that is, one Lorentzian per circuit state: each resonator frequency $\tilde{\Omega}_i$ of Sec. \ref{app:line-separation} appears as a line of the transmission, with weight $p_i$ and full width $\kappa_0+2\Lambda_{ii}$. The lines are resolved if, in addition, $\Delta{\tilde{\Omega}}_{ij}$ exceeds their widths. In the transmission, Eq. (\ref{eq:S21-G}), each resolved line is a dip of depth $\kappa_\mathrm{ext}p_i/(\kappa_0+2\Lambda_{ii})$, and at finite temperature the dip of the ground state is the deepest. Outside this limit, $\gamma_0\gtrsim\Delta{\tilde{\Omega}}_{ij}$, relaxation mixes the channels, and the full expression (\ref{eq:full-G-function}) must be used.

When the qubit is close to resonance with the resonator, $|\Omq-\OmR|\lesssim g_\perp$, perturbation theory in $H_\mathrm{CR}$ fails and Eq. (\ref{eq:full-Hamiltonian-circuit-resonator-projected}) does not hold. Figures \ref{fig:spinphoton}(b, c) are computed instead from $H=H_\mathrm{AHSQ}(\phi+\delta\phi)+\hbar\OmR a^\dagger a$, keeping the full phase dependence of $H_\mathrm{AHSQ}$, that is, all orders in $\lambda$, in a truncated photon basis. With the junction and the resonator in the ground state $\ket{\Psi_0}$ of $H$, that is, at $T=0$, and with the energies measured from that of $\ket{\Psi_0}$, the response function of the field is
\begin{equation}\label{eq:G-resonance}
    \begin{aligned}
        G(\omega) &= \hbar\bra{\Psi_0}a(\hbar\omega-H_\mathrm{nh})^{-1}a^\dagger\ket{\Psi_0},
        \\
        H_\mathrm{nh} &= H - \frac{i\hbar\kappa_0}{2}a^\dagger a - i\hbar\gamma_{01}P_1,
    \end{aligned}
\end{equation}
up to a negligible term from photons contained in $\ket{\Psi_0}$, where $P_1$, as in Eq. (\ref{eq:full-Hamiltonian-circuit-resonator-projected}), projects on the excited qubit state. The non-Hermitian terms damp the photon amplitude at the rate $\kappa_0/2$ and the excited qubit state at $\gamma_{01}$, as the dissipators of Eq. (\ref{eq:master-equation-circuit-resonator}) damp $\langle a \rangle$ and the qubit coherence; for a bare resonator, Eq. (\ref{eq:G-resonance}) reduces to $(\omega-\OmR+i\kappa_0/2)^{-1}$. Each dressed state with one excitation gives a pole of $G$, with a width set by its photon and qubit content: at resonance, the two branches of the vacuum Rabi splitting are half a photon and half a qubit.

\subsection{Two-tone spectroscopy}\label{app:two-tone-spectroscopy}

Two-tone spectroscopy reads the circuit transitions themselves: a second tone drives the circuit while the resonator is probed as before. When the drive is resonant with a transition, it transfers population between the two states it connects, and the response of the resonator at the probe frequency changes. For a weak drive, we instead eliminate the coherences between circuit states, which restores a closed equation for the diagonal blocks, of the form of Sec. \ref{app:single-tone-spectroscopy} but with an additional rate matrix.

We describe the second tone as a classical modulation of the phase, $\phi\to\phi+\phi_d\cos\omega_dt$; to first order in its amplitude $\phi_d$, it adds to Eq. (\ref{eq:full-Hamiltonian-circuit-resonator-projected}) the term
\begin{equation}
\begin{aligned}
    &H_d(t) = \cos\omega_dt\sum_{i\neq j}V_{ij}\ket{\psi_i}\bra{\psi_j}, \quad V=\phi_dH_0'.
\end{aligned}
\end{equation}
Strictly, $V$ should be transformed with the same Schrieffer-Wolff unitary as the rest of the Hamiltonian. That adds terms of order $\lambda\phi_d$ that involve the resonator, which we neglect. The diagonal elements $V_{ii}$ only modulate the energies at $\omega_d$ and average out, and we drop them.

Unlike $\tilde{H}$ and $H_p$, the drive is not diagonal in the circuit index: it couples the diagonal blocks to the coherence blocks $\rho_{ij}$, through $\dot{\rho}_{ii} = (\dot{\rho}_{ii})_0 - (i/\hbar)\cos\omega_dt\sum_{j\neq i}(V_{ij}\rho_{ji} - \rho_{ij}V_{ji})$, with $(\dot{\rho}_{ii})_0$ the right-hand side without drive. The coherence blocks can be eliminated when they decay much faster than the diagonal blocks evolve. In the frame rotating at the probe frequency, the resonator terms evolve at rates set by the detunings of the probe from the two lines, by $\kappa_0$ and by the weak probe, and the populations evolve at rates set by $\gamma_0$ and by the drive. All these rates are negligible against $\gamma_{ij}$ when $\gamma_{ij}\gg|{\tilde{\Omega}}_i-\omega_p|, |{\tilde{\Omega}}_j-\omega_p|,\kappa_0,|V_{ij}|/\hbar$. Together with the state-resolved limit, the relevant rates are then ordered as $\gamma_0\ll\Delta{\tilde{\Omega}}_{ij}\ll\gamma_{ij}$, and, to lowest order in $V$, the coherence obeys
\begin{equation}\label{eq:coherence-reduced}
    \dot{\rho}_{ij} = -\left(\frac{i}{\hbar}\tilde{\varepsilon}_{ij}+\gamma_{ij}\right)\rho_{ij} - \frac{i}{\hbar}V_{ij}\cos\omega_dt(\rho_{jj}-\rho_{ii}),
\end{equation}
the equation of a damped oscillator of frequency $\tilde{\varepsilon}_{ij}/\hbar$ driven at $\omega_d$. Once its transient has decayed, at rate $\gamma_{ij}$, the coherence follows the drive,
\begin{equation}
    \rho_{ij}(t)\simeq -\frac{V_{ij}}{2}(\rho_{jj}-\rho_{ii}) \sum_\pm\frac{e^{\pm i\omega_dt}}{\tilde{\varepsilon}_{ij}\pm\hbar\omega_d-i\hbar\gamma_{ij}}.
\end{equation}
Inserting it and its adjoint into the equation for $\dot{\rho}_{ii}$, and averaging the terms $e^{\pm 2i\omega_dt}$ over a period of the drive (rotating-wave approximation), gives
\begin{equation}\label{eq:master-equation-two-tone-closed}
\begin{aligned}
    \dot{\rho}_{ii} &= (\dot{\rho}_{ii})_0 +\sum_{j\neq i}W_{ij}(\rho_{jj}-\rho_{ii}),
    \\
    W_{ij} &= \frac{|V_{ij}|^2\gamma_{ij}}{2}\sum_\pm \frac{1}{(\hbar\omega_d\pm\tilde{\varepsilon}_{ij})^2+\hbar^2\gamma_{ij}^2}.
\end{aligned}
\end{equation}
The drive is thus resonant with the renormalized transition energies, $\tilde{\varepsilon}_{ij}=\varepsilon_{ij}+\delta\varepsilon_i-\delta\varepsilon_j$, with a strength set by $|V_{ij}|^2=\phi_d^2|(H_0')_{ij}|^2$. The drive term has the same form as the relaxation term, and the driven problem is the undriven one with $\boldsymbol{\Lambda}\to\boldsymbol{\Lambda}+\boldsymbol{\mathcal{W}}$, where $\mathcal{W}_{ii}=\sum_{j\neq i}W_{ij}$ and $\mathcal{W}_{ik}=-W_{ik}$ for $k\neq i$. 

The driven populations, $p_i^d=\Tr_\mathrm{res}\rho_{ii}$, obey $\dot{p}_i^d=-\gamma_0(p_i^d-p_i)+\sum_{j\neq i}W_{ij}(p_j^d-p_i^d)$. For $\omega_d$ close to the frequency $\tilde{\varepsilon}_{ij}/\hbar>0$ of a particular transition $\ket{\psi_j}\to\ket{\psi_i}$ and far from all the others, only the resonant term of $W_{ij}$ matters, $W_{ij}\simeq(\Omega_d^2/2)\gamma_{ij}/(\delta_d^2+\gamma_{ij}^2)$, with $\Omega_d=|V_{ij}|/\hbar$ and $\delta_d=\omega_d-\tilde{\varepsilon}_{ij}/\hbar$. In the stationary state ($\dot{p}^d_i=\dot{p}^d_j=0$), the state $\ket{\psi_j}$ loses to $\ket{\psi_i}$ the population
\begin{equation}\label{eq:delta-p}
    \delta p \equiv p_j-p_j^d=\frac{\Delta p}{2}\frac{s}{1+s}, \quad s=\frac{2W_{ij}}{\gamma_0},
\end{equation}
with $\Delta p=p_j-p_i$ the thermal population difference and $s$ the saturation parameter: relaxation restores the population difference at rate $\gamma_0$, and the drive erases it at rate $2W_{ij}$.

\subsubsection{Transmission and two-tone signal}\label{app:two-tone-transmission}

Taking $\Tr_\mathrm{res}[a\cdot]$ of Eq. (\ref{eq:master-equation-two-tone-closed}) gives Eq. (\ref{eq:a-EOM}) with $\boldsymbol{\Lambda}+\boldsymbol{\mathcal{W}}$ in place of $\boldsymbol{\Lambda}$, and with the driven populations $p_i^d$ instead of $p_i$ in the source term. The transmission of the driven circuit is then Eq. (\ref{eq:S21-G}), with $G$ replaced by
\begin{equation}\label{eq:G-driven}
    G_d(\omega) = \mathbf{1}^T(\omega\mathbb{I}-i\mathbf{K}_d)^{-1}\mathbf{p}^d, \quad \mathbf{K}_d=\mathbf{K}-\boldsymbol{\mathcal{W}}.
\end{equation}
The drive does not shift the resonator frequencies ${\tilde{\Omega}}_i$. It enters $G_d$ only through the populations $p^d_i$, which set the weights of the lines, and through $\boldsymbol{\mathcal{W}}$, which broadens the lines of the driven states and couples them. The two-tone signal is the change of the transmission at the probe frequency, $\delta S_{21}=S_{21,d}-S_{21,0} = -(i\kappa_\mathrm{ext}/2)(G_d-G_0)$, recorded as a function of the drive frequency. Figure \ref{fig:figMW}(c) shows the change of its phase, $\Delta\arg S_{21}=\arg(S_{21,d}/S_{21,0})$, computed with $\gamma_{01}=1/T_2^*$ and the parameters of Table \ref{tab:resonator-params}.

\subsubsection{Signal in the state-resolved limit}\label{app:two-tone-resolved}

In the state-resolved limit, which now also requires $W_{ij}\ll\Delta{\tilde{\Omega}}_{ij}$ (since, near a single resonance, $W_{ij}\leq |V_{ij}|^2/(2\hbar^2\gamma_{ij})$, this holds for any drive with $|V_{ij}|/\hbar\lesssim\Delta{\tilde{\Omega}}_{ij}$), $G_d$ is again a sum of Lorentzians, Eq. (\ref{eq:G-resolved}), with weights $p^d_i$. Neglecting the drive broadening $\mathcal{W}_{ii}$, the drive only changes the weights of the two driven lines, which exchange the population $\delta p$. With $\Lambda_{kk}\leq\gamma_0\ll\kappa_0$,
\begin{equation}\label{eq:delta-G}
    G_d-G_0 = \delta p(g_i-g_j), \quad g_k=\frac{1}{\omega_p-{\tilde{\Omega}}_k+i\kappa_0/2},
\end{equation}
the difference of the Lorentzians of the two driven lines at the probe frequency. As a function of the drive frequency, the change of the transmission therefore follows $\delta p$, Eq. (\ref{eq:delta-p}),
\begin{equation}\label{eq:two-tone-lorentzian}
    \delta p = \frac{\Delta p}{2}\frac{\Omega_d^2\gamma_{ij}/\gamma_0}{(\omega_d-\tilde{\varepsilon}_{ij}/\hbar)^2+\Gamma^2},
\end{equation}
with $\Gamma^2=\gamma_{ij}^2+\Omega_d^2\gamma_{ij}/\gamma_0$, a power-broadened Lorentzian centered on the renormalized transition frequency, whatever the probe frequency. The transition is visible only if the drive couples the two states, $\Omega_d^2\propto|V_{ij}|^2$, and if the two lines are separated: since $g_i-g_j=({\tilde{\Omega}}_i-{\tilde{\Omega}}_j)g_ig_j$, the signal is proportional to the separation of the two lines and changes sign where they cross, for any probe frequency. These are the two conditions that leave holes in the two-tone lines of Sec. \ref{sec:spectroscopy}. For the probe of Fig. \ref{fig:figMW}(c), at the midpoint of the two lines, $\Im g_i=\Im g_j$: the drive changes only the imaginary part of $S_{21}$, and the change of its phase has the sign of ${\tilde{\Omega}}_i-{\tilde{\Omega}}_j$, since $\Re S_{21,0}\geq0$.

\begin{table}[h]
    \begin{ruledtabular}
        \begin{tabular}{ll}
            $L$ & $62.3$ nH \\
            $C$ & $15.1$ fF \\
            $\OmR/2\pi$ & $5.189$ GHz \\
            $Z_\mathrm{res}$ & $2.03$ k$\Omega$ \\
            $\lambda$ & $0.0994$ \\
            $\kappa_0/2\pi$ & $0.5$ MHz \\
            $\kappa_\mathrm{ext}$ & $\kappa_0/2$ \\
            $T$ & $100$ mK \\
            $\gamma_0$ & $4\times10^4$ $\mathrm{s}^{-1}$ \\
            $\gamma_{01}$ & $1/T_2^*(\phi,\mathbf{B})$, Sec.~\ref{sec:sweetspots} \\
            $\phi_d$ & $1.5\times10^{-3}$ \\
        \end{tabular}
    \end{ruledtabular}
    \caption{Resonator, decoherence and drive parameters of Fig. \ref{fig:figMW}. The resonator, of inductance $L$ and capacitance $C$, has frequency $\OmR=1/\sqrt{LC}$ and impedance $Z_\mathrm{res}=\sqrt{L/C}$; we take $\lambda=0.1\,\phi_\mathrm{ZPF}$, with $\phi_\mathrm{ZPF}=(2\pi/\Phi_0)\sqrt{\hbar Z_\mathrm{res}/2}$ its zero-point phase fluctuations. With $\kappa_\mathrm{ext}=\kappa_0/2$, the resonator loses as much energy into the feedline as through internal losses (critical coupling). The population-relaxation rate of Eq.~(\ref{eq:qubit-dissipator}) is $\gamma_0=4\times10^4~\mathrm{s}^{-1}$, while $\gamma_{01}=1/T_2^*$ is evaluated at each operating point using the noise model of Sec.~\ref{sec:sweetspots}. $T$ sets the Boltzmann populations of the qubit states; the resonator damping neglects thermal photons.}
    \label{tab:resonator-params}
\end{table}

\subsection{Two qubits coupled through the resonator}\label{app:two-qubit}

Here we give the steps behind the interaction of Eqs.~(\ref{eq:H12}) and (\ref{eq:J12}) between two AHSQs that share the resonator. In the eigenframe of both spins, and keeping the terms linear in the resonator field,
\begin{equation}
\begin{aligned}
    H =\;& \sum_{j}\frac{\hbar\Omega_{q,j}}{2}\tilde{\sigma}_z^{(j)}+\hbar\OmR{}a^\dagger a
    \\
    &+\hbar(a+a^\dagger)\sum_{j}\bigl(g_{\parallel j}\tilde{\sigma}_z^{(j)}+g_{\perp j}\tilde{\sigma}_x^{(j)}\bigr),
\end{aligned}
\label{eq:H-two-qubits}
\end{equation}
where $\Omega_{q,j}=|\Om(\phi_j)|$ is the frequency of qubit $j$, and $g_{\parallel j}$ and $g_{\perp j}$ are the couplings of Eq.~(\ref{eq:couplings}) at its phase $\phi_j$. The spin-independent terms $\lambda_j\bar{E}'_j$ displace the resonator by a constant amount, which we absorb in the phase bias of the two loops, and the spin-independent curvature terms move the mean resonator line of Eq.~(\ref{eq:line-mean}) to $\bar{\Omega}_{12}=\OmR+\sum_j\lambda_j^2\bar{E}''_j/\hbar$. The curvature terms do not couple the two qubits at order $\lambda^2$.

The coupling to the resonator is removed, to first order, by the unitary transformation $H\to e^{S}He^{-S}$ with
\begin{equation}
\begin{aligned}
    S=\sum_j\biggl[&\frac{g_{\parallel j}}{\OmR}\,\tilde{\sigma}_z^{(j)}(a^\dagger-a)
    +g_{\perp j}\,\frac{a\,\tilde{\sigma}_+^{(j)}-a^\dagger\tilde{\sigma}_-^{(j)}}{\Omega_{q,j}-\OmR}
    \\
    &+g_{\perp j}\,\frac{a^\dagger\tilde{\sigma}_+^{(j)}-a\,\tilde{\sigma}_-^{(j)}}{\Omega_{q,j}+\OmR}\biggr],
\end{aligned}
\label{eq:S-two-qubits}
\end{equation}
valid in the dispersive regime, $g_{\perp j}\ll|\Omega_{q,j}-\OmR|$~\cite{blais2021circuit}. To second order in the couplings it leaves, besides the single-qubit terms of Eq.~(\ref{eq:H-eff}), the interaction of Eq.~(\ref{eq:H12}), where $J_\perp$ includes the shift of the resonator line ($\OmR\to\bar{\Omega}_{12}$ in the transverse denominators and in the dispersive condition), which matters when the detuning is small.

The first term of Eq.~(\ref{eq:H12}) gives a controlled-phase gate: since $\mathrm{CZ}=\exp[i\pi(1+\tilde{\sigma}_z^{(1)})(1+\tilde{\sigma}_z^{(2)})/4]$ differs from $\exp[\pm i\pi\tilde{\sigma}_z^{(1)}\tilde{\sigma}_z^{(2)}/4]$ only by single-qubit $z$ rotations, the evolution $e^{-iJ_\parallel t\,\tilde{\sigma}_z^{(1)}\tilde{\sigma}_z^{(2)}}$ produces it at $t_\mathrm{CZ}=\pi/(4|J_\parallel|)$~\cite{quantum_engineer}. The second swaps the excitation between two resonant qubits: in their rotating frame it takes $\ket{0_1 1_2}$ to $\cos(J_\perp t)\ket{0_1 1_2}-i\sin(J_\perp t)\ket{1_1 0_2}$, which completes the exchange with the phase $\mp i$ of an iSWAP gate, up to single-qubit $z$ rotations, at $t_\mathrm{iSWAP}=\pi/(2|J_\perp|)$~\cite{schuch2003natural,quantum_engineer}.

At fixed frequencies the leading rates of Eq.~(\ref{eq:J12}) scale as $\lambda^2$. In the estimates of Sec.~\ref{sec:two-qubit}, higher orders in $\lambda$ leave an idle exchange of $0.3$~kHz at the square and a $J_\parallel$ of $1\%$ of $J_\perp$ at the star; at the circle and at the square with the exchange on, where $g_\parallel\neq0$ already at leading order, $J_\parallel$ is $5\%$ and $3\%$ of $J_\perp$. These operating points therefore enable fSim-like gates, combining excitation exchange with a conditional phase.

\bibliography{bibliography}

\end{document}